\pdfoutput=1
\documentclass[aps,prx,reprint,amsmath,amssymb,floatfix,longbibliography]{revtex4-2}
\usepackage{bm,graphicx,microtype,braket,booktabs}
\usepackage[colorlinks=true,citecolor=blue,linkcolor=blue,urlcolor=blue]{hyperref}
\hypersetup{pdftitle={Noise and Nonreciprocity Open a Symmetry-Breaking Window in Synchronized Order},pdfauthor={Lintao Liu}}
\newcommand{\avg}[1]{\langle #1\rangle}
\newcommand{\K}{\mathcal K}
\newcommand{\HH}{\mathcal G}
\newcommand{\re}{\operatorname{Re}}
\newcommand{\im}{\operatorname{Im}}
\newcommand{\td}{\widetilde\Delta}
\newcommand{\tg}{\widetilde\gamma}
\newcommand{\gs}{\Gamma_{\rm sync}}
\newcommand{\nb}{\bar n}
\newcommand{\zs}{z_*}
\newcommand{\zf}{z^\flat}
\newcommand{\Du}{D_{\rm u}}
\newcommand{\Dl}{D_{\rm l}}
\newcommand{\Dc}{D_{\rm c}}
\newcommand{\tr}{\operatorname{Tr}}
\newcommand{\ii}{i}
\newcommand{\m}{\mathbf m}
\newcommand{\p}{\mathbf p}
\newcommand{\Q}{\mathsf Q}
\newcommand{\F}{\mathsf F}
\newcommand{\OQ}{\mathcal O_Q}

\newcommand{\refdoi}[2]{\href{https://doi.org/#1}{#2}}

\begin{document}
\setcounter{secnumdepth}{2}

\title{Noise and Nonreciprocity Open a Symmetry-Breaking Window in Synchronized Order}
\author{Lintao Liu}
\email{liu.lintao.s2@dc.tohoku.ac.jp}
\affiliation{Department of Physics, Tohoku University, Sendai 980-8578, Japan}

\begin{abstract}
Noise is expected to oppose synchronization, yet together with nonreciprocity it can break the symmetry of synchronized order. Between full coherence and incoherence, uniform partial synchrony of identical phase-lagged Kuramoto--Sakaguchi oscillators loses stability to a spatial or between-population contrast and regains it at stronger noise. This reentrant window has a solvable non-Hermitian origin: linearized phase moments form two conjugate $\mathrm{SU}(1,1)$ ladders coupled only via the mean field, with noise setting the mean ladder level $\bar{n}$ of the mean-field tangent. Contrasts are stabilized reactively at small $\bar{n}$ and dissipatively at large $\bar{n}$, leaving an unstable window $\bar{n}\cos^2\alpha + \sin^2\alpha/\bar{n} < \kappa$ (phase lag $\alpha$, coupling eigenvalue $\kappa$), preceded as noise decreases by an exceptional-point coalescence. Exact for Cauchy noise (equivalently Lorentzian frequency disorder), this spectral sequence persists under Gaussian diffusion as a single band in the noise plane. Asymmetric coupling---a second nonreciprocity making $\kappa$ complex---cannot open the window without the phase lag, but widens it, unfolds the exceptional point, and sets the contrast traveling. At the diffusive edges, the critical mode is excited and detected along different directions, so oblique probes infer negative effective temperatures despite positive axial readings, as particle simulations confirm.
\end{abstract}
\maketitle

\section{Introduction}
\label{sec:intro}

Synchronization is widespread in physical and biological systems~\cite{Winfree1967,Kuramoto1984}. For identical phase oscillators, the Watanabe--Strogatz~\cite{WS1994,Marvel2009} and Ott--Antonsen (OA)~\cite{OA2008} reductions compress the dynamics to a few collective variables. With nonlocal or modular coupling and a phase lag, such ensembles support chimera states, in which coherent and incoherent domains coexist~\cite{Kuramoto2002,Abrams,new_PA,new_Omel}. Chimeras appear in neuronal models~\cite{Majhi2019} and in experiments~\cite{Hagerstrom2012,WickramasingheKiss2014,Rosin2014}.

\begin{figure*}[t]
\centering
\includegraphics[width=\textwidth]{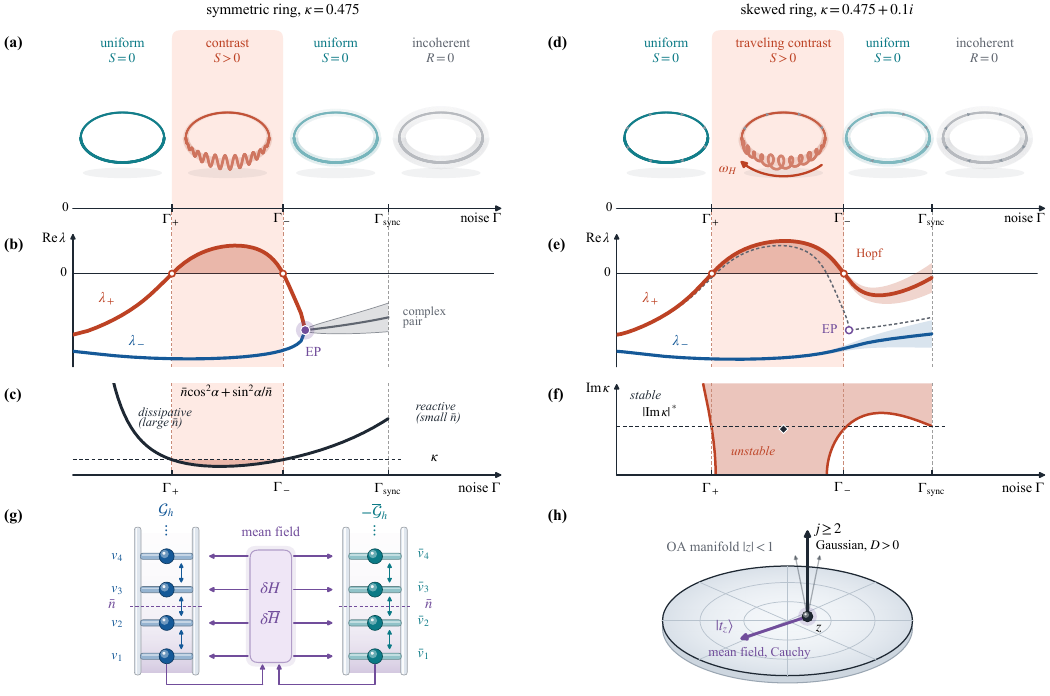}
\caption{Noise and nonreciprocity open a symmetry-breaking window. All curves and states are computed from the model; scales are omitted. Left, symmetric ring under Cauchy noise ($A=0.95$, $\beta=0.20$, $\kappa=0.475$); right, skewed ring with $B=-0.2$, $\kappa=0.475+0.1i$ (Sec.~\ref{sec:nonrecip}). Each column shares one noise axis starting at $\Gamma=0$. (a) The ring drawn at the noise of each state. Shade and halo show the local coherence $|z(x)|$; ripples mark where it falls below its mean. Uniform order is unstable for $\Gamma_+<\Gamma<\Gamma_-$ (shaded), where a stationary contrast ($S>0$) forms, shown at $\Gamma=0.036$ [Fig.~\ref{fig:stab}(d)]; $R$ vanishes at $\gs$. (b) Contrast modes of uniform order: a damped pair (grey; band width $|\im\lambda|$) coalesces at an exceptional point (EP) and splits into real modes $\lambda_\pm$; $\lambda_+>0$ in the window. (c) The edges solve $\bar n\cos^2\alpha+\sin^2\alpha/\bar n=\kappa$, $\bar n=\cos\alpha/\Gamma-1$. (d) Arrowheads on the rings mark the skew. The window (shaded) is wider than in (a), and the contrast travels: a snapshot of the OA equations at $\Gamma=0.04$, drawn as a coil to mark its handedness, drifts at $\omega_H$~\cite{SM}. (e) The contrast modes no longer coalesce (bands, $|\im\lambda_\pm|$), and $\lambda_+$ crosses zero at the Hopf points $\Gamma_\pm$ (open circles); dashed, $\lambda_+$ at real $\kappa$ with its EP (open circle). (f) Uniform order is unstable in the shaded part of the $(\Gamma,\im\kappa)$ plane; dashed, $|\im\kappa|^*=(1-\re\kappa)\tan\beta$; diamond, the parameters of the snapshot in (d). (g) Two conjugate $\mathrm{SU}(1,1)$ ladders coupled through the mean field (purple), which reaches up to the mean level $\bar n$. (h) OA manifold $|z|<1$: mean-field feedback and Cauchy noise act along $\ket{t_z}$; Gaussian diffusion drives components $j\ge2$ off it.}
\label{fig:ladders}
\end{figure*}

Noise is usually expected to oppose synchronization. In nonlocally coupled ensembles, however, noise can destabilize coherent motion~\cite{Kawamura2007}, and a second symmetry breaking can follow the onset of order: coherence modulates along a ring~\cite{Abrams2006,Omelchenko2013} or differs between populations~\cite{Abrams2008TwoPop,MartensBick2016,Pikovsky2008} while every oscillator drifts. Remarkably, this breaking is reentrant. Laing found that increasing frequency disorder first destabilizes and then restabilizes the symmetric state of two populations and of a ring~\cite{Laing2009}. Kotwal, Jiang, and Abrams showed that the two-population chimera is born from this symmetric, partially synchronized state at a pitchfork, and for small phase lag, coupling contrast, and disorder they obtained the surface on which it occurs~\cite{Kotwal2017}. Floriach \emph{et al.}\ traced such instabilities on networks of populations to real eigenvalues of coupling-matrix modes and followed steady chimeras into breathing ones~\cite{Floriach2025}. For a noisy Kuramoto--Sakaguchi ring, uniform partial synchrony is stable at weak and at strong phase diffusion and unstable in between; Ref.~\cite{LiuUchidaCrit} identified both thresholds and derived the amplitude equation at the upper one, where spatial contrast vanishes while the collective rhythm persists. Noise and disorder thus open a window in which synchronized order is unstable. Why the window exists, where its edges lie, and whether it depends on the kind of noise have remained open: its boundaries have been found numerically~\cite{Laing2009}, perturbatively~\cite{Kotwal2017}, or as implicit conditions~\cite{Floriach2025,LiuUchidaCrit}.

The instability is governed by a non-Hermitian linear operator, because the phase lag makes each pairwise interaction nonreciprocal~\cite{new_Fruchart}. Nonreciprocal phase transitions are often described by coarse-grained equations for the order parameters~\cite{new_Fruchart,new_You}. In communities of phase oscillators coupled antisymmetrically, weak noise can select a chiral, time-dependent state from a family of marginal orbits, in analogy with order by disorder in frustrated magnets~\cite{Hanai2024}. For phase oscillators the operator follows from the microscopic dynamics, and asymmetric coupling between sites, a second nonreciprocity that acts at the level of the network, enters the same operator. Non-Hermitian operators differ from Hermitian ones in two ways~\cite{Ashida2020,ElGanainy2018}. Their spectra can change type and coalesce at exceptional points, which determines \emph{when} a mode becomes unstable. Their left and right eigenvectors differ, which governs \emph{how} a mode is excited and how it is detected. Phase oscillators offer a natural setting for both. Poisson densities on the OA disk~\cite{Chen2017} have been linked to $\mathrm{SU}(1,1)$ coherent states~\cite{Vourdas1996,Jacimovic2021,Crnkic2024,Jacimovic2025}, Kuramoto dynamics admits Hamiltonian embeddings~\cite{Witthaut2014,Pikovsky2026}, and the kinetic theory of oscillator fluctuations~\cite{new_Daido,new_HBC,Collet} can be connected to non-Hermitian dynamics~\cite{Mazzolo2023}. Independent Cauchy noise keeps the OA reduction exact~\cite{Toenjes2020,Cestnik2022,CPChaos}, whereas Gaussian phase diffusion drives the dynamics off the OA manifold~\cite{Tyulkina2018}.

Here we show that noise and nonreciprocity together open and shape this window through a single non-Hermitian operator, which follows from the microscopic dynamics and is solved exactly under Cauchy noise (Fig.~\ref{fig:ladders}). The phase lag and the noise open the window; asymmetric coupling moves its exceptional point off the real parameter axis and converts the stationary contrast into a chiral traveling wave; and the eigenvectors of the same operator explain what fluctuation--response probes measure at the edges of the window. The rescaled linearized moments form two conjugate $\mathrm{SU}(1,1)$ ladders coupled only through the mean field, and mean-field feedback acts along the tangent of the OA manifold, a coherent state of Bargmann index one. Noise enters as a loss on each rung and controls how far up the ladder the tangent reaches, measured by its mean level $\bar n$. Feedback onto a spatial contrast is stabilized reactively when $\bar n$ is small (weak order) and dissipatively when $\bar n$ is large (strong order); at intermediate noise neither suffices, and the uniform state is unstable. Cauchy noise adds a loss linear in the harmonic order, which stays in the algebra and makes this mechanism exact; Gaussian diffusion adds a quadratic loss, which does not, yet the window survives.

The window also bears on when noise acts as a temperature. At zero phase lag, identical oscillators with symmetric coupling follow a gradient flow, and Gaussian phase noise of diffusivity $D$ drives them to the Gibbs distribution of the coupling energy at temperature $D$~\cite{Chavanis}. Noise then opposes order monotonically, and the equilibrium fluctuation--dissipation relation~\cite{Kubo,new_HH} lets every probe infer the same temperature, $T_e=D$; detailed balance makes the linearized generator self-adjoint in the metric of the stationary fluctuations. The window breaks the first property. The second is the subject of nonequilibrium fluctuation--response theory: probability currents modify the relation~\cite{Baiesi,new_HS,new_PJP,new_SS}, effective temperatures can depend on the observable and the time scale~\cite{CKP,Review,Fielding,Dinis}, and violations have been linked to eigenvector overlaps in non-normal systems~\cite{Fyodorov2025}. At the edges of the window a single slow mode dominates, and its fluctuations follow an equilibrium Landau distribution. We examine whether two probes of this same mode can still infer effective temperatures of opposite signs.

Two earlier works are closest to ours. For Lorentzian frequency disorder, Floriach \emph{et al.}\ gave the $2\times2$ reduction per real coupling eigenvalue with an explicit dispersion relation, located the instabilities as zeros of its growth rate, and followed the resulting states into breathing chimeras and extensive chaos~\cite{Floriach2025}. Cestnik and Pikovsky reduced the dynamics of a globally coupled population with Cauchy noise or Lorentzian disorder exactly to three complex variables off the OA manifold and obtained its transverse Lyapunov exponents~\cite{CPChaos}. Both works rest on Cauchy statistics. Relative to them we add (i) the window edges in closed form and the mechanism behind them, reactive versus dissipative stabilization controlled by $\bar n$, with an exceptional point that precedes rather than causes the instability; (ii) the transverse bands about any stationary background, including the locked core and drifting arcs of a chimera, which are strictly damped and have a measurable signature; (iii) Gaussian diffusion, to which neither reduction applies; (iv) complex coupling eigenvalues from asymmetric coupling, which make the edges Hopf bifurcations; and (v) the left and right eigenvectors of the critical mode, from which different probes infer effective temperatures of either sign.

Section~\ref{sec:partI} works under Cauchy noise, which makes the spectrum exact. The local generator then diagonalizes in closed form, every synchronization transition is a change in the spectrum of an $\mathrm{SU}(1,1)$ generator (Table~\ref{tab:dictionary}), and the window follows for each coupling eigenvalue $\kappa$: it is nonempty whenever $0<\beta<\tfrac12\arcsin\kappa$, with $\beta=\pi/2-\alpha$. Section~\ref{sec:bridge} extends the analysis to Gaussian diffusion. There it persists as a single band with the same spectral sequence, its edges depend on how noise damps higher harmonics as well as on coherence, and stationary states computed from the truncated hierarchy show the same bifurcations. The section closes with asymmetric coupling, which makes $\kappa$ complex under both noises: it cannot open the window without the phase lag; it widens the window and makes its edges Hopf points at which the contrast travels [Fig.~\ref{fig:ladders}(d--f)]. Section~\ref{sec:partII} examines the eigenvectors of the critical mode. At the diffusive edges, noncollinear excitation and detection directions let oblique probes infer negative effective temperatures although both axial readings are positive, while $T_e=D$ returns at short times and at weak noise.
\section{Phase moments as non-Hermitian ladder dynamics}
\label{sec:ladder}

\subsection{Model and noise}

Let $x$ label a population or a position on the unit ring. The coupling $\K$ is a symmetric, nonnegative matrix or ring convolution with a simple uniform eigenvalue $1$; Sec.~\ref{sec:nonrecip} relaxes the symmetry. In a rotating frame the oscillator phase obeys~\cite{SK}
\begin{equation}
 d\vartheta=[\Delta+\im(H e^{-i\vartheta})]dt+d\xi,\quad H=e^{-i\alpha}\K z ,
 \label{eq:phase}
\end{equation}
where the coupling sets the frequency unit, $\Delta$ is the natural frequency minus the frame frequency, $H$ is the local mean field, $0\le\alpha\le\pi/2$, and $\beta=\pi/2-\alpha$. The increments $d\xi$ are independent between oscillators and of one of two kinds: symmetric Cauchy increments with $\mathbb E e^{in\,d\xi}=e^{-|n|\Gamma dt}$~\cite{CauchyNote}, or Gaussian phase diffusion $d\xi=\sqrt{2D}\,dW$ with a Wiener process $W$. The local phase moments $a_n=\int_0^{2\pi} e^{in\vartheta}f(\vartheta|x,t)\,d\vartheta$, with $a_0=1$ and $z=a_1$, then obey
\begin{equation}
 \dot a_n=(in\Delta-\gamma_n)a_n+\tfrac n2(Ha_{n-1}-\bar H a_{n+1})
 \label{eq:hierarchy}
\end{equation}
for $n\ge1$, with $\gamma_n=n\Gamma$ for Cauchy noise and $\gamma_n=Dn^2$ for Gaussian diffusion. Both forms hold exactly for arbitrary phase densities~\cite{Cestnik2022,CPChaos}. For Cauchy noise we write $in\Delta-\gamma_n=in\td$ with $\td=\Delta+i\Gamma$.

Our examples are two populations with internal and mutual couplings $\mu>\nu>0$, $\mu+\nu=1$~\cite{Abrams2008TwoPop}, and the ring with kernel $1+A\cos[2\pi(x-x')]$, $0<A\le1$~\cite{Abrams}. Their contrast modes, the population difference and the first spatial harmonic, have coupling eigenvalues $\kappa=\mu-\nu$ and $\kappa=A/2$, respectively. Unless stated otherwise, $A=0.95$ [equivalently $(\mu,\nu)=(0.7375,0.2625)$] and $\beta=0.20$.

\subsection{Two conjugate \texorpdfstring{$\mathrm{SU}(1,1)$}{SU(1,1)} ladders}

Linearizing $a_n=U_n+u_n$ about an arbitrary background with local field $H_h=e^{-i\alpha}\K U_1$ yields the field variation $\delta H=e^{-i\alpha}\K u_1$. In weighted coordinates $v_n=u_n/\sqrt n$, the perturbation and its conjugate occupy two ladders labeled $\ket{n,n-1}$ and $\ket{n-1,n}$ [Fig.~\ref{fig:ladders}(g)]. Each ladder carries a positive discrete representation of $\mathrm{SU}(1,1)$ with Bargmann index $k=1$, meaning that it starts at the first harmonic $n=1$~\cite{Perelomov1972,Shaterzadeh2008}. On the first ladder, $\ket v=\sum_{n\ge1}v_n\ket{n,n-1}$ obeys
\begin{equation}
 i\partial_t\ket v=\HH_h\ket v+
 \tfrac i2(\ket{f_-}\delta H-\ket{f_+}\delta\bar H),
 \label{eq:localplus}
\end{equation}
with feedback profiles $(f_\pm)_n=\sqrt n\,U_{n\pm1}$. The local non-Hermitian Hamiltonian and its conjugate partner are
\begin{equation}
 \HH_h=-\Delta K_0+\tfrac i2(H_hK_+-\bar H_h K_-)-i\mathcal D,
 \quad -\overline{\HH_h},
 \label{eq:H}
\end{equation}
where $K_0$ returns the harmonic order (rung) $n$ and $K_\pm$ raise or lower it by one. The loss is $\mathcal D=\Gamma K_0$ for Cauchy noise and $\mathcal D=DK_0^2$ for Gaussian diffusion, the same on both ladders. We write $\HH_h^{(\Gamma)}$ or $\HH_h^{(D)}$ when the noise matters and $\HH_h^{(0)}$ for the noiseless generator, which is Hermitian on each ladder. We call $\HH$ a Hamiltonian only in the sense $i\partial_t\ket v=\HH\ket v$: with noise or for $\alpha<\pi/2$ the dynamics is dissipative, not symplectic.

The two losses differ structurally. The Cauchy loss $-i\Gamma K_0$ lies in the complexified algebra $\mathfrak{sl}(2,\mathbb C)$, so $\HH_h^{(\Gamma)}$ is diagonalized by a non-unitary squeeze (Sec.~\ref{sec:local}). The Gaussian loss $-iDK_0^2$ does not, and it does not commute with the pair coupling: a phase harmonic of order $n$ loses amplitude at rate $Dn^2$ while $K_\pm$ mix it with its neighbors. Writing $-iDK_0^2=-iC^\dagger C/2$ with $C=\sqrt{2D}\,K_0$ identifies a no-jump evolution~\cite{Dalibard1992} of classical amplitudes. In both cases the change of basis is exact for the linearized hierarchy.

\subsection{The Ott--Antonsen manifold and its tangent}

For $d_z=1-|z|^2>0$, the normalized geometric moment sequence $a_n=z^n$ and its weighted tangent are $\mathrm{SU}(1,1)$ coherent states~\cite{Perelomov1972,Schliemann2016},
\begin{equation}
 \begin{aligned}
 \ket{C_z}&=\sqrt{d_z}\sum_{j\ge0}z^j\ket{j,j},\\
 \ket{t_z}&=d_z\sum_{n\ge1}\sqrt n\,z^{n-1}\ket{n,n-1},
 \end{aligned}
 \label{eq:tangent}
\end{equation}
of Bargmann indices $k=1/2$ and $k=1$, respectively. The mean ladder level of the tangent, i.e., the mean harmonic order carried by an OA perturbation, grows from $1$ at incoherence to $\infty$ as $|z|\to1$:
\begin{equation}
 \nb=\bra{t_z}K_0\ket{t_z}=\frac{1+|z|^2}{1-|z|^2}=\cosh(2\xi),
 \label{eq:nbar}
\end{equation}
with squeezing $\xi=\operatorname{arctanh}|z|$, which also measures the hyperbolic distance of $z$ from incoherence (Appendix~\ref{app:geometry}).

Mean-field feedback acts along this tangent. On the OA manifold $U_n=z^n$, varying the first moment gives $u_n=nz^{n-1}\delta z$~\cite{Cestnik2022}, i.e., $\ket v=d_z^{-1}\delta z\ket{t_z}$, while the feedback profiles satisfy $\ket{f_-}=d_z^{-1}\ket{t_z}$ and $\ket{f_+}=z^2\ket{f_-}$. Both feedback terms in Eq.~\eqref{eq:localplus} are therefore tangent to OA. Whether the manifold itself survives depends on the loss. Substituting $a_n=z^n$ into Eq.~\eqref{eq:hierarchy} gives $\partial_t(a_n-a_1^n)|_{\rm OA}=(n\gamma_1-\gamma_n)z^n$. Cauchy noise ($\gamma_n=n\gamma_1$) preserves OA~\cite{Toenjes2020}. Gaussian diffusion ($\gamma_n=Dn^2$) drives higher moments away from the OA relation at rate $-Dn(n-1)z^n$~\cite{Tyulkina2018} [Fig.~\ref{fig:ladders}(h)].

Under Cauchy noise, requiring an evolving tangent to retain the form $\ket{t_z}$ under $\HH_h^{(\Gamma)}$ for a time-dependent field yields (Appendix~\ref{app:local})
\begin{equation}
 \dot z=i\td z+\tfrac12(H-\bar H z^2),
 \label{eq:OA}
\end{equation}
recovering the OA equation obtained by setting $a_n=z^n$ in Eq.~\eqref{eq:hierarchy}. A Lorentzian frequency distribution of half-width $\Gamma$ gives the same averaged OA equation~\cite{OA2008,Laing2009,CauchyNote}, but a different full spectrum (each frequency class has its own hierarchy); our full-spectrum results pertain to Cauchy noise.

Under Gaussian diffusion the stationary state leaves the manifold, and the two feedback profiles become independent. For stationary uniform order at $D>0$, $f_\pm$ are already independent on the first three rungs (Appendix~\ref{app:local}), even at equilibrium ($\alpha=0$). Feedback thus reaches one level of each ladder under Cauchy noise (Sec.~\ref{sec:partI}) and a two-dimensional subspace under Gaussian diffusion (Sec.~\ref{sec:partII}).

\section{Spectra under Cauchy noise}
\label{sec:partI}

Throughout this section the noise is Cauchy, the loss is $-i\Gamma K_0$, and the OA manifold is invariant. Table~\ref{tab:dictionary} lists the synchronization transitions and the generators whose spectra change at each.

\subsection{Local spectrum: elliptic, parabolic, and hyperbolic generators}
\label{sec:local}

\begin{figure}[!t]
\centering
\includegraphics[width=\columnwidth]{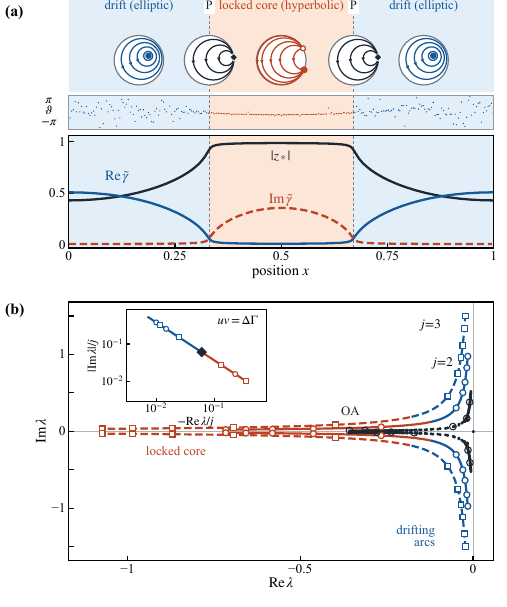}
\caption{A chimera splits the spectrum by local generator type ($A=0.95$, $\beta=0.20$, $\Gamma=0.005$). (a) Drifting arcs carry elliptic and the locked core hyperbolic local generators. Icons: noiseless M\"obius flow of the local field on the OA disk. Strip: phase samples $\vartheta(x)$. Dashes and P icons: parabolic points $|H_h|=\Delta$. Curves: local coherence $|z_*|$ and complex spacing $\tg$. (b) Spectrum of $-i\HH_{\rm eff}$. Dots: OA spectrum, stable ($\re\lambda\le-0.0073$) apart from the neutral phase and translation modes. Lines: transverse bands $j=2,3$, oscillatory on the arcs and nearly real in the core. Open symbols: full moment truncation with feedback ($N_x=256$, $M=4000$; circles $j=2$, squares $j=3$, black OA), within $10^{-5}$ of the exact values and $10^{-6}$ of $M=2000$. Inset: divided by $j$, the bands fall on the hyperbola $uv=\Delta\Gamma$, $\tg=u+iv$ (diamond: parabolic point).}
\label{fig:chimera}
\end{figure}

A non-unitary squeeze (complex Bogoliubov) transformation extends the fixed-field diagonalization~\cite{Ojeda2014} to $\Gamma>0$ (Appendix~\ref{app:local}), yielding the complex level spacing and squeezing parameter
\begin{equation}
 \tg=\sqrt{\td^2-|H_h|^2},\qquad
 \zs=\frac{iH_h}{\td+\tg},\quad \im\tg>0 .
 \label{eq:gap}
\end{equation}
The local eigenvalues of $-i\HH_h^{(\Gamma)}$ and its conjugate are $ij\tg$ and $-ij\bar{\tg}$ ($j=1,2,\ldots$). In the basis $K_\pm=K_1\pm iK_2$, the noiseless part $\HH_h^{(0)}=-\Delta K_0-\im H_h\,K_1-\re H_h\,K_2$ is classified by the invariant $\Delta^2-|H_h|^2$, like the one-parameter M\"obius flow that the field generates on the OA disk~\cite{Marvel2009}, whose elliptic, parabolic, or hyperbolic type is the standard classification of disk automorphisms~\cite{Katok1992}; on the full ladder, the type also determines the spectrum. A drifting oscillator ($\Delta>|H_h|$) has an elliptic generator, with discrete levels spaced by the drift frequency $\gamma=\sqrt{\Delta^2-|H_h|^2}$. At the locking threshold $|H_h|=\Delta$ it becomes parabolic, and a locked oscillator has a hyperbolic generator, whose spectrum in this representation is continuous; correspondingly, the stationary locked state lies on the unit circle ($|z|=1$). Phase locking is thus a spectral transition of the local generator, and a chimera is a spatial coexistence of elliptic and hyperbolic local generators [Fig.~\ref{fig:chimera}(a)]; Cauchy noise makes both spectra discrete through $\tg$.

At $\Gamma=0$ on a drifting arc the squeeze of Appendix~\ref{app:local} is unitary~\cite{Ojeda2014}: $\zs\to z_*=iH_h/(\Delta+\gamma)$, the stationary OA root inside the disk, and $\HH_h^{(0)}=-\gamma(1+\widetilde b^\dagger\widetilde b)$ with $\widetilde b=(\hat b-z_*\hat a^\dagger)/\sqrt{1-|z_*|^2}$. The levels are $-n\gamma$, and the OA tangent, annihilated by $\widetilde b$, sits at the upper edge, nearest zero; its conjugate is the ground state of $-\overline{\HH_h^{(0)}}$ at $+\gamma$.

\subsection{Feedback on one level: the full spectrum}
\label{sec:block}

For $\Gamma>0$, $\zs$ is the unique stationary root of Eq.~\eqref{eq:OA} inside the unit disk, since $d|z|^2/dt=-2\Gamma$ on $|z|=1$. The tangent $\ket{t_{\zs}}$ is precisely the first ($j=1$) right eigenstate of $\HH_h^{(\Gamma)}$, and on a stationary OA background ($U_n=\zs^n$) the feedback vectors are parallel to it,
\begin{equation}
 \ket{f_-}=d_{\zs}^{-1}\ket{t_{\zs}},\qquad \ket{f_+}=\zs^2\ket{f_-} .
 \label{eq:select}
\end{equation}
This follows from the geometry of the OA manifold, which is invariant for any field $H$; field variations therefore produce only tangent vectors, and at a stationary point the fixed-field linearization preserves the tangent space. Hence, whatever $\K$, transverse perturbations can drive the tangent pair through $u_1$, but nothing flows back. Splitting the doubled state $(\ket v,\ket{\bar v})^T$ into tangent and transverse coordinates renders the full operator block-upper-triangular,
\begin{equation}
 \HH_{\rm eff}=\begin{pmatrix}
 \HH_{\rm OA}&\mathcal V_{\rm in}\\0&\HH_\perp
 \end{pmatrix}.
 \label{eq:block}
\end{equation}
The $\mathrm{SU}(1,1)$ structure adds the explicit diagonalization of $\HH_\perp$ and a rigorous spectral statement for this non-normal, unbounded operator: for $\Gamma>0$ on any bounded stationary OA background, the spectrum of $-i\HH_{\rm eff}$ is exactly the OA spectrum together with the damped local bands $\lambda_j^+(x)=ij\tg(x)$ and $\lambda_j^-(x)=-ij\bar{\tg}(x)$ for $j\ge2$ (Appendix~\ref{app:spectrum}). For a single globally coupled population the field is uniform, and the bands reduce to the transverse Lyapunov exponents, integer multiples of one rate, that Cestnik and Pikovsky obtained from their exact reduction off the OA manifold~\cite{CPChaos}; here the field varies in space, and each site has its own bands. Spectra refer to the norm $\sum_n|u_n|^2/n$ ($H^{-1/2}$ for the density); non-normality allows transient growth~\cite{Trefethen1993}.

For $\Delta>0$, writing $\tg=u+iv$ in Eq.~\eqref{eq:gap} gives $uv=\Delta\Gamma$, so each transverse band lies on an exact hyperbola $(-\re\lambda_j^\pm)|\im\lambda_j^\pm|=j^2\Delta\Gamma$ [Fig.~\ref{fig:chimera}(b)]. Since $\im\tg\ge\Gamma$, every transverse band decays at least at rate $j\Gamma$: off-manifold perturbations relax even on a chimera, about which the OA reduction alone is silent. At small $\Gamma$ the spectrum splits [Fig.~\ref{fig:chimera}]: on drifting arcs ($|H_h|<\Delta$) perturbations oscillate near $\pm ij\gamma$ with damping $j\Gamma\Delta/\gamma$, whereas in the regularized core both conjugate bands collapse onto the negative real axis near $-j\sqrt{|H_h|^2-\Delta^2}$ as $|\zs|\to1$. For $j=1$ at $\Gamma=0$ the two branches form the T-shaped essential spectrum of the OA linearization about a chimera, which the feedback complements with isolated eigenvalues~\cite{MirolloStrogatz2007,Omelchenko2013,new_Omel}; noise bends both arms onto the hyperbola, and the transverse bands repeat this shape for every $j\ge2$.

\begin{figure*}[p]
\centering
\includegraphics[width=\textwidth]{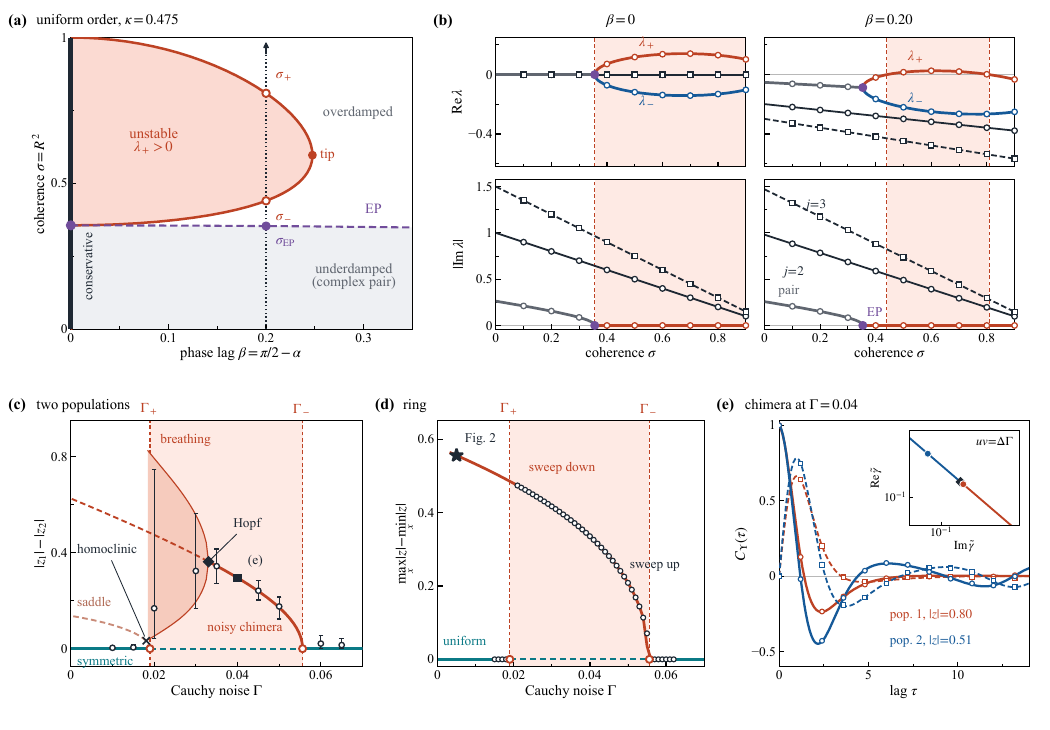}
\caption{An exceptional point precedes a reentrant window of symmetry breaking. (a) Stability of uniform order for a contrast with feedback $\kappa=0.475$: two populations with $(\mu,\nu)=(0.7375,0.2625)$ or the cosine ring with $A=0.95$. Decreasing noise at fixed $\beta>0$ moves upward along the dotted cut: the contrast pair coalesces at the EP2 (dashed) and then grows inside the tongue $\sigma_-<\sigma<\sigma_+$ [Eq.~\eqref{eq:bounds}]. On the conservative axis $\beta=0$, $\sigma$ labels initial preparations. (b) Collective pair (grey, complex; red and blue, $\lambda_\pm$) and transverse bands $j=2$ (solid) and $j=3$ (dashed) versus the full moment truncation (symbols, $M=640$); shading marks growth. (c)--(e) Nonlinear states in the window at $\beta=0.20$. (c) Two populations: OA continuation of the symmetric state and the chimeras (solid stable, dashed unstable) with pitchforks at $\Gamma_\pm$ (open circles), Hopf point (diamond), homoclinic end (cross), and breathing range (dark shading). Circles: Langevin ($N=5000$ per population), mean and $2$--$98\%$ range. (d) Ring: contrast for adiabatic sweeps down (line) and up (circles); star, chimera of Fig.~\ref{fig:chimera}. (e) Autocorrelation of $\Upsilon$ in each population of the chimera marked in (c) ($N=2\times10^4$ per population): Langevin data (circles, real part; squares, imaginary part) and parameter-free prediction (solid and dashed). Inset: the local spacings $\tg=u+iv$ of population 1 (red, hyperbolic) and 2 (blue, elliptic) lie on the hyperbola $uv=\Delta\Gamma$ on either side of the parabolic point (diamond).}
\label{fig:stab}
\end{figure*}

\begin{table*}[p]
\caption{Synchronization transitions and the $\mathrm{SU}(1,1)$ generators that govern them. E, P, H: elliptic, parabolic, hyperbolic; $\Lambda$, $g_\kappa$: hyperbolic rate and damping in Eq.~\eqref{eq:matrix}; $c=\cos\alpha$, $s=\sin\alpha$. For $M_\kappa$ the type is the trace--determinant classification; the ladder supplies $g_\kappa$, $a_\kappa$, and $\nb$.}
\label{tab:dictionary}
\begin{ruledtabular}
\begin{tabular}{llll}
Transition & Broken & Generator & Spectral change\\
\hline
Locking & -- & $\HH_h^{(0)}$ & E$\to$P$\to$H at $|H_h|=\Delta$\\
Order & $\mathrm{U}(1)$ & $M_1$ & $g_1\to0$; then $\Lambda=g_1$\\
Focus$\to$node & -- & $M_\kappa$ & E$\to$P (EP2)\\
Contrast & $\mathbb Z_2$, transl. & $M_\kappa$ & $\Lambda>g_\kappa$: $\nb c^2+s^2/\nb<\kappa$\\
Self-trapping & $\mathbb Z_2$ & $M_\kappa$, $g_\kappa{=}0$ & E$\to$P$\to$H at $\kappa\nb=1$\\
Off-manifold & -- & $\HH_\perp$ & bands $ij\tg$ damped\\
\end{tabular}
\end{ruledtabular}
\end{table*}

\subsection{Collective generators}
\label{sec:collective}

Because Eq.~\eqref{eq:block} reduces full-moment stability to the tangent block $\HH_{\rm OA}$, expanding perturbations in real eigenmodes $\K\chi=\kappa\chi$ ($\delta z=\zeta\chi$) decouples $\HH_{\rm OA}$ on any uniform background into independent $2\times2$ problems parameterized solely by $\kappa\le1$, as in Ref.~\cite{Floriach2025}. Networks then differ only in their contrast eigenvalues $\kappa<1$ (Appendix~\ref{app:networks}); the uniform mode has $\kappa=1$.

Write $c=\cos\alpha$ and $s=\sin\alpha$. At incoherence ($\zs=0$), the first moment grows at rate $-\Gamma+c\kappa/2$ while all transverse bands ($j\ge2$) decay. For $c>0$, the uniform mode ($\kappa=1$) destabilizes first as $\Gamma$ falls through $\gs=c/2$~\cite{SK,Sakaguchi1988,StrogatzMirollo1991}, breaking $\mathrm{U}(1)$ phase symmetry but not exchange or translation symmetry. In the frame co-rotating with the collective phase ($\zs=r>0$), stationarity requires $\Delta=(1+r^2)s/2$ and
\begin{equation}
 \sigma=r^2=1-\Gamma/\gs .
 \label{eq:uniform}
\end{equation}
The local spacing is $\tg=(1-\sigma)s/2+i\Gamma\nb$ with $\Gamma\nb=(1+\sigma)c/2$. On the conservative axis ($c=\Gamma=0$), Eq.~\eqref{eq:uniform} is undefined and $\sigma$ labels the initial coherence.

Projecting Eq.~\eqref{eq:localplus} onto the tangent pair of any eigenmode $\K\chi=\kappa\chi$ on this uniform branch yields the $2\times2$ generator for $(\zeta,\bar\zeta)^T$,
\begin{equation}
\begin{aligned}
 M_\kappa&=-g_\kappa\mathbf1+
 \tfrac12\begin{pmatrix}i a_\kappa&-\kappa\sigma e^{i\alpha}\\
 -\kappa\sigma e^{-i\alpha}&-i a_\kappa\end{pmatrix},\\
 g_\kappa&=\tfrac12(1+\sigma-\kappa)c,\quad a_\kappa=(1-\sigma-\kappa)s .
\end{aligned}
\label{eq:matrix}
\end{equation}

Because $(\zeta,\bar\zeta)$ is a real planar system in complex coordinates, the traceless part $N=M_\kappa+g_\kappa\mathbf1$ belongs to $\mathfrak{su}(1,1)\cong\mathfrak{sl}(2,\mathbb R)$ automatically, and its elliptic, parabolic, or hyperbolic type is the trace--determinant classification of the uniform state; likewise, $iN$ is pseudo-Hermitian with respect to $\psi^\dagger\Sigma\phi$, $\Sigma=\operatorname{diag}(1,-1)$, which defines the Krein signature $\operatorname{sgn}(\psi^\dagger\Sigma\psi)$~\cite{Flynn2020}. The eigenvalues recover the OA dispersion relation $\lambda_\pm=-g_\kappa\pm\Lambda$, with $\Lambda=\tfrac12\sqrt{\kappa^2\sigma^2-a_\kappa^2}$~\cite{Floriach2025}, and Eq.~\eqref{eq:block} guarantees that this pair exhausts all instabilities at $\Gamma>0$, since every transverse band ($j\ge2$) is strictly damped. The uniform state is unstable exactly when $N$ is hyperbolic with rate $\Lambda$ exceeding $g_\kappa$. What the ladder adds is the content of $M_\kappa$: its entries are projections of the local generator onto the lowest level, and its determinant depends on coherence only through the tangent's mean level $\nb$ [Eq.~\eqref{eq:criterion}].

For the uniform mode ($\kappa=1$), $g_1=\sigma c/2$ and $N$ vanish together at onset ($\sigma=0$). On the ordered branch, $a_\kappa=-\sigma s$ makes $N$ hyperbolic with $\Lambda=g_1$, as $\mathrm{U}(1)$ symmetry requires: a neutral Goldstone phase mode~\cite{Goldstone1962} ($\lambda_+=0$) beside a damped amplitude mode ($\lambda_-=-\sigma c$). As $c\to0$, $N$ becomes parabolic and the two coalesce into a Jordan block, so that an amplitude perturbation produces linear phase drift.

A second symmetry breaking requires feedback on a contrast. Under global coupling every zero-mean perturbation leaves the field unchanged ($\kappa=0$), so only $\mathrm{U}(1)$ symmetry breaks~\cite{Toenjes2020}. Feedback can break exchange symmetry in two populations (difference mode, $\kappa=\mu-\nu$) or translation symmetry on the ring (first harmonic, $\kappa=A/2$).
For $0<\alpha<\pi/2$, $g_\kappa>0$ rules out a Hopf crossing of the uniform state. As noise decreases at fixed $\beta=\pi/2-\alpha$, the contrast generator $N$ first changes from elliptic to parabolic, where the two damped contrast modes coalesce at a passive EP2~\cite{ElGanainy2018} [Fig.~\ref{fig:stab}(a)] at $\sigma_{\rm EP}=(1-\kappa)s/(\kappa+s)$. There relaxation changes from oscillatory (focus) to monotonic (node) while the merged mode still decays at rate $g_\kappa$. Stability is lost only later, once the hyperbolic rate outgrows the damping ($\Lambda=g_\kappa$, $\det M_\kappa=0$), through a real eigenvalue; for two populations and the ring this stationary bifurcation is a pitchfork (Sec.~\ref{sec:nonlinear}). Unlike the exceptional points at which Goldstone modes coalesce and drive nonreciprocal phase transitions~\cite{new_Fruchart,Hanai2024}, this EP2 lies in the stable region, before the window opens.

\subsection{Reentrant symmetry breaking}
\label{sec:reentrant}

Beyond $\sigma_{\rm EP}$, the contrast grows precisely when $\Lambda>g_\kappa$, i.e., $\det M_\kappa<0$. Factoring this determinant (Appendix~\ref{app:collective}) yields an instability criterion controlled solely by the tangent mean level $\nb$,
\begin{equation}
 \nb\cos^2\alpha+\frac{\sin^2\alpha}{\nb}<\kappa .
 \label{eq:criterion}
\end{equation}
Increasing coherence pushes the tangent toward higher harmonics: this first suppresses the stabilizing reactive term $\sin^2\alpha/\nb$, opening the unstable tongue in Fig.~\ref{fig:stab}(a), but eventually amplifies the dissipative term $\nb\cos^2\alpha$, restoring stability at high coherence.

A finite instability window exists whenever $0<\beta<\beta_{\max}=\tfrac12\arcsin\kappa$, bounded by
\begin{equation}
 \nb_\pm=\frac{\kappa\pm\sqrt{\kappa^2-\sin^2(2\beta)}}{2\sin^2\beta},
 \quad \sigma_\pm=\frac{\nb_\pm-1}{\nb_\pm+1},
 \label{eq:bounds}
\end{equation}
meeting at the tip $\nb=\cot\beta_{\max}$. Fig.~\ref{fig:stab}(a) thus governs both the two-population difference mode and the first ring harmonic. On an untuned random $3$-regular network of $20$ populations, OA and Langevin simulations confirm that only the largest contrast eigenvalue matters for the window~\cite{SM}. Along the cut $\beta=0.20$ [Fig.~\ref{fig:ladders}(b,c)], the contrast ceases oscillating at $\sigma_{\rm EP}=0.354$, grows only across $0.440<\sigma<0.809$, i.e., $\Gamma_+<\Gamma<\Gamma_-$ with $\Gamma_\pm=(1-\sigma_\pm)\gs$ ($0.0190<\Gamma<0.0556$), and is linearly restabilized above $\sigma_+$. For two populations, $\kappa=\mu-\nu$ and $\nb=\sin\beta/\Gamma-1$; with $\beta,\kappa=O(\epsilon)$ and $\Gamma=O(\epsilon^2)$, Eq.~\eqref{eq:criterion} reduces to $\beta^4+\Gamma^2<\kappa\beta\Gamma$ and the tip to $\kappa=2\beta$, the pitchfork and saddle-node surfaces that Kotwal \emph{et al.} obtained perturbatively for Lorentzian disorder~\cite{Kotwal2017}. At $\beta=0.20$, $\kappa=0.475$ that limit places the edges at $\Gamma=0.0219$ and $0.0731$, $15\%$ and $31\%$ above these exact values. For networks of populations, Floriach \emph{et al.}\ located the same pitchforks as zeros of $\re\lambda_+$~\cite{Floriach2025}; Eq.~\eqref{eq:bounds} gives these zeros explicitly. For their two-population example ($\kappa=0.8$, $\alpha=1.2$), it yields $1/\Gamma_\pm=15.672$ and $6.662$, the coupling strengths, in units of the disorder width, at which they found the two pitchforks.

\subsection{Nonlinear states in the window}
\label{sec:nonlinear}

For two populations along $\beta=0.20$ [Fig.~\ref{fig:stab}(c)], $\sigma_-$ is a supercritical pitchfork. The bifurcating noisy chimera is stable down to a supercritical Hopf point at $\Gamma_H=0.0330$, below which a breathing chimera of rapidly growing amplitude takes over. Its period diverges as the orbit approaches a saddle chimera born subcritically at $\sigma_+$, and it ends in a homoclinic bifurcation at $\Gamma\approx0.0181$, the same sequence as without noise~\cite{Abrams2008TwoPop}. Restabilization at $\sigma_+$ is therefore only linear: for $0.0181<\Gamma<0.0190$ the breathing chimera coexists with the stable symmetric state. The window edges are thus where the noisy chimera pair attaches to the uniform state, the pitchfork connection that Kotwal \emph{et al.} found at small phase lag and disorder~\cite{Kotwal2017}. As for Lorentzian disorder~\cite{Floriach2025}, a steady chimera becomes a breathing one at a supercritical Hopf point and the homogeneous state restabilizes subcritically; there, however, breathing ends in a gluing bifurcation at the homogeneous state.

On the ring [Fig.~\ref{fig:stab}(d)], the translation-breaking state born supercritically at $\sigma_-$ stays stationary and non-drifting throughout and below the window, turning continuously into the chimera of Fig.~\ref{fig:chimera}. Upward sweeps stay uniform until $\Gamma\approx0.020$, so uniform state and chimera coexist below $\Gamma_+$. Langevin simulations of two populations [circles in Fig.~\ref{fig:stab}(c)] reproduce the window and the breathing state; near $\Gamma_H$, finite-size noise excites the weakly damped Hopf mode. In both cases the edges are pitchforks because a symmetry, the exchange of the populations or a reflection of the ring, reverses the contrast mode and so removes the quadratic term of its amplitude equation~\cite{LiuUchidaCrit}. The criterion~\eqref{eq:criterion} holds on any network, but such a symmetry does not: without it the edges are generically transcritical, and even the direction of a pitchfork depends on the coupling beyond $\kappa$ (Appendix~\ref{app:networks}).

\subsection{A measurable signature of the transverse bands}
\label{sec:signature}

The transverse bands show up in local deviations from the OA relation $Z_2=Z_1^2$, where $Z_n=\avg{e^{in\vartheta}}$. To linear order, $\Upsilon=(Z_2-Z_1^2)e^{-2i\arg Z_1}\simeq(u_2-2\zs u_1)e^{-2i\arg\zs}$ annihilates the tangent $u_n=n\zs^{n-1}\zeta$, and Eq.~\eqref{eq:block} makes its dynamics local and free of feedback. In a finite-$N$ stationary state, the autocorrelation $C_\Upsilon(\tau)=\avg{\Upsilon(t+\tau)\bar\Upsilon(t)}/\avg{|\Upsilon|^2}$ is therefore a sum $\sum_{j\ge2}w_je^{ij\tg\tau}$ over the local bands alone, without the slow collective modes that dominate $Z_1$; the equal-time covariance of independent draws from the local Poisson density gives all $w_j$~\cite{SM}. On the two-population chimera at $\Gamma=0.04$ [square in Fig.~\ref{fig:stab}(c)], the two populations have different spacings on the same hyperbola, and Langevin simulations ($N=2\times10^4$ per population) follow both parameter-free predictions within the statistical error [Fig.~\ref{fig:stab}(e)].

\subsection{Conservative axis}
\label{sec:conservative}

On $\beta=0$ [left edge of Fig.~\ref{fig:stab}(a) and left panels of Fig.~\ref{fig:stab}(b)], damping vanishes ($g_\kappa=0$), so $M_\kappa=N$ and symmetry breaking is the bare type change of the generator: the pair passes from elliptic ($\pm i\omega$) through parabolic (a Jordan block) to hyperbolic ($\pm\Lambda$). As in any one-degree-of-freedom Hamiltonian system, modes of opposite Krein signature~\cite{Zhang2020,KollarMiller2014} merge at zero frequency at onset. The ladder picture gives the threshold $\kappa\nb=1$, or $\sigma_c=(1-\kappa)/(1+\kappa)$, at which the collective contrast softens while the individual drift rate $\gamma=(1-\sigma_c)/2$ stays positive. For two populations ($\sigma_c=\nu/\mu$), the nonlinear dynamics beyond onset reduces exactly to a canonical pair---half the entropy imbalance and the relative phase---with $\mathbb Z_2$ self-trapping and an exchange frequency $\tfrac12|\gamma_1-\gamma_2|$ set by the two local ladder spacings~\cite{SM}.
\section{The window beyond Cauchy noise and symmetric coupling}
\label{sec:bridge}

\begin{figure}[!t]
\centering
\includegraphics[width=\columnwidth]{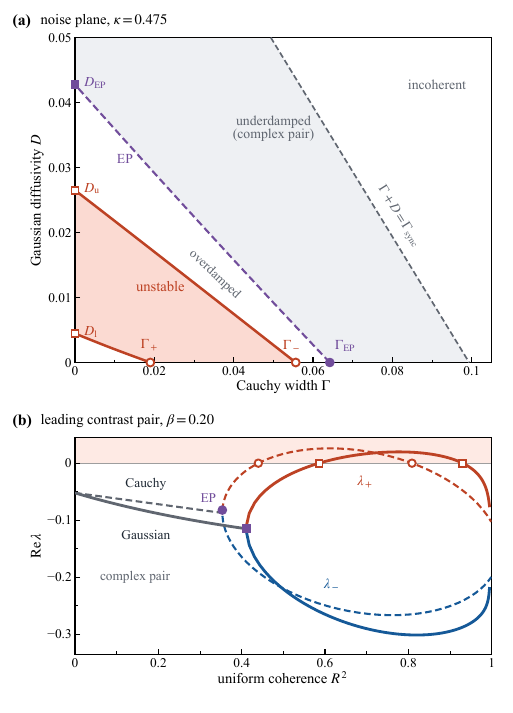}
\caption{The window and its exceptional point carry over from Cauchy noise to Gaussian diffusion, for the first spatial harmonic of the ring ($\kappa=A/2=0.475$, $\beta=0.20$) or the difference mode of two populations. (a) Noise plane, from the full truncated hierarchy with $\gamma_n=n\Gamma+Dn^2$. Uniform order is unstable in the shaded band, whose nearly straight edges join the Cauchy edges $\Gamma_\pm$ of Sec.~\ref{sec:partI} [Eq.~\eqref{eq:bounds}, circles] to the Gaussian thresholds $\Dl$ and $\Du$ of Sec.~\ref{sec:partII} (squares). The contrast pair coalesces on the dashed line from $\Gamma_{\rm EP}=0.0642$ to $D_{\rm EP}=0.0428$ and is complex in the grey region; global order sets in on $\Gamma+D=\gs$, exactly for any mixture. (b) Real parts of the leading contrast pair of the uniform state versus its coherence: closed form $\lambda_\pm$ under Cauchy noise [Eq.~\eqref{eq:matrix}, dashed] and the truncated hierarchy under Gaussian diffusion (solid), grey while the pair is complex. Filled symbols: exceptional points; open symbols: window edges, as in (a). Shading: growth.}
\label{fig:bridge}
\end{figure}

Under Gaussian diffusion the results of this section are of three kinds. (i) Analytic statements hold for any mixture $\gamma_n=n\Gamma+Dn^2$: the onset line of global order, the reduction to one block per contrast eigenvalue (Appendix~\ref{app:networks}), the lower bound $D$ on the decay of every fixed-field mode, and the scalings as $\beta\to0^+$ (Appendix~\ref{app:asymptotics}). (ii) The thresholds $\Dl$ and $\Du$, the exceptional point, the edges of the band and of the Gaussian tongue, and the eigenvectors of the critical mode are eigenvalue problems of the truncated hierarchy~\eqref{eq:hierarchy}, solved numerically and converged in the truncation order to the digits quoted (Sec.~S9). We call them exact only in this sense; none has a closed form. (iii) The nonlinear states, their bifurcations, and the periodic orbits come from numerical continuation and integration of the same hierarchy, and conclusions such as a homoclinic end are inferred from them. Only on the Cauchy axis, $D=0$, are the linear results closed form.

\subsection{One band in the noise plane}
\label{sec:band}

Sections~\ref{sec:partI} and~\ref{sec:partII} use the same ring at $A=0.95$ and $\beta=0.20$, but different noise. The two losses act identically on the first harmonic ($\gamma_1=\Gamma$ or $D$), so global order sets in at the same strength. At incoherence, the first moment of the uniform mode grows at rate $-\gamma_1+\tfrac12\cos\alpha$, so under any mixture of the two noises, $\gamma_n=n\Gamma+Dn^2$, order appears exactly on the line $\Gamma+D=\gs=\Dc$~\cite{StrogatzMirollo1991} [Fig.~\ref{fig:bridge}(a), dashed]. The losses differ on higher harmonics, which the critical contrast mode populates.

To follow the contrast instability between the axes, we linearize the stationary uniform state of the truncated hierarchy~\eqref{eq:hierarchy} with $\gamma_n=n\Gamma+Dn^2$ under contrast feedback $\kappa=0.475$~\cite{SM}. On the $\Gamma$ axis this reproduces the closed-form window $0.0190<\Gamma<0.0556$ of Eq.~\eqref{eq:bounds}; on the $D$ axis it gives the thresholds $\Dl=0.00447$ and $\Du=0.0265$ of Ref.~\cite{LiuUchidaCrit}, on which Sec.~\ref{sec:partII} is built. Between the axes the unstable region is a single band [Fig.~\ref{fig:bridge}(a)], whose edges run almost straight (within $2\%$) from $\Gamma_+$ to $\Dl$ and from $\Gamma_-$ to $\Du$. Along each edge Gaussian diffusion therefore substitutes for Cauchy noise at a fixed exchange rate, $\Gamma_+/\Dl=4.25$ at high coherence but $\Gamma_-/\Du=2.10$ at low coherence. The quadratic loss is more effective where the critical mode contains higher harmonics: the mean harmonic index of its right eigenvector is $6.0$ at $\Dl$ and $2.5$ at $\Du$.

\subsection{What determines the window}
\label{sec:windowsets}

The exchange rates themselves depend on $\beta$, and the limit $\beta\to0^+$ (phase lag approaching $\pi/2$) shows how. On the Cauchy axis, $1-\sigma=2/(\nb+1)$ and $\gs=\tfrac12\sin\beta$ give $\Gamma_\pm=\sin\beta/(\nb_\pm+1)$. Expanding Eq.~\eqref{eq:bounds}, $\nb_-\to1/\kappa$ and $\nb_+\sim\kappa/\beta^2$, so $\Gamma_-\sim\gamma_0\beta$ with $\gamma_0=\kappa/(1+\kappa)$ and $\Gamma_+\sim\beta^3/\kappa$. On the Gaussian axis, $\Du\sim2\gamma_0^2\beta$ (Appendix~\ref{app:asymptotics}) and $\Dl$ follows Eq.~\eqref{eq:Dl_scaling}. Both upper edges are therefore linear in $\beta$, and their ratio tends to the constant $\Gamma_-/\Du\to(1+\kappa)/(2\kappa)$, $1.553$ at $\kappa=0.475$. The lower edges share the leading power $\beta^3$, but the Gaussian edge has an extra factor $1/\ln(1/\beta)$, so $\Gamma_+/\Dl\simeq(3/2\kappa)\ln(1/\beta)$ diverges logarithmically. The logarithm reflects the exponential sensitivity of the Gaussian slip current to the barrier~\cite{Kramers1940,Hanggi1990} (Sec.~\ref{sec:lower}); heavy-tailed increments cross the barrier by jumps rather than by activation~\cite{Chechkin2005}, and Eq.~\eqref{eq:bounds} has no such factor. The scaling skeleton of the window is therefore common to both noises, and the tail statistics appear only through a logarithmic factor at the high-coherence edge.

\begin{figure*}[!t]
\centering
\includegraphics[width=\textwidth]{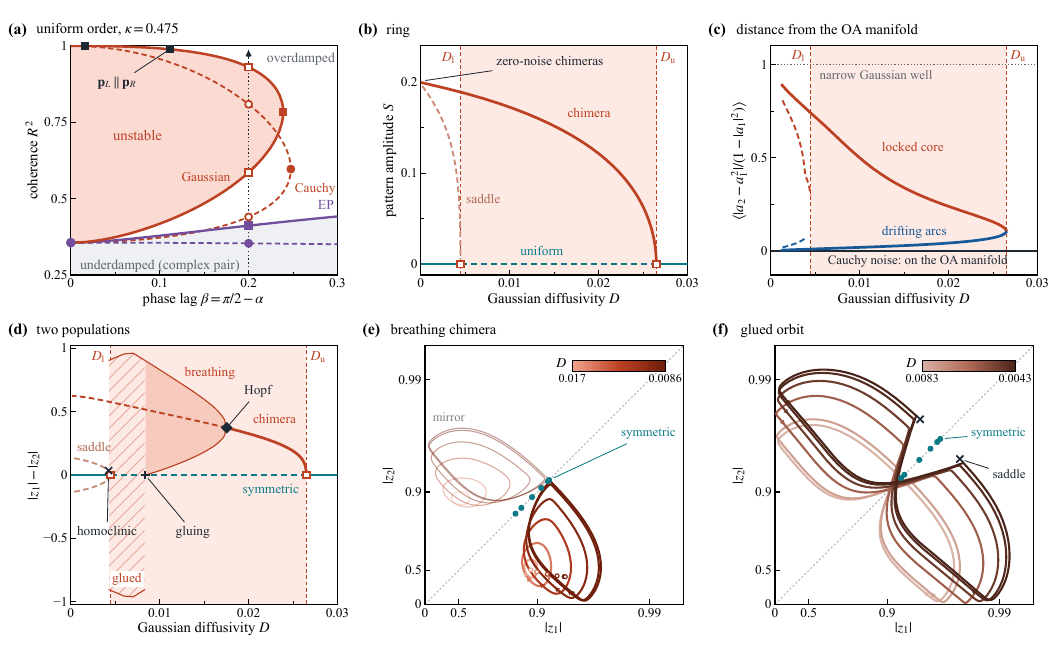}
\caption{Gaussian diffusion opens the same window through the same bifurcations ($\kappa=0.475$). (a) Uniform order in the $(\beta,R^2)$ plane, as in Fig.~\ref{fig:stab}(a): exact Gaussian tongue (shaded, solid edges) and exceptional-point line (solid, truncated hierarchy) over their closed-form Cauchy counterparts [Eq.~\eqref{eq:bounds}, $R^2=\sigma$; dashed]. Grey: complex pair under Gaussian diffusion. On the cut $\beta=0.20$ (arrow: decreasing noise) the exceptional point and the two edges (circles, Cauchy; squares, Gaussian) come in the same order, each at higher coherence under Gaussian diffusion. Low-coherence edges and exceptional-point lines start together at $R^2=(1-\kappa)/(1+\kappa)$ as $\beta\to0^+$. Filled red: tips. Black squares: $\mathbf p_L\parallel\mathbf p_R$ on the Gaussian high-coherence edge ($\beta=0.0161$, $0.1112$). (b) Ring ($A=0.95$): exact branches born at $\Du$ (stable) and $\Dl$ (saddle), $S=A|c_1+\ii s_1|$, both ending on the zero-noise chimeras. (c) Mean local distance from the OA relation, $|a_2-a_1^2|/(1-|a_1|^2)$, in the locked core and on the drifting arcs of the ring states in (b) (solid, stable branch; dashed, saddle). It vanishes identically under Cauchy noise and tends to $1$ for a narrow Gaussian well. (d) Two populations, $(\mu,\nu)=(0.7375,0.2625)$, $\beta=0.20$: exact stationary branches (solid stable, dashed unstable), Hopf point (diamond), oscillation ranges of the breathing chimera (shaded) and of the glued orbit (hatched), gluing ($+$) and homoclinic end ($\times$). Shading in (b)--(d): the window $\Dl<D<\Du$; open squares, its edges. (e,f) Periodic orbits of (d) in the $(|z_1|,|z_2|)$ plane, on a logarithmic scale of $1-|z|$; darker, smaller $D$; teal dots, the symmetric state at each $D$ (a saddle for $D>\Dl$). (e) Breathing chimera for $0.0086\le D\le0.017$ (thin, mirror image), around the steady chimera (open circles); its period grows from $50$ to $261$ as it approaches the symmetric state. (f) Glued orbit for $0.0043\le D\le0.0083$; its period grows from $335$ at $D=0.006$ to $627$ near the gluing and $1076$ near the saddle chimera (crosses, $D=0.0043$).}
\label{fig:gaussbreak}
\end{figure*}

If the window depended on coherence alone, its edges would be lines of constant stationary coherence $R$, as the onset of order is. Instead, the Cauchy edges lie at $R=0.90$ and $0.66$ and the Gaussian ones at $R=0.96$ and $0.77$, and the whole Gaussian tongue lies at higher coherence than the Cauchy one [Fig.~\ref{fig:gaussbreak}(a)]. At equal coherence the quadratic loss damps high harmonics more strongly, so the critical mode reaches the balance between reactive and dissipative stabilization only at higher coherence. Because Cauchy noise acts on the OA manifold exactly as a Lorentzian spread of natural frequencies~\cite{OA2008,Toenjes2020}, Sec.~\ref{sec:partI} also covers quenched disorder~\cite{Laing2009,Kotwal2017}; Gaussian diffusion has no such deterministic counterpart, yet the window persists.

The spectrum of the truncated hierarchy, computed numerically, shows that Gaussian diffusion opens the window through the same sequence of generator types as Cauchy noise [Fig.~\ref{fig:bridge}(b)]. At low coherence the leading contrast pair of the uniform state is complex, so the contrast oscillates and is damped reactively. As noise decreases, the pair coalesces at an exceptional point, at $\sigma_{\rm EP}=0.354$ under Cauchy noise (Sec.~\ref{sec:collective}) and at $R^2=0.412$ ($D=0.0428$) under Gaussian diffusion, and splits into two real modes. The upper mode then grows between the two edges, at most at rate $0.026$ (Cauchy) or $0.020$ (Gaussian), and is restabilized dissipatively at high coherence. The three points, exceptional point and low- and high-coherence edges, come in the same order under both noises, each at higher coherence under Gaussian diffusion. Under Gaussian diffusion the pair has no closed form; it is computed from the truncated hierarchy, whose zero crossings reproduce $\Dl$ and $\Du$. The transverse bands also remain local ladders, but diffusion damps band $j$ on a drifting arc at a rate $\propto j^2$ rather than $j$, so the hyperbola law of Sec.~\ref{sec:block} is specific to Cauchy noise. Moreover, the feedback now shifts the transverse levels of the contrast mode, by at most $0.046$ (Sec.~S3). Every fixed-field mode of the hierarchy still decays at least at rate $D$ (Appendix~\ref{app:asymptotics}).

The same geometry holds for every system of Sec.~\ref{sec:partI}. Two populations with $\mu+\nu=1$ share the ring's uniform state and enter only through $\kappa=\mu-\nu$, so their band coincides with the ring's. On the random network of Sec.~\ref{sec:reentrant}, the Gaussian window of the second contrast eigenvalue is nested inside that of the largest, as on the Cauchy axis~\cite{SM}, so under either noise the window is that of the largest contrast eigenvalue.

The window also closes at nearly the same phase lag under both noises. Under Cauchy noise it exists only for $0<\beta<\tfrac12\arcsin\kappa=0.2475$ [Eq.~\eqref{eq:bounds}]; for smaller phase lags, including $\alpha=0$, the left side of Eq.~\eqref{eq:criterion} never falls below $\kappa$ (Appendix~\ref{app:collective}). The Gaussian thresholds, computed from the truncated hierarchy, merge at $\beta=0.239$ [Fig.~\ref{fig:gaussbreak}(a)], beyond which the contrast mode stays damped. Within this range the dissipation is essential. For $\beta>0$, full synchrony at zero noise is linearly stable, because $\nb\to\infty$ lets the dissipative term $\nb\cos^2\alpha$ dominate; on the conservative axis $\beta=0$ the criterion reduces to $\kappa\nb>1$, and strong coherence is itself unstable. Under Gaussian diffusion full synchrony at $D\to0$ is likewise stable but coexists with a chimera [Fig.~\ref{fig:gaussbreak}(b)], as befits a subcritical high-coherence edge. With a large dissipative phase lag, noise thus opens the window from within the ordered state, whether it acts through heavy-tailed jumps or through diffusion.

\subsection{Symmetry breaking under Gaussian diffusion}
\label{sec:gaussbreak}

The comparison can be carried beyond the linear thresholds because the stationary states under Gaussian diffusion are exact. For a fixed local field $H$ and detuning $\Delta$, the stationary moments of one oscillator solve the three-term recursion $(\ii\Delta-Dn)a_n+\tfrac12(Ha_{n-1}-\overline Ha_{n+1})=0$. Its minimal solution~\cite{Gautschi1967,Risken} is the continued fraction
\begin{equation}
 \frac{a_n}{a_{n-1}}=\cfrac{H/2}{Dn-\ii\Delta+\cfrac{\overline H}{2}\,\dfrac{a_{n+1}}{a_n}},
 \label{eq:cf}
\end{equation}
which reproduces the Stratonovich--Risken density~\cite{Stratonovich1967,Risken} of Appendix~\ref{app:lowD} once it is started at depth $n\gg(|H|/D)^{1/2}$. The uniform state, the threshold condition $\kappa J_R=1$ (Appendix~\ref{app:asymptotics}), the even ring states $\mathcal G_D(X)=0$ of Eq.~\eqref{eq:app_4D}, and the stationary states of two populations thus all reduce to a few real equations without truncation. We follow them by continuation; stability and dynamics come from the hierarchy~\eqref{eq:hierarchy} truncated at $M\propto D^{-1/2}$~\cite{SM}.

Figure~\ref{fig:gaussbreak}(a) places the Gaussian instability region in the $(\beta,R^2)$ coordinates of the Cauchy tongue [Fig.~\ref{fig:stab}(a), where $R^2=\sigma$]. The two tongues share only their $\beta\to0^+$ limits, $R^2\to1$ and $R^2\to(1-\kappa)/(1+\kappa)$ (Appendix~\ref{app:asymptotics}). Elsewhere the Gaussian tongue lies higher, and its edges merge at $\beta=0.239$, $R^2=0.78$, before the Cauchy tip at $\beta=0.2475$, $\sigma=0.60$. Its high-coherence edge also contains two points, $\beta=0.0161$ and $0.1112$, where the excitation and detection nulls coincide [$\mathbf p_L\parallel\mathbf p_R$; Sec.~\ref{sec:lower}], so that rotating a probe cannot reverse the slow response. The Cauchy edge has no such point at $\kappa=0.475$, since by Eq.~\eqref{eq:cauchy_geom} $\mathcal A$ rises monotonically from $(1-\kappa)/\kappa$ along it.

On the ring [Fig.~\ref{fig:gaussbreak}(b)], the branch born at $\Du$ is a stable stationary chimera that continues without a fold to the zero-noise chimera ($R_0=0.668$). The branch born at $\Dl$ bends toward smaller $D$, confirming that this edge is subcritical; it is a saddle with one unstable direction and ends on the zero-noise saddle chimera ($R_0=0.871$). The Gaussian ring thus repeats the Cauchy scenario of Sec.~\ref{sec:nonlinear}, and both branches reach the zero-noise solutions continuously, as Appendix~\ref{app:lowD} requires.

The two noises differ inside the broken state. Under Cauchy noise every stationary state lies on the OA manifold, where locally $a_2=a_1^2$. The normalized defect $|a_2-a_1^2|/(1-|a_1|^2)$ vanishes for a Poisson kernel and tends to $1$ for a narrow wrapped Gaussian. On the Gaussian chimera it grows toward $1$ in the coherent core as $D$ decreases, but falls toward $0$ on the drifting arcs [Fig.~\ref{fig:gaussbreak}(c)]. The arcs thus return to the OA manifold, the Poisson limit of Appendix~\ref{app:lowD}, while the locked core becomes a narrow Gaussian well, so the difference from a Cauchy chimera is concentrated in the core.

For two populations [Fig.~\ref{fig:gaussbreak}(d)], the diffusive axis reproduces the Cauchy scenario of Fig.~\ref{fig:stab}(c) with one addition. The chimera born at $\Du$ loses stability at a supercritical Hopf point, $D_H=0.0175$. The breathing chimera that follows [Fig.~\ref{fig:gaussbreak}(e)] slows down as it approaches the symmetric state, a saddle inside the window, and near $D_g\simeq0.0084$ its two mirror-image orbits merge in a gluing bifurcation, as for Lorentzian disorder~\cite{Floriach2025}. Unlike there, the symmetric orbit that replaces them [Fig.~\ref{fig:gaussbreak}(f)], along which the populations alternately lose coherence, does not end at the homogeneous state. It persists below $\Dl$ and disappears near $D=0.0043$, consistent with a homoclinic connection to the saddle chimera born at $\Dl$, which is how breathing ends on the Cauchy axis. Restabilization at $\Dl$ is therefore again only linear. Both branches end on the zero-noise chimera pair of Ref.~\cite{Abrams2008TwoPop}, which also terminates the Cauchy branches.

At the reference parameters the window thus opens and closes through the same bifurcations under both noises: a supercritical pitchfork to a stable chimera at the low-coherence edge and a subcritical one from a saddle chimera at the high-coherence edge, both continuing to the same zero-noise chimeras. The noise shapes only the oscillatory dynamics in between. This agreement does not extend to every kernel. While the thresholds depend on the kernel only through $\kappa$, the direction of each pitchfork also depends on the second spatial harmonic that the critical mode drives: a $\cos4\pi x$ component of the kernel can make the instability at $\Dl$ supercritical or the one at $\Du$ subcritical, and for the cosine kernel the latter becomes subcritical once $A<0.802$~\cite{LiuUchidaCrit}.

Moving off the $\Gamma$ axis modifies the linear operator and leaves the bifurcation scenario unchanged. Once $D>0$, the transverse bands couple back into the tangent pair, the critical eigenvalue loses its closed form, and the stationary state leaves the OA manifold. At both edges, however, the critical mode remains a simple real eigenvalue of a non-normal operator [Fig.~\ref{fig:bridge}(b)], and Sec.~\ref{sec:partII} examines its left and right eigenvectors.

\subsection{Asymmetric coupling}
\label{sec:nonrecip}

\begin{figure*}[!t]
\centering
\includegraphics[width=\textwidth]{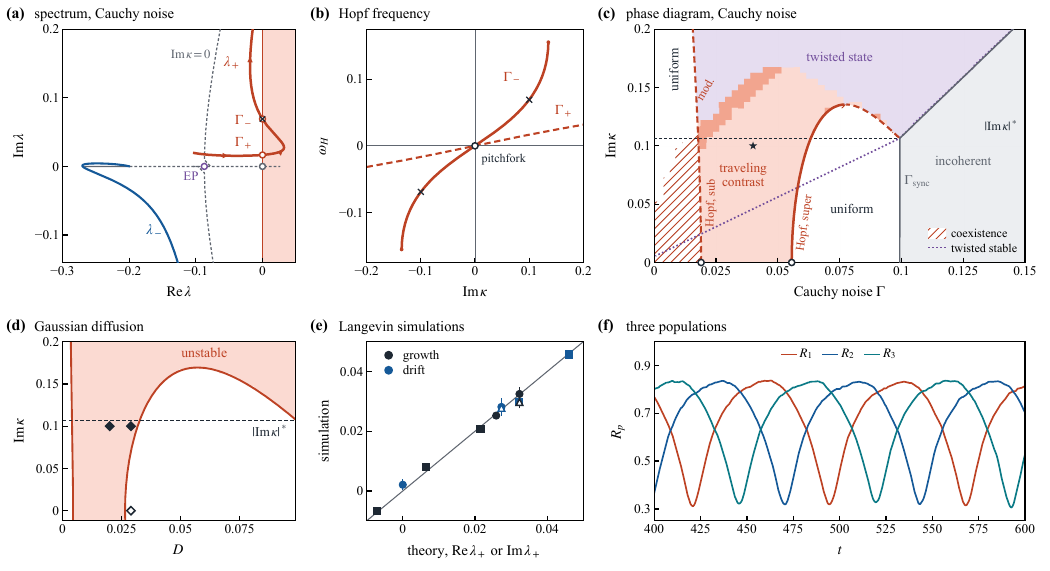}
\caption{Asymmetric coupling with equal row sums ($\re\kappa=0.475$, $\beta=0.20$). (a) Contrast eigenvalues $\lambda_\pm$ under Cauchy noise as $\Gamma$ increases from $0$ to $\Gamma_{\rm sync}$ (arrows), for $\kappa=0.475+0.1i$ (solid) and $\kappa=0.475$ (dashed); shaded, $\re\lambda>0$. At real $\kappa$, $\lambda_+$ crosses at the origin (grey circle, the pitchforks at $\Gamma_\pm$) and meets $\lambda_-$ at the EP (purple). At complex $\kappa$, it crosses at $i\omega_H$ (red circles, Hopf points), and the two roots no longer coalesce. (b) Hopf frequency $\omega_H$ at $\Gamma_-$ (solid) and $\Gamma_+$ (dashed), odd in $\im\kappa$; dots, the island tip. Crosses in (a) and (b): drift frequency of the traveling branch at onset, from continuation of the OA equations~\cite{SM}. (c) Phase diagram of the skewed ring under Cauchy noise: state reached in the OA equations from uniform order with a small contrast seed. Red lines, edges of stable uniform order from Eq.~\eqref{eq:hurwitz}: the Hopf bifurcation at $\Gamma_-$ (solid) is supercritical, those at $\Gamma_+$ and at the right edge of the island (dashed) are subcritical; circles, the pitchforks at $\im\kappa=0$. Hatched, a traveling or modulated contrast coexists with stable uniform order. The twisted state ($R=0$) is linearly stable above the dotted line. Grey line, onset of incoherence; black dashed, $|\im\kappa|^*=(1-\re\kappa)\tan\beta$; star, the parameters of the snapshot in Fig.~\ref{fig:ladders}(d). (d) Gaussian diffusion: uniform order is unstable in the shaded region, from the truncated hierarchy. Above $|\im\kappa|^*$ (dashed), incoherence destabilizes first toward the traveling contrast. Diamonds: parameters simulated in (e), filled where the contrast grows and open where it decays. (e) Growth rate (black) and drift frequency (blue) of the contrast in Langevin simulations versus $\re\lambda_+$ and $\im\lambda_+$: ring with $B=0$ or $-0.2$ under Cauchy noise at $\Gamma=0.04$ (circles) and Gaussian diffusion (squares), and three cyclically coupled populations under Cauchy noise (triangles); bars, standard deviation over runs; line, equality. (f) Coherences $R_p$ of three populations beyond onset ($\Gamma=0.04$, $\im\kappa=0.1$, $N=6\times10^4$): the contrast circulates through the populations.}
\label{fig:nonrecip}
\end{figure*}

The phase lag makes each pairwise interaction nonreciprocal, but so far, under either noise, the coupling itself has been symmetric. Asymmetric coupling, $\K_{xx'}\neq\K_{x'x}$, adds a second form of nonreciprocity, at the level of the network. The reduction to $M_\kappa$ uses only that the contrast is an eigenmode of $\K$, so it extends to coupling that is not symmetric but keeps equal row sums, which leaves the uniform branch [Eq.~\eqref{eq:uniform}] unchanged. A contrast eigenvalue can then be complex. The ring kernel $1+A\cos[2\pi(x-x')]+B\sin[2\pi(x-x')]$, under which chimeras travel~\cite{Omel2019Travel,Omel2020Travel,Smirnov2024}, has $\kappa=(A-iB)/2$. Three populations coupled cyclically, with self-coupling $\mu$ and couplings $\nu_\pm$ to the next and previous population ($\mu+\nu_++\nu_-=1$), have $\kappa=\mu+\nu_+\omega+\nu_-\bar\omega$ with $\omega=e^{2\pi i/3}$. For two populations with equal row sums, $\kappa$ stays real, so complex $\kappa$ needs at least three populations or a continuum. Writing $\delta z=\zeta\chi+\eta\bar\chi$ with $\K\chi=\kappa\chi$, the pair $(\zeta,\bar\eta)$ obeys Eq.~\eqref{eq:matrix} with $\kappa$ continued to complex values~\cite{SM}, and $\bar\kappa$ gives the complex-conjugate spectrum. The window still depends on the network only through $\kappa$, now through its two real components, and with $T=\tr M_\kappa=-(1+\sigma-\kappa)c$ and $\delta=\det M_\kappa$ the factorization $4\delta=(1-\kappa)(1-\sigma^2)(\nb c^2+s^2/\nb-\kappa)$ of Appendix~\ref{app:collective} still holds. Because $\re T<0$, at most one root grows. It crosses the imaginary axis at $\lambda_+=i\omega_H$, and uniform order is unstable exactly when
\begin{equation}
 \re\delta<\omega_H(\omega_H-\im T),\qquad \omega_H=\frac{\im\delta}{\re T}.
 \label{eq:hurwitz}
\end{equation}
At $\im\kappa=0$, $\omega_H=0$ and Eq.~\eqref{eq:hurwitz} reduces to Eq.~\eqref{eq:criterion}.

Complex $\kappa$ has three consequences. First, $g_\kappa$ is now complex, so the Hopf crossing excluded in Sec.~\ref{sec:collective} becomes generic: $\lambda_+$ crosses the imaginary axis at $i\omega_H$ rather than at the origin [Fig.~\ref{fig:nonrecip}(a)]. At each edge the contrast acquires the frequency $\omega_H$ relative to the collective rhythm [Fig.~\ref{fig:nonrecip}(b)] and travels around the ring or circulates through the populations, in the direction set by the sign of $\im\kappa$. Second, the EP2 moves off the real parameter axis, and the two roots pass each other without coalescing [Fig.~\ref{fig:nonrecip}(a)]. Since $4N^2=(\kappa^2\sigma^2-a_\kappa^2)\mathbf1$, coalescence requires $\kappa(\sigma\pm s)=\pm(1-\sigma)s$, which has no solution for complex $\kappa$. At $\sigma_{\rm EP}$ the pair instead splits, to leading order, by $[2\re\kappa\,\sigma_{\rm EP}(\sigma_{\rm EP}+s)|\im\kappa|]^{1/2}$, the square-root sensitivity of an exceptional point~\cite{Wiersig2014}. Third, asymmetry only widens the window [Fig.~\ref{fig:ladders}(f)]: every state that is unstable at real $\kappa$ remains unstable for any $\im\kappa$, and the unstable set grows monotonically with $|\im\kappa|$~\cite{SM}. At $\beta=0.20$ and $\kappa=0.475+0.1i$ it spans $0.0180<\Gamma<0.0622$, with $\omega_H=0.0167$ and $0.0691$ at the two edges.

Asymmetric coupling cannot replace the phase lag or the noise, however. At $\alpha=0$, $\lambda_+=-\tfrac12(1+\sigma)(1-\kappa)$ for $\re\kappa\ge0$, so every contrast decays, also under Gaussian diffusion~\cite{SM}; at zero noise, $\lambda_+\to-(1-\kappa)c$. What changes is the approach from incoherence. There the contrast grows at rate $-\Gamma+\tfrac12(c\re\kappa+s|\im\kappa|)$ ($\Gamma\to D$ under Gaussian diffusion), so for $|\im\kappa|>(1-\re\kappa)\tan\beta$ incoherence destabilizes first toward the traveling contrast rather than toward uniform order. Beyond this critical asymmetry, stable uniform order survives only on an island that closes near $\im\kappa=0.135$ at $\beta=0.20$ [Fig.~\ref{fig:nonrecip}(c)], and a window bounded by stable uniform order on both sides requires $\tan\beta>|\im\kappa|/(1-\re\kappa)$.

Under Gaussian diffusion, the truncated hierarchy of Sec.~\ref{sec:band} gives the same picture [Fig.~\ref{fig:nonrecip}(d)]. At $\im\kappa=0.1$ the window widens to $0.0041<D<0.0318$, and the island closes near $\im\kappa=0.17$. Langevin simulations of the ring ($B=-0.2$) and of three populations with the same $\kappa$ reproduce the predicted growth rate and drift frequency of the contrast [Fig.~\ref{fig:nonrecip}(e)]. The two networks share only $\kappa$, and their contrasts grow at the same rate within statistical error. At $D=0.029$, just outside the reciprocal window, the contrast decays for $B=0$ but grows and travels for $B=-0.2$.

Beyond onset, the OA equations of the skewed ring give the phase diagram of Fig.~\ref{fig:nonrecip}(c)~\cite{SM}. The Hopf edges inherit the character of the pitchforks they continue (Sec.~\ref{sec:nonlinear}). At $\Gamma_-$ the bifurcation is supercritical: the contrast born there drifts at $\omega_H$, odd in $\im\kappa$ [Fig.~\ref{fig:nonrecip}(b)], and at $\im\kappa=0.1$ keeps a fixed shape down to $\Gamma\approx0.021$, where a secondary Hopf bifurcation modulates it~\cite{SM}. At $\Gamma_+$ and at the right edge of the island the bifurcation is subcritical, and below $\Gamma_+$ uniform order coexists with a traveling or modulated contrast. For larger $|\im\kappa|$ the ring settles instead into a rotating twisted state~\cite{Wiley2006}, $z\propto e^{2\pi ix}$ with $R=0$, whose winding follows the sign of $\im\kappa$. This state bifurcates from incoherence at $\Gamma=\tfrac12(c\re\kappa+s|\im\kappa|)$, so above $|\im\kappa|^*$ incoherence turns into it. It is linearly stable above the dotted line in Fig.~\ref{fig:nonrecip}(c), so that outside the purple region it coexists with the state reached from uniform order. The three populations likewise settle into a chiral state in which coherence circulates from population to population with period $\approx73$ [Fig.~\ref{fig:nonrecip}(f)], whereas reciprocal coupling gives stationary chimeras (Sec.~\ref{sec:nonlinear}). Traveling chimeras likewise appear for skewed kernels~\cite{Omel2019Travel,Omel2020Travel,Smirnov2024} and in nonreciprocal Kuramoto models~\cite{Chakraborty2025}. Section~\ref{sec:partII} returns to symmetric coupling.
\section{Eigenvector geometry under noise}
\label{sec:partII}

Sections~\ref{sec:partI} and~\ref{sec:bridge} dealt with the spectrum of the linearized dynamics. This section examines the left and right eigenvectors of the critical mode at the diffusive edges of the window. There the stationary state lies off the OA manifold, the critical mode is a simple real eigenvalue of a non-normal operator, and its eigenvectors can be read with fluctuation--response probes. At zero phase lag, $D$ is the equilibrium temperature of the ring~\cite{Chavanis}, and every probe defined below measures $T_e=D$; the eigenvector geometry governs how the phase lag breaks this equality. Synchronization gives the probe angle a physical meaning. Near the onset of collective oscillations the inferred temperature can depend on the reference frame~\cite{Risler2004}. Here a spatial pattern breaks rotational symmetry within an established collective rhythm~\cite{new_Fruchart,new_You,Suchanek2023}, and the rhythm provides the reference: a probe parallel to the mean phase vector detects local changes in coherence, and a perpendicular one detects local phase shifts.

\subsection{Directional probes}
\label{sec:probes}

\begin{figure*}[!t]
\centering
\includegraphics[width=\textwidth]{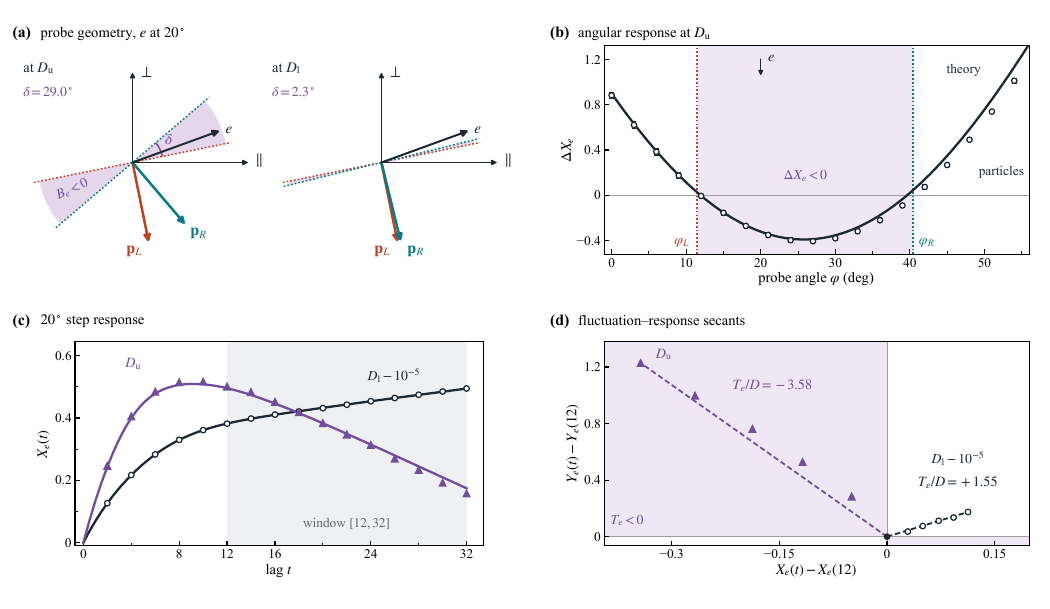}
\caption{A probe inside the sector between the two nulls reads a negative effective temperature (ring, $A=0.95$, $\beta=0.20$). (a) Excitation and detection directions $\mathbf p_L$ and $\mathbf p_R$ at $\Du$ and $\Dl$, relative to the collective phase. Dotted: their null lines. In the shaded sector of width $\delta$ the slow weight $B_e$ of Eq.~\eqref{eq:sign} is negative; it contains the $20^\circ$ probe $e$ at $\Du$ but not at $\Dl$. (b) Response projections over lags $[12,32]$ at $\Du$ versus probe angle: particles ($N=16\,384$, 24 runs; 95\% intervals) and linear theory. The shaded range between the nulls $\varphi_L$ and $\varphi_R$ is the sector of (a). (c) Step response to the $20^\circ$ probe at $\Dl-10^{-5}$ (circles) and $\Du$ (triangles); curves, linear theory, evaluated at $\Du+10^{-7}$ for the upper threshold. (d) Changes since lag 12, sampled every four time units. Dashed secants give the measured $T_e^{[12,32]}/D$ over the window in (c); shaded quadrants, $T_e<0$.}
\label{fig:temperature}
\end{figure*}

We take $N$ oscillators at $x_j=j/N$ on the ring of Eq.~\eqref{eq:phase} under Gaussian diffusion, at $A=0.95$ and $\beta=0.20$, where uniform order is unstable for $\Dl<D<\Du$ (Sec.~\ref{sec:bridge}). The construction applies to any contrast mode $\chi(x)$ of the coupling. On the ring we take the first spatial harmonic, $\kappa=A/2$, whose cosine and sine sectors are identical by reflection symmetry. With the collective phase $\Phi=\arg\sum_je^{\ii\theta_j}$ as reference and $\vartheta_j=\theta_j-\Phi$, the cosine component of the mode is
\begin{equation}
 \m_c=\frac{1}{N}\sum_j\cos(2\pi x_j)(\cos\vartheta_j,\sin\vartheta_j)^T.
 \label{eq:observable}
\end{equation}
To linear order its two entries measure local changes in synchrony and local phase shifts. A probe along $e=(\cos\varphi,\sin\varphi)^T$ adds the conjugate potential $-NhM_e$, with $M_e=e^T\m_c$. The directional effective temperature follows from the stationary connected autocorrelation $C_e(t)$ and the impulse response $\mathcal R_e(t)$,
\begin{equation}
 T_e(t)=-N\,\frac{\partial_t C_e(t)}{\mathcal R_e(t)},
 \label{eq:fdr}
\end{equation}
so a negative $T_e$ means that correlation loss and response have opposite signs. Over lags $[t_1,t_2]$ we use $T_e^{[t_1,t_2]}/D=\Delta Y_e/\Delta X_e$, built from the step response $X_e(t)=\int_0^t\mathcal R_e\,ds$ and the scaled correlation loss $Y_e(t)=N[C_e(0)-C_e(t)]/D$. The trace ratio sums each increment over two orthogonal probes before dividing.

\subsection{Response of the critical mode}
\label{sec:sign}

In the frame of the uniform state we write $a_n=U_n+u_n\cos(2\pi x)$ in the cosine sector. Let $u$ collect the real and imaginary parts of the $u_n$, and let $P$ extract half the first complex coefficient, so that $\m_c=Pu$. The linear dynamics are $\dot u=Lu+\F\mathbf h+\xi$ with $\mathbf h=he$. Only this spatial harmonic feeds back; higher ones see a fixed drive and obey $\re\lambda\le-D$ (Appendix~\ref{app:asymptotics}). The forcing matrix $\F$ and the noise covariance $(D/N)\Q$ satisfy $\F=\Q P^T/2$ (Appendix~\ref{app:projection}). Every conjugate probe with nonzero initial response therefore gives
\begin{equation}
 T_e(0^+)=D,
 \label{eq:initial}
\end{equation}
even without detailed balance. Near either threshold a simple real eigenvalue $\lambda_1=-k_{\rm s}$ approaches zero. Its left and right eigenvectors $l,r$ ($l^Tr=1$, $A\|Pr\|=1$) specify how the field excites the mode, $\p_L=\F^Tl$, and how the mode is detected, $\p_R=Pr$. Once fast modes decay,
\begin{equation}
 T_e^{\rm slow}\simeq D\Theta_e=D\,\frac{\sigma_\ell^2}{2}\frac{e^T\p_R}{e^T\p_L},\quad
 T_{\rm tr}\simeq D\,\frac{\sigma_\ell^2}{2}\frac{\|\p_R\|^2}{\p_L^T\p_R},
 \label{eq:slow_T}
\end{equation}
with $\sigma_\ell^2=l^T\Q l$. At $\alpha=0$, detailed balance gives $LC=CL^T$, with $C$ the stationary covariance, so $l\propto C^{-1}r$. Hence $\p_L\parallel\p_R$ and $\Theta_e=1$ for every probe~\cite{SM}. At $\beta=0.20$ the two directions are $2.3^\circ$ apart at $\Dl$ and $29.0^\circ$ apart at $\Du$.

The slow weight $B_e$, the coefficient of $e^{-k_{\rm s}t}$ in $\mathcal R_e$, uses the same direction to perturb and to read out,
\begin{equation}
 B_e=(e^T\p_R)(e^T\p_L)=e^T\mathsf B e,\qquad
 \mathsf B=\tfrac12(\p_R\p_L^T+\p_L\p_R^T).
 \label{eq:sign}
\end{equation}
Since $\det\mathsf B=-\det[\p_R,\p_L]^2/4$, rotating the probe produces both signs of the slow response if and only if $\p_L$ and $\p_R$ are noncollinear. For an angle $\delta$ between them, $B_e<0$ on an interval of width $\delta$ in each half turn [Fig.~\ref{fig:temperature}(a)]; at its boundaries faster modes take over. Eigenvector nonorthogonality limits how large the slow weight of either sign can be. In coordinates in which the noise is isotropic, the squared overlap factor~\cite{ChalkerMehlig1998,Fyodorov2025} $\OQ\geq1$ of the critical eigenvectors confines $B_e/\mathcal R_e(0^+)$ to $[(1-\sqrt{\OQ})/2,(1+\sqrt{\OQ})/2]$ (Appendix~\ref{app:projection}). A normal operator gives $T_e^{\rm slow}=D$ in every sensitive direction, so a negative slow weight certifies non-normality. At $\Du$ the $20^\circ$ probe gives $B_e/\mathcal R_e(0^+)\simeq-0.12$, which alone implies $\OQ\geq1.5$. At $\Dl$ the overlap is larger, yet the negative sector is much narrower (Table~\ref{tab:geometry}).

\begin{table}[tb]
\caption{Geometry of the critical mode at the two thresholds, evaluated from the stable uniform sides. The angle $\delta$ spans the negative sector in a half turn. The last column compares the slow weight with the initial impulse response at $20^\circ$. All entries use linear theory at $M=96$ phase harmonics (Sec.~S8 of Ref.~\cite{SM}).}
\label{tab:geometry}
\centering
\begin{tabular*}{0.96\columnwidth}{@{\extracolsep{\fill}}lrrr@{}}
\toprule
Threshold & $\OQ$ & $\delta$ & $B_{20^\circ}/\mathcal R_{20^\circ}(0^+)$ \\
\midrule
$\Dl$ & 3.6689 & $2.29^\circ$ & $+0.0653$\\
$\Du$ & 2.6959 & $28.96^\circ$ & $-0.1192$\\
\bottomrule
\end{tabular*}
\end{table}

At $\Du$ the pattern vanishes continuously while global coherence persists. Its unforced fluctuations look like those of an equilibrium critical point: the slow amplitude follows a Landau distribution~\cite{LiuUchidaCrit}, and the modulation scales as $S_{\rm rms}=0.3504\,N^{-1/4}$ in particle simulations without fitting (Sec.~S7). Probed directionally, the same mode is far from equilibrium. Equation~\eqref{eq:slow_T} gives $\p_R\simeq(0.68,-0.80)^T$ and $\p_L\simeq(0.065,-0.32)^T$, predicting $T_{\rm tr}/D=1.54$, $T_\parallel/D=4.40$, and $T_\perp/D=1.05$. Particle simulations at $N=16\,384$ over lags $[12,32]$, with the global-phase torque correction of Appendix~\ref{app:projection}, give $T_{\rm tr}/D=1.56$ (95\% interval $[1.51,1.62]$). The excitation and detection nulls lie at $11.5^\circ$ and $40.4^\circ$, and the measured $\Delta X_e$ is negative between $11.9^\circ$ and $40.7^\circ$ [Fig.~\ref{fig:temperature}(b)].

A step field samples all relaxation modes. Equation~\eqref{eq:sign} gives the sign of the slow term, while the step response contains both,
\begin{equation}
 \dot X_e(t)=B_e e^{-k_{\rm s}t}+\mathcal R_e^{\rm fast}(t).
 \label{eq:step_response_split}
\end{equation}
At $20^\circ$, $B_e\to+0.005$ at $\Dl$ and $-0.018$ at $\Du$ from the stable sides, yet $X_e$ initially rises in both cases [Fig.~\ref{fig:temperature}(c)]. At $\Du$, fast modes dominate at first ($\mathcal R_{20^\circ}^{\rm fast}(0^+)\simeq0.17$) and mask the negative slow weight until $X_{20^\circ}$ turns over near $t\simeq9$, as in the particle simulations. Over lags $12$ to $32$, $X_e$ keeps rising near $\Dl$ but falls at $\Du$ while staying positive [Fig.~\ref{fig:temperature}(d)]. The measured $T_e/D\simeq-3.58$ (95\% interval $[-3.75,-3.41]$) compares with $-3.64$ from finite-window theory and $-3.17$ from the isolated slow mode. A negative temperature is therefore compatible with an initially positive response and a positive diffusivity. Negative ratios also occur in aging systems~\cite{Mayer}; here they arise in a stationary rotating state. Just below $\Dl$, where the nulls lie at $11.5^\circ$ and $13.8^\circ$, the parallel, perpendicular, and $20^\circ$ probes all agree with finite-window theory within their $95\%$ intervals~\cite{SM}.

\subsection{Phase slips and strong phase lag}
\label{sec:lower}

The instability at $\Dl$ can be understood from phase slips. Near $\Dl$ most oscillators are trapped in a tilted periodic potential with barrier $\Delta V=2\gamma_{\rm loc}-2\Delta\arccos(\Delta/R)$, where $\Delta=-\Omega_h$ and $\gamma_{\rm loc}=\sqrt{R^2-\Delta^2}$. A local reduction in field strength lowers the barrier, and the resulting phase slips weaken local synchrony and reduce the field further. At the reference parameters this instability is subcritical. For $\beta\to0^+$ with $\tilde D=D/\beta^3\ll1$, the collective frequency shift raises $\Delta V/D$ to $2/(3\tilde D)+1+O(\tilde D)$, which gives a factor $e^{-1}$ in the susceptibility of the Kramers current~\cite{Kramers1940,Hanggi1990,Risken}. Imposing $\kappa J_R=1$ then yields (Appendix~\ref{app:asymptotics})
\begin{equation}
 \Dl(\beta)=\frac{2\beta^3\big[1+o(1)\big]}{3\big[\ln(1/\beta)+\ln\ln(1/\beta)+\ln(3\kappa /e)\big]}.
 \label{eq:Dl_scaling}
\end{equation}
The logarithm, which comes from the exponential sensitivity of the slip current to the barrier, forces $\Dl/\beta^3\to0$.

The same limit sharpens the probe geometry. Let $J_R+\ii J_I=\partial_\rho F(E\rho)|_{\rho=R}$ be the local response to a field of strength $\rho$ at fixed rotation frequency, with $E=e^{-\ii\alpha}$. The projected noise variance then cancels from the axial ratio (Appendix~\ref{app:asymptotics}),
\begin{equation}
 \frac{T_\parallel^{\rm slow}}{T_\perp^{\rm slow}}
 =\mathcal A\equiv\frac{\tan\varphi_R}{\tan\varphi_L}
 =-\frac{(1-\kappa )\tan\alpha}{\kappa J_I}.
 \label{eq:aniso_exact}
\end{equation}
At $\Du$ the drifting-branch current gives $J_I\propto-\beta$. At $\Dl$, motion within the well gives $J_I\simeq-\Delta/(R\gamma_{\rm loc})\sim-\beta^{-1}$, which cancels the divergence of $\tan\alpha$. Hence, as $\beta\to0^+$,
\begin{equation}
 \left.\frac{T_\parallel}{T_\perp}\right|_{\Du}\sim\frac{A}{4+A}\,\beta^{-2},\qquad
 \left.\frac{T_\parallel}{T_\perp}\right|_{\Dl}\to\frac{2-A}{A}.
 \label{eq:lag_scalings}
\end{equation}
At $\Du$ the nonreciprocal forcing becomes perpendicular to $\Phi$ ($\varphi_L=\beta\to0$), while the melting pattern becomes parallel to it ($\varphi_R\to\pi/2$); the negative-$T_e$ sector then opens to width $\pi/2$. At $\Dl$ the approach to the limit is nonmonotonic. At $\beta\simeq0.0161$ and $0.1112$, $\p_L$ and $\p_R$ align, so every probe gives the same slow-mode reading. The continuum theory confirms both limits, the first across four kernel contrasts, and particle simulations follow the finite-window anisotropy along $\Du$ (Sec.~S7).

\subsection{Closed-form geometry under Cauchy noise}
\label{sec:cauchygeom}

The sign test of Eq.~\eqref{eq:sign} needs only the response and the slow-mode projections, not the noise covariance, so it can be evaluated exactly on the Cauchy axis. On the uniform branch of Sec.~\ref{sec:collective}, a probe along $e$ acts as a field $\delta H=he^{i\varphi}\chi(x)$, which forces $\zeta$ along the OA tangent with $\F=\tfrac12\operatorname{diag}(1-\sigma,1+\sigma)$. The critical eigenvectors are those of $M_\kappa$, and at $\det M_\kappa=0$ their projections are
\begin{equation}
 \p_L\propto\begin{pmatrix}-\cos\alpha\\ \sin\alpha\end{pmatrix},\qquad
 \p_R\propto\begin{pmatrix}-(1-\kappa)(1-\sigma^2)\\ 2\sigma\sin2\beta\end{pmatrix}.
 \label{eq:cauchy_p}
\end{equation}
The excitation null thus lies exactly at $\varphi_L=\beta$, on both edges and for every $\kappa$, for any isotropic noise. A probe at $\varphi=\beta$ applies $\delta H=H_0\,i(h/R)\chi$, which only rotates the local field. The local response is then the stationary state rotated by the same angle, so the static response stays finite at the threshold and cannot excite the critical mode; under Gaussian diffusion, too, the null lies at $\beta=11.46^\circ$ on both edges. The detection null, the sector width, and the axial ratio follow in closed form,
\begin{equation}
\begin{aligned}
 \tan\varphi_R&=\frac{(1-\kappa)(1-\sigma^2)}{2\sigma\sin2\beta},\qquad
 \delta=|\varphi_R-\beta|,\\
 \mathcal A&=\frac{(1-\kappa)(1-\sigma^2)}{4\sigma\sin^2\beta},
\end{aligned}
 \label{eq:cauchy_geom}
\end{equation}
evaluated at $\sigma_\pm$ from Eq.~\eqref{eq:bounds}. At $\beta=0.20$ and $\kappa=0.475$, they give $\delta=4.62^\circ$ at $\sigma_+$ and $39.55^\circ$ at $\sigma_-$, against $2.29^\circ$ at $\Dl$ and $28.96^\circ$ at $\Du$ under Gaussian diffusion. As $\beta\to0^+$, the high-coherence edge gives $\mathcal A\to(1-\kappa)/\kappa$, the Gaussian limit of Eq.~\eqref{eq:lag_scalings} with $A=2\kappa$. The low-coherence edge gives $\mathcal A\simeq\gamma_0\beta^{-2}$ with $\gamma_0=\kappa/(1+\kappa)$, against the Gaussian prefactor $\kappa/(2+\kappa)$. The response geometry thus mirrors the thresholds (Sec.~\ref{sec:bridge}): identical limits at the high-coherence edge and a different prefactor at the low-coherence edge. Only signs, directions, and ratios between probes carry over; a temperature scale would also need the slow-mode noise amplitude, which Cauchy noise does not set through a diffusivity.

\subsection{Where the temperature returns}
\label{sec:limits}

Away from the window, the identification of noise with temperature returns at both ends of the noise axis (Appendix~\ref{app:highD}). As $D\to0^+$, phase slips are exponentially suppressed, the phase lag drops out of the linearized dynamics, and the ring becomes a reciprocal harmonic lattice with stiffness $\cos\alpha$, so that $T_e/D\to1$. Above $\Dc$ the first phase harmonic decouples exactly and obeys a rotating Ornstein--Uhlenbeck equation. Rotation can still reverse the instantaneous response, but the static ratio returns to unity as $T_{\rm stat}/D-1\sim A^2\sin^2\alpha/(16D^2)$. Together with Eq.~\eqref{eq:initial}, this confines the failure of the temperature analogy to the slow mode near the edges of the window.
\section{Discussion}
\label{sec:discussion}

Noise and the nonreciprocity of phase-lagged interactions together open a window in which synchronized order breaks a spatial or between-population symmetry; neither opens it alone, and the window is non-Hermitian in origin. Asymmetric coupling, a second nonreciprocity acting at the level of the network, cannot replace the phase lag; it widens the window and makes the stationary contrast travel as a chiral wave. The rescaled phase moments form two conjugate $\mathrm{SU}(1,1)$ ladders; noise determines how far up them the Ott--Antonsen tangent reaches, and contrast feedback along that tangent escapes reactive stabilization at weak order and dissipative stabilization at strong order only in between. Under Cauchy noise the spectral statement is exact, down to off-manifold bands whose hyperbolic damping leaves a trace in second-order fluctuations even on chimeras. Under Gaussian diffusion the spectral sequence, from a complex pair through an exceptional point to a growing real mode, persists without closed forms.

The window is controlled by the phase lag, the contrast eigenvalue, and the loss of coherence along the ladder rather than by the tail statistics of the noise. The criterion sees a network only through one coupling eigenvalue, real or complex, the unstable region connects the two noises as a single band, the same bifurcations open and close it, and it closes at nearly the same phase lag. This universality holds at the linear level. The edges are pitchforks only where a symmetry reverses the contrast mode, as for two populations and the ring; on a random regular network they are transcritical, and even the direction of a pitchfork depends on the coupling beyond $\kappa$~\cite{LiuUchidaCrit} (Appendix~\ref{app:networks}). Because Cauchy noise acts on the Ott--Antonsen manifold as Lorentzian frequency disorder, the Cauchy-noise results also describe the reentrant instabilities of heterogeneous populations~\cite{Laing2009,Kotwal2017,Floriach2025}; that the window survives Gaussian diffusion, which has no deterministic counterpart, shows that it does not rely on quenched disorder. Its edges are not lines of constant coherence, so the window reflects how noise damps the ladder of harmonics, and the noise form shows up mainly inside the broken state, in a chimera whose coherent core leaves the Ott--Antonsen manifold while its drifting arcs return to it.

The window also marks where phase diffusion stops acting as a temperature. At zero phase lag it opposes order monotonically and every probe infers $T_e=D$, because detailed balance makes the generator self-adjoint. The phase lag removes both properties through the two non-Hermitian features above: the spectrum opens the window, and at its edges the critical mode is excited and detected along different directions, so probes of the same mode infer different, even negative, temperatures. The identification survives at short times, where every conjugate probe gives $T_e(0^+)=D$ even without detailed balance, and at weak noise, where the phase lag drops out of the harmonic lattice and reciprocity returns. With asymmetric coupling the harmonic lattice itself stays non-normal, so whether $T_e=D$ returns at weak noise remains open. The non-normal critical mode thus connects the window to nonreciprocal phase transitions, where the geometry of eigenvectors rather than eigenvalues also governs dynamics and fluctuations~\cite{new_Fruchart,Suchanek2023}. Asymmetric coupling extends this connection to the spectrum: it moves the exceptional point off the real parameter axis and changes the pitchfork into a Hopf bifurcation, so that a traveling or circulating contrast replaces the stationary chimera.

Several tests are within reach. Under Cauchy noise the tangent plane of the Ott--Antonsen manifold is invariant, so $C_\Upsilon(\tau)$ filters out the slow collective modes exactly to linear order and extracts the transverse relaxation off the manifold directly from recorded phases, for instance in electrochemical oscillator arrays~\cite{Kiss2002,WickramasingheKiss2014}; with injected heavy-tailed phase noise it would test the hyperbola law itself. Gaussian or thermal phase noise couples the transverse bands back into the tangent pair (Sec.~\ref{sec:gaussbreak}), so there $C_\Upsilon$ removes the slow modes only approximately, and a test of the $j^2$ damping of the bands must allow for this leakage. Rings with short-range or power-law coupling could test the sign criterion beyond mean field~\cite{Risler2004,Bae2026,Young2026}, and tracking a wandering chimera~\cite{Omel2010} would separate its coherent core from its drifting arcs. Under heavy-tailed noise a fluctuation theory for the slow-mode amplitude, and with it a temperature scale, remains to be formulated. In two or more dimensions several spatial modes can become critical together; coupled-mode extensions could show how noise shapes spiral, spot, and stripe chimeras~\cite{Martens2010,Omel2012,LiuUchidaDefects}, multipopulation chimeras~\cite{new_PA,Abrams2008TwoPop,Martens2010Triangle}, and oscillators with higher-order interactions~\cite{Skardal2020,Skardal2019}.

Finally, the algebra behind these results is not specific to classical oscillators. The two conjugate $\mathrm{SU}(1,1)$ ladders, the non-Hermitian effective Hamiltonian, and the biorthogonal geometry of the critical mode, $\p_L\nparallel\p_R$, form the same mathematical skeleton as driven-dissipative quantum systems, from the spectral theory of Liouvillians~\cite{Minganti2018} to polariton condensates~\cite{Carusotto2013} and arrays of quantum limit-cycle oscillators. For large photon numbers, weakly coupled driven-dissipative quantum limit-cycle oscillators reduce to the Kuramoto--Sakaguchi problem studied here: the ratio of coherent to dissipative coupling, together with the Kerr nonlinearity, sets the phase lag, and quantum noise acts as Gaussian phase diffusion inversely proportional to the photon number~\cite{LeeSadeghpour2013,Walter2014}. The resolvent and non-normal analysis developed here should therefore carry over to open quantum synchronization.

\begin{acknowledgments}
Support from GP-Spin at Tohoku University is gratefully acknowledged. Thanks to OpenAI GPT-6.3 Astra and Claude Opus 5.5 for assistance with the proof of the spectral statement and with editing the manuscript. The author verified all derivations, code, and results and takes full responsibility for the content.
\end{acknowledgments}

\appendix

\section{Local diagonalization and time-dependent squeezing}
\label{app:local}

For $u_n=a_n-U_n$, normalization enforces $u_0=0$. In Eq.~\eqref{eq:hierarchy}, the $u_{n-1}$ coefficient is $nH_h/2$; dividing by $\sqrt n$ converts it to $\tfrac12 H_h\sqrt{n(n-1)}$ in the weighted coordinates $v_n=u_n/\sqrt n$. Introducing two bosonic modes $\hat a,\hat b$,
\begin{equation}
 K_+=\hat a^\dagger\hat b^\dagger,\quad K_-=\hat a\hat b,\quad
 K_0=\tfrac12(\hat a^\dagger\hat a+\hat b^\dagger\hat b+1),
\end{equation}
the sector with occupation imbalance $\hat a^\dagger\hat a-\hat b^\dagger\hat b=1$ reproduces Eq.~\eqref{eq:H}. While the noiseless generator is Hermitian, for $\Gamma>0$ it lies in the complexified algebra $\mathfrak{sl}(2,\mathbb C)$. Define
\begin{equation}
 \begin{gathered}
 \zf=\frac{-i\bar H_h}{\td+\tg},\qquad h=1-\zs\zf,\\
 b'=\frac{\hat b-\zs\hat a^\dagger}{\sqrt h},\qquad
 b^\sharp=\frac{\hat b^\dagger-\zf\hat a}{\sqrt h},
 \end{gathered}
\end{equation}
with $|\zf|=|\zs|<1$. Although $b'$ and $b^\sharp$ are not mutual adjoints, they obey $[b',b^\sharp]=1$. Using $\zs\zf=(\td-\tg)/(\td+\tg)$ on this sector gives
\begin{equation}
 \HH_h^{(\Gamma)}=-\tg(1+b^\sharp b'),\quad
 \ket{R_1}=\ket{t_{\zs}},\quad
 \bra{L_1}=\frac{h^2}{d_{\zs}^2}\bra{t_{\overline{\zf}}}.
 \label{eq:dual}
\end{equation}
Direct action confirms $b'\ket{R_1}=0$ and $\bra{L_1}b^\sharp=0$, while summing the geometric series yields $\braket{L_1|R_1}=1$ (using $d_{\overline{\zf}}=d_{\zs}$).

For a prescribed time-dependent field $H(t)$, take the evolving tangent ansatz $\ket v=A(t)\sum_{n\ge1}\sqrt n\,z^{n-1}\ket{n,n-1}$. Dividing its local evolution under $\HH_h^{(\Gamma)}$ by $A\sqrt n\,z^{n-1}$ gives
\begin{equation}
 \frac{\dot A}{A}+(n-1)\frac{\dot z}{z}
 =in\td+\frac{(n-1)H}{2z}-\frac{(n+1)\bar H z}{2}.
\end{equation}
Equating the coefficients of $n-1$ yields Eq.~\eqref{eq:OA} (extended to $z=0$ by continuity), while the $n$-independent remainder gives the fixed-field tangent equation $\dot A/A=i\td-\bar H z$. Restoring the field variation $\delta H$ produces precisely the rank-one feedback in Eq.~\eqref{eq:select}.

Under Gaussian diffusion the two feedback profiles of Sec.~\ref{sec:ladder} are independent over $\mathbb C$ on the first three rungs of a stationary uniform state. Proportionality would require $U_3=U_2U_1$ and $U_4=U_2^2$, since $U_0=1$. Dividing the stationary Eq.~\eqref{eq:hierarchy} by $n$ and subtracting $U_2$ times row~1 from row~3 gives $2DU_1U_2=0$, so $U_2=U_3=0$, which contradicts $H_hU_1\ne0$ in row~2.

\section{Spectrum on a nonuniform background}
\label{app:spectrum}

Take $\Gamma>0$ and a bounded stationary field $H_h(x)$. Writing $r=|\zs|$ in the stationary Eq.~\eqref{eq:OA} yields $2\Gamma r\le\|H_h\|_\infty(1-r^2)$, so $r\le r_{\max}<1$ uniformly in $x$, and the oblique projection $\Pi=\ket{R_1}\bra{L_1}$ is uniformly bounded. Decompose
\begin{equation}
 \ket v=\frac{\zeta}{d_{\zs}}\ket{R_1}+\ket{v_\perp},\quad
 \zeta=d_{\zs}\braket{L_1|v},\quad u_1=\zeta+(v_\perp)_1,
\end{equation}
so $\zeta$ isolates the tangent contribution to $u_1$. Because $(1-\Pi)\ket{f_-}=(1-\Pi)\ket{f_+}=0$, the transverse complement $\ket{v_\perp}$ receives no feedback. Defining $E=\operatorname{diag}(e^{-i\alpha},e^{i\alpha})$ with $\K$ acting componentwise, the top block in $(\zeta,\bar\zeta)^T$ coordinates reads
\begin{equation}
 \HH_{\rm OA}=
 \begin{pmatrix}-\tg&0\\0&\overline{\tg}\end{pmatrix}
 +\frac i2\begin{pmatrix}1&-\zs^2\\-\bar z_*^2&1\end{pmatrix}\K E,
 \label{eq:proj}
\end{equation}
while applying the same feedback matrix to the bare first components $((v_\perp)_1,(\bar v_\perp)_1)^T$ gives $\mathcal V_{\rm in}$. Crucially, the factors $d_{\zs}$ cancel pointwise before spatial coupling acts.

Establishing the full spectrum requires no bounded similarity transform over all excited rungs. At each $x$, let $L=-i\HH_h^{(\Gamma)}$ on $\ell^2$ with the closed-form factorization
\begin{equation}
 -L=K_0^{1/2}(\Gamma\mathbf1+iB)K_0^{1/2},\quad
 B=K_0^{-1/2}\HH_h^{(0)}K_0^{-1/2}.
\end{equation}
Here $\ell^2$ has the norm $\sum_n|v_n|^2=\sum_n|u_n|^2/n$. Since the tridiagonal operator $B$ is bounded and self-adjoint, $\Gamma\mathbf1+iB$ has a bounded inverse; compactness of $K_0^{-1/2}$ then implies that $L$ has compact resolvent~\cite{Kato1995}. Mapping $\ket v$ to $f(w)=\sum_{n\ge1}\sqrt n\,v_n w^{n-1}$ gives an isometry onto the Bergman space $A^2(\mathbb D)$ with normalized area measure $d^2w/\pi$, where $Lf=\partial_w(Vf)$ and
\begin{equation}
 V(w)=i\td w+\tfrac12(H_hw^2-\bar H_h)
 =\tfrac i2(\td+\tg)(w-\zf)(1-\zs w).
\end{equation}
For each $j\ge1$, $f_j(w)=(w-\zf)^{j-1}/(1-\zs w)^{j+1}$ is a regular eigenfunction with eigenvalue $jV'(\zf)=ij\tg$. For $(L-ij\tg)g=f_j$, matching powers of $w-\zf$ inductively forces $g_m=0$ for $0\le m\le j-2$, leaving a vanishing $(w-\zf)^{j-1}$ coefficient on the left against $h^{-(j+1)}\ne0$ on the right; hence every eigenvalue is algebraically simple, and removing $\Pi$ removes the $j=1$ level exactly.

On $L^2(dx)$ valued in the doubled ladder space, the complementary block acts pointwise, so its spectrum $\mathcal B$ is the closure of the union over $j\ge2$ of the essential ranges of $ij\tg(x)$ and $-ij\overline{\tg(x)}$ (ordinary sets for finitely many populations). Outside $\mathcal B$, the complementary resolvents are uniformly bounded by norm continuity of the local inverses and projections on the compact essential range of $H_h$, with only finitely many levels entering any bounded spectral region since $\im\tg\ge\Gamma$. At any point of $\mathcal B$, localized adjoint eigenvectors of the complementary fibers furnish approximate adjoint eigenvectors in the lower component of the triangular operator, while off $\mathcal B$ Schur complementation applies. Hence
\begin{equation}
 \operatorname{spec}(-i\HH_{\rm eff})=
 \operatorname{spec}(-i\HH_{\rm OA})\cup\mathcal B .
 \label{eq:spec}
\end{equation}

At fixed $H_h$ and $\Delta>0$, writing $\eta=\sqrt{|H_h|^2-\Delta^2}$ on the locked side yields the $\Gamma\to0^+$ asymptotics
\begin{equation}
 \tg=\begin{cases}
 \gamma+i\Gamma\Delta/\gamma+O(\Gamma^2),& |H_h|<\Delta,\\
 (1+i)\sqrt{\Delta\Gamma}+O(\Gamma^{3/2}),& |H_h|=\Delta,\\
 i\eta+\Gamma\Delta/\eta+O(\Gamma^2),& |H_h|>\Delta .
 \end{cases}
\end{equation}
On a drifting arc $\Delta/\gamma$ matches the limiting mean rung $\nb$, whereas the expansions are nonuniform at the locking boundary $|H_h|=\Delta$. Inside the locked core, $\zf$ need not approach $\bar z_*$ and the oblique projection need not remain bounded, so Eq.~\eqref{eq:spec} does not claim spectral convergence to the singular noiseless limit. By contrast, for strictly drifting noiseless states bounded away from locking, the unitary squeeze yields Eq.~\eqref{eq:spec} directly, with purely imaginary transverse bands consistent with the absence of general attraction to the OA manifold~\cite{Engelbrecht2020}.

\section{Entropy balance and the two thresholds}
\label{app:collective}

Let $\avg{\cdot}$ denote the average over populations or positions. The mean phase entropy relative to a uniform phase density is
\begin{equation}
 \mathcal S=-\avg{\int_0^{2\pi} f\ln(2\pi f)\,d\vartheta}.
\end{equation}
For the OA density $2\pi f=d_z/|1-ze^{-i\vartheta}|^2$, averaging $\ln|1-ze^{-i\vartheta}|^2$ against $f$ gives $2\ln d_z$ by the Poisson integral formula. Hence $\mathcal S=\avg{\ln d_z}$~\cite{Akaoka2022}. Multiplying Eq.~\eqref{eq:OA} by $\bar z$ and adding its complex conjugate yields
\begin{equation}
\begin{aligned}
 \partial_t |z|^2&=-2\Gamma|z|^2+d_z\re(\bar z H),\\
 \partial_t\ln d_z&=2\Gamma\sinh^2\xi-\re(\bar z H),
\end{aligned}
\end{equation}
where $\sinh^2\xi=|z|^2/d_z$. Since $\K$ is self-adjoint, $\avg{\bar z\K z}$ is real. Substituting $H=e^{-i\alpha}\K z$ and averaging gives
\begin{equation}
 \dot{\mathcal S}=2\Gamma\avg{\sinh^2\xi}-c\avg{\bar z\K z}.
 \label{eq:entropy}
\end{equation}
The noise term is proportional to the mean boson-pair occupation in $\ket{C_z}$. For $\Gamma=0$, integration by parts in the continuity equation gives the same balance for any smooth positive phase density~\cite{Alexandrov2023,Nordenfelt2015}. Thus $\dot{\mathcal S}=0$ when $\Gamma=c=0$.

At incoherence the first moment grows at rate $-\Gamma+c\kappa/2$ and higher moments decay for $\Gamma>0$. For $c>0$, the uniform mode crosses first at $\gs=c/2$. With $z=r e^{i\phi}$ spatially uniform, Eq.~\eqref{eq:OA} gives $\dot r=r[c(1-r^2)/2-\Gamma]$ and $\dot\phi=\Delta-s(1+r^2)/2$. On the stationary ordered branch, Eqs.~\eqref{eq:tangent} and~\eqref{eq:uniform} relate the noise ratio to the squeezed vacuum weight,
\begin{equation}
 \frac{\Gamma}{\gs}=1-r^2=e^{\mathcal S}=|\braket{0,0|C_r}|^2 .
 \label{eq:vacuum}
\end{equation}

Substituting the uniform stationary state into Eq.~\eqref{eq:proj} yields Eq.~\eqref{eq:matrix}. Writing $N=M_\kappa+g_\kappa\mathbf1$ and $\Sigma=\operatorname{diag}(1,-1)$, one verifies $N^\dagger\Sigma+\Sigma N=0$ and $4N^2=(\kappa^2\sigma^2-a_\kappa^2)\mathbf1$. At the interior coalescence $\sigma=\sigma_{\rm EP}$, $N\ne0$ while $N^2=0$, confirming an EP2 (at $\alpha=0$, the $\sigma=0$ degeneracy is semisimple). Factoring the determinant using $1\pm\sigma$ gives
\begin{equation}
 4\det M_\kappa=(1-\kappa)(1-\sigma^2)
 \left(\nb c^2+\frac{s^2}{\nb}-\kappa\right).
\end{equation}
For $0<\kappa<1$, instability requires the final factor to be negative. Over $\nb\ge1$, its minimum occurs at $\nb=1$ for $\alpha\le\pi/4$ (where it equals $1-\kappa>0$) and at $\nb=\tan\alpha$ for $\pi/4<\alpha<\pi/2$, where the minimum is $\sin(2\alpha)-\kappa$. At $\beta=0$, the criterion reduces to $\kappa\nb>1$.

\section{Moment projection, conjugate torque, and short-time identity}
\label{app:projection}

For finite-$N$ particle simulations on a synchronized background ($R>0$), the conjugate field acts on phases measured relative to $\Phi$, which moves when any oscillator moves. Set $f_c(x)=\cos(2\pi x)$, $\tau_j=-f_c(x_j)\sin(\vartheta_j-\varphi)$, and $\bar\tau=N^{-1}\sum_k\tau_k$. Since $\partial_{\theta_j}\Phi=\cos\vartheta_j/(NR)$, the exact conjugate torque generated by $-NhM_e$ is
\begin{equation}
 -\partial_{\theta_j}(-NhM_e)
 = h\left(\tau_j - \bar\tau\,\frac{\cos\vartheta_j}{R}\right),
 \label{eq:app_torque}
\end{equation}
whose second term ensures zero net torque as required by global phase invariance.

For the phase moments of Eq.~\eqref{eq:hierarchy}, let $u$ collect the real and imaginary parts of the cosine coefficients $2\langle f_c e^{\ii n\vartheta}\rangle$, so $\m_c = Pu$ with $P=(I_2,0,\dots)/2$. Linearizing Eq.~\eqref{eq:hierarchy} with $\gamma_n=Dn^2$ and $\delta H = \kappa e^{-\ii\alpha}\delta a_1^{(c)}$ yields the first spatial block $L$. On the uniform background $\bar\tau=0$, the leading torque is $f_c\mathbf h^T d_1$, where $\mathbf h=he$ and $d_n=n(-\sin n\vartheta,\cos n\vartheta)^T$. Applying It\^o's formula and $\langle f_c^2\rangle_x=1/2$ produces
\begin{align}
 \dot u &= Lu + \F\mathbf h + \xi, \nonumber\\
 \langle\xi(t)\xi(t')^T\rangle &= (D/N)\Q\,\delta(t-t'), \nonumber\\
 \Q_{nm} &= 4\langle d_n d_m^T\rangle_*, \qquad \F = \tfrac{1}{2}\Q P^T.
 \label{eq:app_linear}
\end{align}
The sine sector has identical covariance and zero cross covariance with the cosine sector at linear order.

On any stable uniform branch, the stationary covariance $\Sigma=(N/D)\langle uu^T\rangle$ obeys $L\Sigma+\Sigma L^T=-\Q$. With $a=P^Te$, the impulse response and correlation derivative for $t>0$ are
\begin{equation}
 \mathcal R_e(t)=a^T e^{Lt}\F e,\quad
 -\frac ND\partial_t C_e(t)=-a^T e^{Lt}L\Sigma a.
 \label{eq:app_prop}
\end{equation}
At $t=0^+$, the Lyapunov identity and $\F=\Q P^T/2$ give $-a^TL\Sigma a = a^T\Q a/2 = a^T\F e$, proving Eq.~\eqref{eq:initial} regardless of detailed balance. Once fast modes decay, $e^{Lt}\simeq e^{-k_{\rm s}t}rl^T$ ($k_{\rm s}=-\lambda_1>0$), so $C_e(t)\simeq (D\sigma_\ell^2/2k_{\rm s}N)(e^T\p_R)^2 e^{-k_{\rm s}t}$ and $\mathcal R_e(t)\simeq (e^T\p_R)(e^T\p_L)e^{-k_{\rm s}t}$, directly giving Eq.~\eqref{eq:slow_T}.

\emph{Overlap bound.} At a finite harmonic cutoff $M$ with positive definite $\Q$, write $\Q=C C^T$ and transform to coordinates with isotropic noise. Define $v=C^{-1}r$, $w=C^T l$, and $b_e=C^TP^Te$. Then $w^Tv=1$ and the squared eigenvector overlap factor~\cite{ChalkerMehlig1998} in this metric is
\begin{equation}
 \OQ=\|v\|^2\|w\|^2=(r^T\Q^{-1}r)(l^T\Q l)\geq 1.
 \label{eq:overlap}
\end{equation}
Using $\F=\Q P^T/2$, we obtain
\begin{equation}
 \frac{1-\sqrt{\OQ}}{2}\leq
 \frac{B_e}{\mathcal R_e(0^+)}
 =\frac{(b_e^Tv)(b_e^Tw)}{\|b_e\|^2}
 \leq\frac{1+\sqrt{\OQ}}{2}.
 \label{eq:ovbounds}
\end{equation}
The bounds are the extremal eigenvalues of $(vw^T+wv^T)/2$. If $C^{-1}LC$ is normal, left and right eigenvectors at a simple real pole are parallel, so $\OQ=1$, $\Q l=\sigma_\ell^2r$, and $T_e^{\rm slow}=D$ in every sensitive direction. A negative slow weight therefore certifies non-normality; the converse fails because the accessible $b_e$ span only the probe subspace, so non-Hermiticity alone cannot predict the sign.

\section{Spatial thresholds and directional response}
\label{app:asymptotics}

\subsection{Local damping and collective feedback}

Let $u_n$ denote a sine or cosine coefficient of $\delta a_n$ at spatial mode $m\ge1$. Normalization fixes $U_0=1$ and $u_0=0$. At fixed drive $H_h=ER$, $E=e^{-\ii\alpha}$, Eq.~\eqref{eq:hierarchy} gives
\begin{equation}
\begin{aligned}
 (L_{\rm loc}u)_n={}&-(Dn^2+\ii n\Omega_h)u_n\\
 &+\tfrac n2(H_hu_{n-1}-\overline H_h u_{n+1}).
\end{aligned}
 \label{eq:app_local_operator}
\end{equation}
Set $|\psi\rangle=\sum_{n\geq1}(u_n/\sqrt n)|n,n-1\rangle$, with the two-mode generators of Appendix~\ref{app:local}. On $|n,n-1\rangle$, $K_0$ has eigenvalue $n$ and $K_+$ raises $n$ with amplitude $\sqrt{n(n+1)}$~\cite{Shaterzadeh2008}. In $\HH_h^{(D)}$ the pair and rotation terms are Hermitian. The loss $-\ii DK_0^2=-\ii C^\dagger C/2$ corresponds to $C=\sqrt{2D}\,K_0$~\cite{Dalibard1992}. Projecting onto $1\le n\le M$ sets $u_{M+1}=0$ in the last row. At fixed drive,
\begin{equation}
\mathcal E_M\!=\!\sum_{n=1}^M\frac{|u_n|^2}{n},\;
 \dot{\mathcal E}_M=-2D\sum_{n=1}^M n|u_n|^2\!\leq\!-2D\mathcal E_M .
 \label{eq:app_damping_bound}
\end{equation}
In the full hierarchy $\dot{\mathcal E}_M$ includes the boundary term $-\operatorname{Re}(\overline H_h\,\overline u_M u_{M+1})$, which vanishes as $M\to\infty$ for $\sum_{n\ge1}n^3|u_n|^2<\infty$. Thus $\operatorname{Re}\lambda\le-D$ for every local eigenvalue. For $D>0$ and $H_h\ne0$, the coupling mixes harmonics with unequal damping rates, so $L_{\rm loc}$ is non-normal in the weighted inner product despite the decay bound.

The kernel's Fourier coefficient $\kappa _m$ sets $\delta H_m=\kappa _m E u_1$. In real coordinates $2Pu$ represents $u_1$ and $O(\alpha)$ rotates by $\alpha$. The drive and the probe enter through the same matrix $\F$, giving
\begin{equation}
 L_m=L_{\rm loc}+2\kappa _m \F O(-\alpha)P .
 \label{eq:app_feedback_operator}
\end{equation}
This feedback has rank at most two. It involves both $u_1$ and $\overline u_1$, so the collective Hamiltonian acts on two conjugate sectors (Sec.~S8 of Ref.~\cite{SM}). Its eigenfrequencies are $\varepsilon=\ii\lambda$. Since $\kappa _1=\kappa $ and $\kappa _m=0$ for $m\geq2$, only $L_1=L$ can drive a spatial instability at $D>0$. This bound does not exclude finite-amplitude multiheaded patterns.

\subsection{Stationary response}

For $D>0$ the local operator is invertible on the weighted space. Factoring out $-DW$ on the right leaves the identity plus a compact tridiagonal operator with entries $O(1/n)$, and the decay bound excludes a nullvector.
For a static probe, the first spatial mode satisfies
\begin{equation}
 0=L_{\rm loc}u+\F\big[\kappa O(-\alpha)\delta z+\mathbf h\big],
 \qquad \delta z=2Pu .
 \label{eq:app_static_probe}
\end{equation}
Thus the local susceptibility to a change in the coupling field is $J=-2P L_{\rm loc}^{-1}\F O(-\alpha)$. Let $F(H)$ be the stationary single-oscillator first moment at fixed $D$ and $\Omega_h=-\Delta$, so $F(ER)=R$. Writing $J_R+\ii J_I=\partial_\rho F(E\rho)|_{\rho=R}$ and using $F(e^{\ii\phi}H)=e^{\ii\phi}F(H)$ gives the stationary first-mode response
\begin{equation}
 (I-\kappa J)\delta z = J O(\alpha)\mathbf h, \qquad
 J = \begin{pmatrix} J_R & 0 \\ J_I & 1 \end{pmatrix}.
 \label{eq:app_jac}
\end{equation}
At both stationary crossings, $\Du$ and $\Dl$, $\kappa J_R=1$. The right nullvector of $I-\kappa J$ and left nullvector $(1,0)^T$ yield $p_{R,\perp}/p_{R,\parallel}=\kappa J_I/(1-\kappa )$ and $p_{L,\perp}/p_{L,\parallel}=-\tan\alpha$, which combine with Eq.~\eqref{eq:slow_T} to give Eq.~\eqref{eq:aniso_exact}.

\subsection{Upper threshold}

Set $\eta=\vartheta+\alpha$, $v=\Delta-\rho\sin\eta$, and $\gamma=(\Delta^2-\rho^2)^{1/2}$. On the drifting branch ($\Delta>\rho>0$), writing the periodic density as $w/\!\int w$ with $(v-D\partial_\eta)w=1$ gives $w=w_0+Dw_0'/v+O(D^2)$ ($w_0=1/v$) and
\begin{equation}
 F(E\rho)=e^{\ii\beta}\!\left[\frac{\rho}{\Delta+\gamma}-\frac{\ii D\rho}{2\gamma^2}+O(D^2)\right].
 \label{eq:app_drift}
\end{equation}
Zero-noise neutrality yields $R_0^2=(1-\kappa )/(1+\kappa )$, $\gamma_0=\kappa /(1+\kappa )$, and $\Du\sim 2\gamma_0^2\beta$. Differentiating Eq.~\eqref{eq:app_drift} at fixed $(D,\Delta)$ and imposing $\kappa J_R=1$ gives $J_I = \beta/\kappa  - \Du(\Delta_0^2+R_0^2)/(2\gamma_0^4)+o(\beta)\sim -[(1-\kappa )(2+\kappa )/\kappa ^2]\beta$, yielding the first limit in Eq.~\eqref{eq:lag_scalings}.

\subsection{Lower threshold}

On the locked branch ($\rho>\Delta$), the tilted washboard potential $V(\eta)=-\Delta\eta-\rho\cos\eta$ has minimum $\eta_+=\arcsin(\Delta/\rho)$, maximum $\eta_-=\pi-\eta_+$, curvature $\gamma_{\rm loc}=\sqrt{\rho^2-\Delta^2}$, and barrier $\Delta V=2\gamma_{\rm loc}-2\Delta\arccos(\Delta/\rho)$. Expanding inside the well in the scaling $\beta\to 0^+$ with $\tilde D=D/\beta^3\ll 1$ gives $\langle(\delta\eta)^2\rangle_{\rm well}=D/\gamma_{\rm loc}$ and $\langle\delta\eta\rangle_{\rm well}=\Delta D/(2\gamma_{\rm loc}^2)$. Setting $\theta_+=\beta-\arccos(\Delta/\rho)$,
\begin{equation}
 F^{\rm well}(E\rho)=e^{\ii\theta_+}\!\left[1-\frac{D}{2\gamma_{\rm loc}}+\ii\frac{\Delta D}{2\gamma_{\rm loc}^2}+O(\tilde D^2)\right].
 \label{eq:app_well}
\end{equation}
Imposing $\operatorname{Im}F(ER)=0$ shifts $\gamma_{\rm loc}=\beta[1+\tilde D/2+O(\tilde D^2)]$, deepening the barrier to $\Delta V/D = 2/(3\tilde D)+1+O(\tilde D)$. While the in-well slope is subleading ($J_R^{\rm well}\simeq\tilde D/2\ll 1$), integrating the constant flux equation $v p_D - D\partial_\eta p_D = J_D$ gives the exact identity $\langle\sin\eta\rangle_D = (\Delta - 2\pi J_D)/\rho$ with Kramers current~\cite{Kramers1940,Hanggi1990} $J_D\sim (\gamma_{\rm loc}/2\pi)e^{-\Delta V/D}$. Using $\partial_\rho \Delta V=2\gamma_{\rm loc}/\rho$, the phase-slip susceptibility is
\begin{equation}
 J_R^{\rm slip} = \frac{2}{e\,\beta\tilde D}\exp\!\left(-\frac{2}{3\tilde D}\right)\!\big[1+O(\tilde D,\beta\ln\tilde D^{-1})\big].
 \label{eq:app_slip}
\end{equation}
Inverting $\kappa J_R^{\rm slip}=1$ yields Eq.~\eqref{eq:Dl_scaling}. Meanwhile, differentiating $\operatorname{Im}F^{\rm well}$ with $\partial_\rho\theta_+=-\Delta/(\rho\gamma_{\rm loc})$ dominates $J_I\simeq -\Delta/(R\gamma_{\rm loc})\sim -\beta^{-1}$, yielding the second limit in Eq.~\eqref{eq:lag_scalings}~\cite{SM}.

\section{Exact four-dimensional reduction and \texorpdfstring{$D\to 0^+$}{zero-noise} chimera continuation}
\label{app:lowD}

For $Z(x)=\rho(x)e^{\ii\psi(x)}$, define the tilted potential $V(\eta)=-\Delta\eta-\rho\cos\eta$ and set $\eta=\vartheta-\psi(x)+\alpha$ in the frame rotating with the pattern. At $D>0$ the stationary density has the Stratonovich--Risken form~\cite{Stratonovich1967,Risken}
\begin{equation}
\begin{aligned}
p_D(\eta;\rho,\Delta)&=\frac{w_D(\eta)}{\int_0^{2\pi}w_D(\eta')\,d\eta'},\\
 w_D(\eta)&=\int_0^{2\pi}\!e^{[V(\eta+\xi)-V(\eta)]/D}\,d\xi.
\end{aligned}
 \label{eq:app_SR}
\end{equation}
Defining $h_D(\rho,\Delta)=(-\ii e^{\ii\beta})\int_0^{2\pi}e^{\ii\eta}p_D(\eta;\rho,\Delta)\,d\eta$, the finite-rank cosine kernel restricts every even stationary mean field exactly to $Z(x)=R_0+A(c_1+\ii s_1)\cos(2\pi x)$ and reduces the continuum Fokker--Planck equation without truncation to four real equations $\mathcal G_D(X)=0$ for $X=(R_0,c_1,s_1,\Delta)$:
\begin{equation}
\begin{pmatrix} R_0 \\ c_1+\ii s_1 \end{pmatrix}
 =\!\int_0^1\!\begin{pmatrix} 1 \\ \cos\!(2\pi x) \end{pmatrix}\!
 \frac{Z(x)}{\rho(x)}h_D(\rho(x),\Delta)\,dx.
 \label{eq:app_4D}
\end{equation}
As $D\to 0^+$, Laplace's method on Eq.~\eqref{eq:app_SR} selects $p_D\to (\gamma/2\pi)v^{-1}$ (the Ott--Antonsen Poisson kernel) for $\rho<\Delta$, $p_D\rightharpoonup\delta(\eta-\eta_+)$ for $\rho>\Delta$, and $p_D\rightharpoonup\delta(\eta-\pi/2)$ across the $O(D^{1/3})$ turning-point layer at $\rho=\Delta$, so $\mathcal G_0(X)=0$ recovers the exact Abrams--Strogatz equation~\cite{Abrams}. For any nondegenerate chimera solution $X_0$ ($\det\nabla_X\mathcal G_0(X_0)\neq 0$) with transverse turning points $\rho_0'(x_*)\neq 0$, the $|\Delta-\rho(x)|^{-1/2}$ derivative singularity is $L^1$-integrable and the $O(D^{2/3})$ boundary layer contributes $O(D^{1/3})\to 0$ to $\nabla_X\mathcal G_D$. Dominated convergence and the implicit function theorem guarantee a unique continuous branch $X(D)\to X_0$ as $D\to 0^+$, with principal-value cancellation of $1/(\rho-\Delta)$ poles across $x_*$ ensuring $X(D)-X_0=O(D)$~\cite{SM}.

On the chimera branch, fix the local field and rotation frequency and take the stationary limit first. As $D\to0^+$ the density approaches the inverse-speed Poisson kernel on drifting arcs~\cite{Abrams,OA2008} and a point mass at the stable phase on locked arcs. Both give $a_n-a_1^n\to0$ for each fixed $n$. This stationary limit implies no general attraction to OA at $D=0$~\cite{Engelbrecht2020}.

The ladder distinguishes this stationary limit from attraction. At each position the OA tangent has squared norm
\begin{equation}
 \sum_{n\ge1}\frac{|\delta a_n|^2}{n}
 =\frac{|\delta z|^2}{(1-|z|^2)^2}.
 \label{eq:oa_tangent_norm}
\end{equation}
This is the hyperbolic metric of the disk (Appendix~\ref{app:geometry}). It is finite on drifting arcs. As $|z|\to1$ at locking, the norm diverges for fixed nonzero $\delta z$ and the weight of $|t_z\rangle$ shifts to arbitrarily high phase harmonics.

The thresholds $\Dl$ and $\Du$ describe the linear stability of uniform order in the continuum limit. In small deterministic rings, a chimera can be a chaotic transient~\cite{Wolfrum2011}. At fixed finite $N$ and $D>0$, independent noise makes the unforced diffusion uniformly elliptic on the phase torus. Its unique invariant law respects cyclic shifts of the ring. A long-lived pattern can thus have a well-defined position in a snapshot even though the stationary ensemble favors no location.

\section{Response in the weak- and strong-noise limits}
\label{app:highD}

\emph{Weak noise.} As $D\to0^+$ along the uniform locked branch ($R\to1$, $\Delta\to\sin\alpha$), phase slips are exponentially suppressed. Linearizing the ring dynamics of Eq.~\eqref{eq:phase} around $\theta_j=-\Delta t+\delta\theta_j$ gives a purely reciprocal harmonic lattice,
\begin{equation}
 \delta\dot\theta_j = \frac{\cos\alpha}{N}\sum_k G_{jk}(\delta\theta_k-\delta\theta_j) + \sqrt{2D}\,\xi_j,
 \label{eq:lowD_linear}
\end{equation}
with $G_{jk}=1+A\cos[2\pi(x_j-x_k)]$ and symmetric stiffness $\cos\alpha=\sin\beta>0$. The phase lag enters only through this stiffness, so the dynamics obey detailed balance. The first spatial phase wave decays at rate $(1-\kappa)\cos\alpha$, and the slow-mode ratios return to $T_e/D\to1$. The chimera branch approaches the OA relation in the same limit (Appendix~\ref{app:lowD}).

\emph{Disordered phase.} For $D>\Dc=\frac{1}{2}\cos\alpha$, the uniform stationary state is disordered ($U_n=0$ for $n\ge 1$, $\Omega_h=0$). Without a collective phase reference, $\m_c$ is measured in the laboratory frame. In Eq.~\eqref{eq:hierarchy}, the linearized $n=1$ cosine moment $u_1=(\operatorname{Re} a_1^{(c)},\operatorname{Im} a_1^{(c)})^T$ decouples identically from all $n\ge 2$ harmonics:
\begin{equation}
\begin{aligned}
L_{11}&=\begin{pmatrix} -\gamma_{\rm OU} & \omega_{\rm OU} \\ -\omega_{\rm OU} & -\gamma_{\rm OU} \end{pmatrix},\\
 \gamma_{\rm OU}&=D-\frac{A}{4}\cos\alpha,\qquad
 \omega_{\rm OU}=\frac{A}{4}\sin\alpha,
\end{aligned}
 \label{eq:app_OU}
\end{equation}
with $\gamma_{\rm OU}>0$ throughout $D>\Dc$. Since $\Q_{11}=4\langle d_1 d_1^T\rangle_*=2I_2$ and $P_1=\frac{1}{2}I_2$, one has $\F_1=\frac{1}{2}I_2$ and stationary covariance $\Sigma_{11}=\gamma_{\rm OU}^{-1}I_2$. Evaluating Eq.~\eqref{eq:app_prop} with $e^{L_{11}t}=e^{-\gamma_{\rm OU} t}O(-\omega_{\rm OU} t)$ yields the isotropic correlation and response functions
\begin{equation}
 \begin{aligned}
 C_e(t)&=\frac{D}{4\gamma_{\rm OU} N}e^{-\gamma_{\rm OU} t}\cos(\omega_{\rm OU} t),\\
 \mathcal R_e(t)&=\tfrac14 e^{-\gamma_{\rm OU} t}\cos(\omega_{\rm OU} t).
 \end{aligned}
 \label{eq:app_highD_CR}
\end{equation}
Differentiating $C_e(t)$ and integrating $\mathcal R_e(t)$ over $t\in[0,\infty)$ give, for every probe direction,
\begin{align}
 T_e(t) &= D\left[1 + \frac{\omega_{\rm OU}}{\gamma_{\rm OU}}\tan(\omega_{\rm OU} t)\right], \label{eq:highD_t}\\
 \frac{T_{\rm stat}(D)}{D} &\equiv \frac{N C_e(0)}{D\int_0^\infty \mathcal R_e(t)\,dt}
 = 1 + \frac{A^2\sin^2\alpha}{(4D-A\cos\alpha)^2}. \label{eq:highD_stat}
\end{align}
Rotation can still reverse the instantaneous response, but the static ratio returns to unity as $T_{\rm stat}/D-1\sim A^2\sin^2\alpha/(16D^2)$.

\section{Geometry of the Ott--Antonsen manifold and its tangent}
\label{app:geometry}

The hyperbolic geometry of the OA disk and its link to $\mathrm{SU}(1,1)$ coherent states are known~\cite{Marvel2009,Chen2017,Vourdas1996,Jacimovic2021}. This appendix extends that geometry to the linearized ladders. It contains no results beyond those of Secs.~\ref{sec:partI}--\ref{sec:partII} and is meant to show how their structures are related.

\emph{The disk and its metric.} The OA manifold $a_n=z^n$, $|z|<1$, is the Poincar\'e disk $\mathbb D=\mathrm{SU}(1,1)/\mathrm U(1)$. The state $\ket{C_z}$ of Eq.~\eqref{eq:tangent} is the Perelomov coherent state of Bargmann index $k=1/2$~\cite{Perelomov1972}, and $\mathrm{SU}(1,1)$ acts on $z$ by M\"obius maps $g(z)=(az+b)/(\bar bz+\bar a)$ with $|a|^2-|b|^2=1$. The Fubini--Study metric of this family, $\partial_z\partial_{\bar z}\ln\sum_{j\ge0}|z|^{2j}=(1-|z|^2)^{-2}$, coincides with the squared tangent norm of Eq.~\eqref{eq:oa_tangent_norm}. On the manifold, the norm in which Sec.~\ref{sec:block} states spectra is therefore the hyperbolic metric of curvature $-4$. In this metric the geodesic distance of $z$ from the origin is $\xi=\operatorname{arctanh}|z|$, so Eq.~\eqref{eq:nbar} reads $\nb=\cosh d$, with $d=2\xi$ the distance from incoherence in the standard normalization (curvature $-1$).

Because the disk is homogeneous, this distance is not intrinsic; the origin is singled out by $K_0$, which generates both the frame rotation $-\Delta K_0$ and the loss $-i\Gamma K_0$; on the disk they act as $\dot z=(i\Delta-\Gamma)z$, whose fixed point is incoherence. The mean level $\nb=\bra{t_z}K_0\ket{t_z}$ thus measures the tangent against the noise generator. As the distance from incoherence grows, the reactive term of Eq.~\eqref{eq:criterion} decreases and the dissipative term increases.

\emph{Bergman realization.} Writing a perturbation as the holomorphic function $f(w)=\sum_{n\ge1}u_nw^{n-1}$ on the unit disk turns the norm of Sec.~\ref{sec:block} into the Bergman norm~\cite{Hedenmalm2000},
\begin{equation}
 \sum_{n\ge1}\frac{|u_n|^2}{n}=\int_{|w|<1}|f(w)|^2\,\frac{d^2w}{\pi}.
 \label{eq:bergman}
\end{equation}
Each ladder is thus the Bergman space $A^2(\mathbb D)$, on which $\mathrm{SU}(1,1)$ acts as on holomorphic one-forms, $f(w)\,dw\mapsto f(g(w))\,g'(w)\,dw$ with $g'(w)=(\bar bw+\bar a)^{-2}$. Because $|g'|^2$ is the Jacobian of $g$, this action preserves the norm, which is why $\HH_h^{(0)}$ is Hermitian. The OA tangent $u_n=nz^{n-1}\delta z$ becomes $f(w)=\delta z\,(1-zw)^{-2}$, the Bergman reproducing kernel at $\bar z$. Projecting any perturbation onto the tangent is therefore a point evaluation: with $t_n=nz^{n-1}$, $\sum_nu_n\bar t_n/n=f(\bar z)$. In particular, the mean field $u_1=f(0)$ is the projection onto the tangent at incoherence. A tangent vector at $z$ transforms with $g'(z)=(\bar bz+\bar a)^{-2}$, the multiplier of index $k=1$. Accordingly, $\ket{t_z}$ is the $k=1$ coherent state, and linearization lifts the dynamics from $\mathbb D$ to its tangent bundle.

\emph{Noise as a vector field.} In this representation, the fixed-field linearization of Eq.~\eqref{eq:hierarchy} with $\gamma_n=n\Gamma+Dn^2$ reads
\begin{equation}
\begin{aligned}
 \partial_tf&=\partial_w\big[V(w)f\big]-D\,\partial_w\big[w\,\partial_w(wf)\big],\\
 V(w)&=i\td w+\tfrac12\big(H_hw^2-\bar H_h\big).
\end{aligned}
 \label{eq:transport}
\end{equation}
The first term is the Lie derivative of the one-form $f\,dw$ along the vector field $V$. Cauchy noise enters only through $\td=\Delta+i\Gamma$, so $V$ remains a complexified M\"obius field. Its flow maps the kernel $(1-zw)^{-2}$ to a multiple of the kernel at the point reached by Eq.~\eqref{eq:OA}, so the OA manifold is invariant. Gaussian diffusion adds a second-order operator, which is not a Lie derivative and does not preserve the kernel family. This is the function-space form of the statement in Sec.~\ref{sec:ladder} that $-i\Gamma K_0$ lies in $\mathfrak{sl}(2,\mathbb C)$ while $-iDK_0^2$ does not.

\emph{Tangent plane, normal directions, and Krein form.} On a stationary OA background, the lowest levels ($j=1$) of the two ladders are the tangent and its conjugate. Together they form the complexified tangent plane $T_z\mathbb D\otimes\mathbb C$, split into holomorphic and antiholomorphic directions, with components $(\zeta,\bar\zeta)$ as in Sec.~\ref{sec:collective}. On this plane the Krein form is the complexified area form: $\psi^\dagger\Sigma\phi=2i\,\omega(\bar\psi,\phi)$, where $\omega=d(\re\zeta)\wedge d(\im\zeta)$ is extended complex-bilinearly, so the form vanishes on real perturbations. Hence the traceless part of $M_\kappa$ lies in $\mathfrak{sl}(2,\mathbb R)=\mathfrak{sp}(2,\mathbb R)$ and carries Krein signatures, while the damping $g_\kappa$ is its trace. The levels $j\ge2$ span the normal directions, defined as the quotient of the ladder pair by this plane. Equation~\eqref{eq:block} states that the plane is invariant and that $\HH_\perp$ acts on the quotient. The coordinate $\Upsilon$ of Sec.~\ref{sec:signature}, which vanishes on the tangent, is a coordinate on this quotient. Here \emph{normal} refers to this quotient; the $j\ge2$ eigenvectors need not be orthogonal to the tangent. On a drifting arc at $\Gamma=0$ the squeeze is unitary, and they are orthogonal to $\ket{t_z}$; for $\Gamma>0$ they are not, and the overlap for $j=2$ is $0.07$ at $|H_h|=0.6\Delta$, $\Gamma=0.05\Delta$. This nonorthogonality is the non-normality behind transient growth~\cite{Trefethen1993}.

\emph{Eigenvectors in the tangent plane.} On a uniform background, the collective dynamics of a contrast mode thus takes place in the complexified tangent plane, where $M_\kappa$ acts. Section~\ref{sec:partI} is based on the eigenvalues of $M_\kappa$ and Sec.~\ref{sec:partII} on its left and right eigenvectors. The angle between these eigenvectors arises within the plane itself. Under Cauchy noise, where the plane is invariant, Eq.~\eqref{eq:cauchy_p} gives $\p_L\nparallel\p_R$, at angles of $4.62^\circ$ and $39.55^\circ$ on the two edges. The angle comes from the phase lag, since detailed balance at $\alpha=0$ forces $\p_L\parallel\p_R$ (Sec.~\ref{sec:sign}). Gaussian diffusion couples the normal directions back into the plane, which shifts the angles to $2.29^\circ$ and $28.96^\circ$ and aligns the two eigenvectors at two phase lags on the high-coherence edge (Sec.~\ref{sec:gaussbreak}). Diffusion thus modifies an angle that the phase lag has already produced, and it supplies the temperature scale $D$.

\section{Networks classified by their contrast spectrum}
\label{app:networks}

\begin{figure}[t]
\centering
\includegraphics[width=\columnwidth]{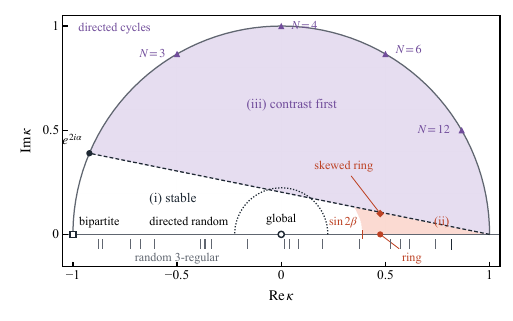}
\caption{Contrast eigenvalues and the fate of uniform order under Cauchy noise at $\beta=0.20$. White, (i) uniform order stable for all $\Gamma$; light red, (ii) unstable on an interior window; lavender, (iii) contrast first, beyond the chord (dashed) from $1$ to $e^{2i\alpha}$. Only $\im\kappa\ge0$ is shown, since $\bar\kappa$ is an eigenvalue as well. Open circle, global coupling; square, bipartite networks; red circle, the ring and two populations of Secs.~\ref{sec:partI}--\ref{sec:partII}; red diamond, the skewed ring of Sec.~\ref{sec:nonrecip}; triangles, directed cycles of $N$ nodes; dotted, bulk edge $1/\sqrt{20}$ of a directed random network with in-degree $20$; ticks below the axis, the contrast spectrum of the random $3$-regular network of Sec.~S2, with its largest eigenvalue $\kappa_2$ in black.}
\label{fig:networks}
\end{figure}

\begin{table*}[t]
\caption{Contrast spectra of common couplings, normalized to unit row sums, and the resulting behavior of uniform order under Cauchy noise. $\mathcal A$ is the adjacency matrix, $d_x$ the degree of node $x$, $\bar d$ the mean degree, $\omega=e^{2\pi i/M}$, and $q_i=2\pi m_i/L$ on a periodic lattice of side $L$. Bulk edges hold for large networks; regions (i)--(iii) are those of Fig.~\ref{fig:networks}.}
\label{tab:networks}
\newcommand*{\rr}{\raggedright\let\\\tabularnewline}
\begin{ruledtabular}
\begin{tabular}{p{0.16\textwidth}p{0.22\textwidth}p{0.24\textwidth}p{0.30\textwidth}}
\rr Network & \rr Coupling $\K_{xx'}$ & \rr Contrast eigenvalues $\kappa$ & \rr Uniform order\tabularnewline
\hline
\rr Global & \rr $1/N$ & \rr $0$ [$(N-1)$-fold] & \rr stable; only $\mathrm U(1)$ breaks~\cite{Toenjes2020}\tabularnewline
\rr Two populations & \rr $\mu$ within, $\nu$ between & \rr $\mu-\nu$ & \rr window for $\beta<\tfrac12\arcsin(\mu-\nu)$~\cite{Abrams2008TwoPop}\tabularnewline
\rr $M$ populations & \rr $\mu$ within, $\nu$ to each other & \rr $\mu-\nu$ [$(M-1)$-fold] & \rr linearly as for two populations\tabularnewline
\rr $M$ populations, circulant~\cite{Martens2010Three} & \rr $c_{m'-m}$ from $m'$ to $m$ & \rr $\sum_m c_m\omega^{km}$, $k=1,\ldots,M-1$ & \rr complex unless $c_m=c_{-m}$; $\mu+\nu_+\omega+\nu_-\bar\omega$ for $M=3$\tabularnewline
\rr Ring, cosine kernel & \rr $1+A\cos2\pi(x-x')$ & \rr $A/2$ [twofold], $0$ & \rr window for $\beta<\tfrac12\arcsin(A/2)\le\pi/12$~\cite{Abrams}\tabularnewline
\rr Ring, even kernel & \rr $G(x-x')$ & \rr $\hat G_k/\hat G_0$ [twofold] & \rr $[1+(2\pi k\ell)^2]^{-1}$ for $G\propto e^{-|x|/\ell}$~\cite{Kuramoto2002}; $\frac{\sin2\pi kr}{2\pi kr}$ for range $r$\tabularnewline
\rr Skewed ring & \rr $1+A\cos2\pi(x-x')+B\sin2\pi(x-x')$ & \rr $(A\mp iB)/2$, $0$ & \rr Hopf edges; region (iii) for $|B|>(2-A)\tan\beta$~\cite{Omel2019Travel}\tabularnewline
\rr Ring lattice~\cite{Wiley2006} & \rr $1/2k$ to $k$ neighbors per side & \rr $\frac1k\sum_{j=1}^k\cos(2\pi mj/N)$ & \rr $\kappa_{\max}=1-O(k^2/N^2)$; $-1$ for $k=1$, even $N$\tabularnewline
\rr Lattice in $d$ dimensions & \rr $1/2d$ to nearest neighbors & \rr $\frac1d\sum_{i=1}^d\cos q_i$ & \rr $\kappa\to1$ for long waves\tabularnewline
\rr Directed cycle & \rr $\K_{x,x+1}=1$ & \rr $e^{2\pi im/N}$ & \rr region (iii) for $\beta<\pi/2-\pi/N$\tabularnewline
\rr Random $d$-regular & \rr $\mathcal A_{xx'}/d$ & \rr real, bulk edge $2\sqrt{d-1}/d$~\cite{McKay1981} & \rr $\kappa_2=0.819$ for $d=3$, $20$ nodes (Sec.~S2)\tabularnewline
\rr Erd\H{o}s--R\'enyi, $\bar d\gg\ln N$ & \rr $\mathcal A_{xx'}/d_x$ & \rr real, bulk edge $\approx2/\sqrt{\bar d}$~\cite{ChungLuVu2003} & \rr window closes for $\sin2\beta>2/\sqrt{\bar d}$\tabularnewline
\rr Two communities~\cite{Shanahan2010} & \rr $\mathcal A_{xx'}/d_x$, link probabilities $p_{\rm in}$, $p_{\rm out}$ & \rr $\approx\frac{p_{\rm in}-p_{\rm out}}{p_{\rm in}+p_{\rm out}}$ above the bulk & \rr linearly as for two populations\tabularnewline
\rr Directed random & \rr $\mathcal A_{xx'}/d$, in-degree $d$ & \rr complex, bulk edge $\approx1/\sqrt d$~\cite{TaoVu2010} & \rr region (iii) for $\sin\beta<1/\sqrt d$\tabularnewline
\rr Star & \rr $\mathcal A_{xx'}/d_x$ & \rr $-1$, $0$ [$(N-2)$-fold] & \rr stable (bipartite)\tabularnewline
\rr Disconnected & \rr $C$ closed components & \rr $1$ [$(C-1)$-fold] & \rr neutral relative phases\tabularnewline
\end{tabular}
\end{ruledtabular}
\end{table*}

The reduction of Sec.~\ref{sec:collective} uses only two properties of the coupling: $\K$ is real, and its rows sum to one, $\sum_{x'}\K_{xx'}=1$. The second makes the uniform branch [Eq.~\eqref{eq:uniform}] a stationary state of every such network. Linearized about it, $(\delta z,\delta\bar z)$ at each node obeys a local $2\times2$ generator, and the field couples the nodes through $\K\delta z$ and, since $\K$ is real, through $\K\delta\bar z$. The linearization thus has the form $\mathbf 1\otimes L_0+\K\otimes L_1$, as in the master stability formalism~\cite{PecoraCarroll1998}. Triangularizing $\K$ shows that its spectrum is the union of the spectra of $M_\kappa$ over all eigenvalues $\kappa$ of $\K$, counted with multiplicity, for symmetric, directed, and even nondiagonalizable $\K$~\cite{NishikawaMotter2006}; complex $\kappa$ enter through the continuation of Sec.~\ref{sec:nonrecip}. The truncated hierarchy under Gaussian diffusion has the same structure, with $L_0$ and $L_1$ acting on all harmonics. The Goldstone and amplitude modes belong to the uniform eigenvalue $\kappa=1$, and the other eigenvalues, the contrast spectrum, govern the linear stability of uniform order in every network. Transient amplification by a non-normal $\K$ lies outside this spectral criterion~\cite{Trefethen1993,Asllani2018}.

The structure of the network constrains where the contrast spectrum lies~\cite{HornJohnson2013}. A nonnegative $\K$ with unit row sums is row stochastic, so $|\kappa|\le1$. In a strongly connected network $\kappa=1$ is simple; each further closed component, a group of nodes that receives no input from outside, adds another $\kappa=1$, along which the components lock independently with a neutral relative phase. Undirected networks have real $\kappa\in[-1,1]$, whether $\K$ is symmetric or the row-normalized adjacency matrix $\K_{xx'}=\mathcal A_{xx'}/d_x$, in which each node averages the fields of its $d_x$ neighbors: this $\K$ is similar to the symmetric matrix $\mathcal A_{xx'}/\sqrt{d_xd_{x'}}$. Among them, $\kappa=-1$ occurs exactly when a connected component is bipartite~\cite{Chung1997}. Directed networks generically have complex pairs $(\kappa,\bar\kappa)$, and a strongly connected network whose cycle lengths have greatest common divisor $p>1$ has the $p$th roots of unity among its eigenvalues. Couplings of both signs~\cite{HongStrogatz2011} can move $\kappa$ out of the unit disk; we do not consider them.

Under Cauchy noise each contrast eigenvalue falls, at given $\beta$, into one of three regions of the unit disk [Fig.~\ref{fig:networks}], and the most unstable eigenvalue classifies the network.

(i) \emph{Stable.} Uniform order is linearly stable for all $\Gamma<\gs$. This region contains every real $\kappa\le\sin2\beta$, and for $\beta\ge\pi/4$ every real $\kappa<1$ (Appendix~\ref{app:collective}). For real $\kappa\le0$, all three factors of $4\det M_\kappa$ are positive and $\tr M_\kappa=-2g_\kappa<0$, so global coupling ($\kappa=0$) and bipartite modes ($\kappa=-1$) break only the $\mathrm U(1)$ symmetry. A complex $\kappa$ with $\re\kappa\le0$ destabilizes uniform order only in region (iii); on a grid of $1297$ such $\kappa$ in the upper half disk, for eight phase lags $0.05\le\beta\le1.3$, none does so outside it.

(ii) \emph{Window.} Uniform order is unstable only on an interval $\Gamma_+<\Gamma<\Gamma_-$ inside the branch. For real $\kappa$ this requires $\beta<\tfrac12\arcsin\kappa$, i.e., $\kappa>\sin2\beta$ with $\beta<\pi/4$, and the edges are the pitchforks of Eq.~\eqref{eq:bounds}. Since Eq.~\eqref{eq:criterion} is monotonic in $\kappa$, the windows of different real contrast eigenvalues are nested, and that of the largest one is the window of the network (Sec.~S2). A complex pair near the real axis converts both edges into Hopf bifurcations and widens the window relative to that of $\re\kappa$ (Sec.~\ref{sec:nonrecip}).

(iii) \emph{Contrast first.} For $|\im\kappa|>(1-\re\kappa)\tan\beta$, equivalently $\re(e^{-i\alpha}\kappa)>\cos\alpha$ for $\kappa$ or $\bar\kappa$, the eigenvalue lies beyond the chord from $1$ to $e^{2i\alpha}$ or to its conjugate. The contrast then grows at incoherence, at rate $-\Gamma+\tfrac12(c\re\kappa+s|\im\kappa|)$, faster than the uniform mode, so incoherence destabilizes first toward a traveling contrast~\cite{Restrepo2005}, and uniform order is unstable where it is born. It regains stability at weak noise, since $\re\lambda_+\to-(1-\re\kappa)c$ as $\Gamma\to0$, and possibly on an island [Fig.~\ref{fig:nonrecip}(c)]. As $\beta\to0^+$, $e^{2i\alpha}\to-1$ and region (iii) takes in every complex $\kappa$.

This classification is linear. Whether uniform order is unstable depends on the network only through $\kappa$, while the bifurcation at a window edge depends also on the critical eigenvector and, at cubic order, on the rest of the coupling. All nonlinear terms of the OA equations are local, so at quadratic order a mode $\chi$ produces at node $x$ a field $\chi_x^2$ times a factor set by $\kappa$, $\beta$, and $\Gamma$. At a real edge the amplitude equation therefore has a quadratic coefficient proportional to $\sum_x\ell_x\chi_x^2$, with $\ell$ the left eigenvector of $\kappa$, or to $\sum_x\chi_x^3$ for symmetric $\K$. A symmetry that maps $\chi$ to $-\chi$, such as the exchange of two populations or a reflection of the ring, removes this term, and the edge is a pitchfork~\cite{LiuUchidaCrit}. Without such a symmetry the edge is generically transcritical. On the random $3$-regular network of Sec.~S2, $\sum_x\chi_x^3=0.070$ for $\kappa_2$ (with $\sum_x\chi_x^2=1$), and the stationary branch passes through each edge with nonzero slope, so that inside the window the contrast grows linearly rather than as a square root. Outside the window the branch is unstable and folds back $0.09\%$ above $\Gamma_-$ and $3.9\%$ below $\Gamma_+$, so that a stable pattern coexists there with uniform order. Even at a pitchfork, $\kappa$ does not determine the direction. The cubic coefficient depends on how $\chi_x^2$ projects onto the other modes of $\K$ and on their eigenvalues; on a ring these are the mean and the second harmonic, so that under Gaussian diffusion a $\cos4\pi x$ component of the kernel, or a change of the cosine contrast $A$, reverses the pitchfork~\cite{LiuUchidaCrit}. The multiplicity of the critical $\kappa$ shapes the state born at the edge. A simple real $\kappa$ with a reversing symmetry, as for two populations, gives a pair of chimeras related by exchange of the populations. The twofold $\kappa$ of a ring kernel, with its cosine and sine sectors, gives a circle of translated states, and a complex pair gives states that travel or circulate in the direction set by the sign of $\im\kappa$ (Sec.~\ref{sec:nonrecip}).

Table~\ref{tab:networks} lists the contrast spectra of common couplings. Since $\beta_{\max}=\tfrac12\arcsin\kappa_{\max}$ grows with the largest real contrast eigenvalue, the window needs a small spectral gap $1-\kappa_{\max}$, that is, a network that mixes slowly. Lattices, rings with short-range kernels, and weakly linked communities have $\kappa_{\max}$ close to $1$ and support the window up to $\beta\to\pi/4$, whereas a nonnegative cosine kernel, with $\kappa\le1/2$, does so only for $\beta<\pi/12$. Dense random networks behave like global coupling: their contrast spectrum shrinks as $2/\sqrt{\bar d}$, so the window closes once $\sin2\beta>2/\sqrt{\bar d}$, unless a community structure lifts an eigenvalue out of the bulk. Directed networks add complex pairs. The directed cycle has $\kappa=e^{2\pi i/N}$ on the unit circle and falls into region (iii) for $\beta<\pi/2-\pi/N$. A directed random network with in-degree $d$, whose bulk fills a disk of radius close to $1/\sqrt d$~\cite{TaoVu2010} (for $N=2000$ and $d=5$ or $20$ the largest $|\kappa|$ exceeds $1/\sqrt d$ by at most $2\%$), reaches region (iii) once $\sin\beta<1/\sqrt d$.

Under Gaussian diffusion the boundary of region (iii) is unchanged, with $\Gamma\to D$, and the windows of the random network again nest (Sec.~S2); the other boundaries follow from the truncated hierarchy and we have not mapped them. The classification assumes unit row sums. With unnormalized coupling, $\K=\mathcal A$, the row sums are the in-degrees; unless these are all equal, as for $d$-regular graphs with $\K=\mathcal A/d$, the stationary state depends on the degree~\cite{Ichinomiya2004,Barlev2011} and the reduction to $M_\kappa$ no longer applies.


\begin{thebibliography}{126}
\bibitem{Winfree1967} A. T. Winfree, Biological rhythms and the behavior of populations of coupled oscillators, \refdoi{10.1016/0022-5193(67)90051-3}{J. Theor. Biol. \textbf{16}, 15 (1967)}.
\bibitem{Kuramoto1984} Y. Kuramoto, \refdoi{10.1007/978-3-642-69689-3}{\textit{Chemical Oscillations, Waves, and Turbulence}} (Springer, Berlin, 1984).
\bibitem{WS1994} S. Watanabe and S. H. Strogatz, Constants of motion for superconducting Josephson arrays, \refdoi{10.1016/0167-2789(94)90196-1}{Physica D \textbf{74}, 197 (1994)}.
\bibitem{Marvel2009} S. A. Marvel, R. E. Mirollo, and S. H. Strogatz, Identical phase oscillators with global sinusoidal coupling evolve by M\"obius group action, \refdoi{10.1063/1.3247089}{Chaos \textbf{19}, 043104 (2009)}.
\bibitem{OA2008} E. Ott and T. M. Antonsen, Low dimensional behavior of large systems of globally coupled oscillators, \refdoi{10.1063/1.2930766}{Chaos \textbf{18}, 037113 (2008)}.
\bibitem{Kuramoto2002} Y. Kuramoto and D. Battogtokh, Coexistence of coherence and incoherence in nonlocally coupled phase oscillators, Nonlinear Phenom. Complex Syst. \textbf{5}, 380 (2002).
\bibitem{Abrams} D. M. Abrams and S. H. Strogatz, Chimera states for coupled oscillators, \refdoi{10.1103/PhysRevLett.93.174102}{Phys. Rev. Lett. \textbf{93}, 174102 (2004)}.
\bibitem{new_PA} M. J. Panaggio and D. M. Abrams, Chimera states: coexistence of coherence and incoherence in networks of coupled oscillators, \refdoi{10.1088/0951-7715/28/3/R67}{Nonlinearity \textbf{28}, R67 (2015)}.
\bibitem{new_Omel} O. E. Omel'chenko, The mathematics behind chimera states, \refdoi{10.1088/1361-6544/aaaa07}{Nonlinearity \textbf{31}, R121 (2018)}.
\bibitem{Majhi2019} S. Majhi, B. K. Bera, D. Ghosh, and M. Perc, Chimera states in neuronal networks: A review, \refdoi{10.1016/j.plrev.2018.09.003}{Phys. Life Rev. \textbf{28}, 100 (2019)}.
\bibitem{Hagerstrom2012} A. M. Hagerstrom, T. E. Murphy, R. Roy, P. H\"ovel, I. Omelchenko, and E. Sch\"oll, Experimental observation of chimeras in coupled-map lattices, \refdoi{10.1038/nphys2372}{Nat. Phys. \textbf{8}, 658 (2012)}.
\bibitem{WickramasingheKiss2014} M. Wickramasinghe and I. Z. Kiss, Spatially organized partial synchronization through the chimera mechanism in a network of electrochemical reactions, \refdoi{10.1039/C4CP02249A}{Phys. Chem. Chem. Phys. \textbf{16}, 18360 (2014)}.
\bibitem{Rosin2014} D. P. Rosin, D. Rontani, N. D. Haynes, E. Sch\"oll, and D. J. Gauthier, Transient scaling and resurgence of chimera states in networks of Boolean phase oscillators, \refdoi{10.1103/PhysRevE.90.030902}{Phys. Rev. E \textbf{90}, 030902(R) (2014)}.
\bibitem{SM} See the Supplemental Material in the ancillary files of this submission for, in support of Secs.~\ref{sec:partI} and~\ref{sec:bridge}, nonlinear self-trapping and canonical reduction for two populations, a random-network test of the reentrant window, the derivation, Gaussian windows, and Langevin tests for asymmetric coupling, transverse bands under Gaussian diffusion, and zero-noise continuation; in support of Sec.~\ref{sec:partII}, asymptotics of the lower threshold, particle simulations with the Landau distribution at the upper threshold, finite-window response and strong-lag scalings, and the non-Hermitian representation of the response with its equilibrium limit; and numerical methods. The Supplemental Material includes Refs.~\cite{Smerzi1997,Reimann2001,Frank1946}.
\bibitem{Kawamura2007} Y. Kawamura, H. Nakao, and Y. Kuramoto, Noise-induced turbulence in nonlocally coupled oscillators, \refdoi{10.1103/PhysRevE.75.036209}{Phys. Rev. E \textbf{75}, 036209 (2007)}.
\bibitem{Abrams2006} D. M. Abrams and S. H. Strogatz, Chimera states in a ring of nonlocally coupled oscillators, \refdoi{10.1142/S0218127406014551}{Int. J. Bifurcation Chaos \textbf{16}, 21 (2006)}.
\bibitem{Omelchenko2013} O. E. Omel'chenko, Coherence--incoherence patterns in a ring of non-locally coupled phase oscillators, \refdoi{10.1088/0951-7715/26/9/2469}{Nonlinearity \textbf{26}, 2469 (2013)}.
\bibitem{Abrams2008TwoPop} D. M. Abrams, R. Mirollo, S. H. Strogatz, and D. A. Wiley, Solvable model for chimera states of coupled oscillators, \refdoi{10.1103/PhysRevLett.101.084103}{Phys. Rev. Lett. \textbf{101}, 084103 (2008)}.
\bibitem{MartensBick2016} E. A. Martens, C. Bick, and M. J. Panaggio, Chimera states in two populations with heterogeneous phase-lag, \refdoi{10.1063/1.4958930}{Chaos \textbf{26}, 094819 (2016)}.
\bibitem{Pikovsky2008} A. Pikovsky and M. Rosenblum, Partially integrable dynamics of hierarchical populations of coupled oscillators, \refdoi{10.1103/PhysRevLett.101.264103}{Phys. Rev. Lett. \textbf{101}, 264103 (2008)}.
\bibitem{Laing2009} C. R. Laing, Chimera states in heterogeneous networks, \refdoi{10.1063/1.3068353}{Chaos \textbf{19}, 013113 (2009)}.
\bibitem{Kotwal2017} T. Kotwal, X. Jiang, and D. M. Abrams, Connecting the Kuramoto model and the chimera state, \refdoi{10.1103/PhysRevLett.119.264101}{Phys. Rev. Lett. \textbf{119}, 264101 (2017)}.
\bibitem{Floriach2025} P. Floriach, J. Garcia-Ojalvo, and P. Clusella, From chimeras to extensive chaos in networks of heterogeneous Kuramoto oscillator populations, \refdoi{10.1063/5.0243379}{Chaos \textbf{35}, 023115 (2025)}.
\bibitem{LiuUchidaCrit} L. Liu and N. Uchida, Symmetry-breaking criticality and the emergence of chimeras in noisy oscillator rings, \href{https://arxiv.org/abs/2610.29269}{arXiv:2610.29269} (2026).
\bibitem{new_Fruchart} M. Fruchart, R. Hanai, P. B. Littlewood, and V. Vitelli, Non-reciprocal phase transitions, \refdoi{10.1038/s41586-021-03375-9}{Nature \textbf{592}, 363 (2021)}.
\bibitem{new_You} Z. You, A. Baskaran, and M. C. Marchetti, Nonreciprocity as a generic route to traveling states, \refdoi{10.1073/pnas.2010318117}{Proc. Natl. Acad. Sci. U.S.A. \textbf{117}, 19767 (2020)}.
\bibitem{Hanai2024} R. Hanai, Nonreciprocal frustration: Time crystalline order-by-disorder phenomenon and a spin-glass-like state, \refdoi{10.1103/PhysRevX.14.011029}{Phys. Rev. X \textbf{14}, 011029 (2024)}.
\bibitem{Ashida2020} Y. Ashida, Z. Gong, and M. Ueda, Non-Hermitian physics, \refdoi{10.1080/00018732.2021.1876991}{Adv. Phys. \textbf{69}, 249 (2020)}.
\bibitem{ElGanainy2018} R. El-Ganainy, K. G. Makris, M. Khajavikhan, Z. H. Musslimani, S. Rotter, and D. N. Christodoulides, Non-Hermitian physics and PT symmetry, \refdoi{10.1038/nphys4323}{Nat. Phys. \textbf{14}, 11 (2018)}.
\bibitem{Chen2017} B. Chen, J. R. Engelbrecht, and R. Mirollo, Hyperbolic geometry of Kuramoto oscillator networks, \refdoi{10.1088/1751-8121/aa7e39}{J. Phys. A \textbf{50}, 355101 (2017)}.
\bibitem{Vourdas1996} A. Vourdas, C. Brif, and A. Mann, Factorization of analytic representations in the unit disc and number-phase statistics of a quantum harmonic oscillator, \refdoi{10.1088/0305-4470/29/18/018}{J. Phys. A \textbf{29}, 5887 (1996)}.
\bibitem{Jacimovic2021} V. Ja\'cimovi\'c and A. Crnki\'c, On reversibility of macroscopic and microscopic dynamics in the Kuramoto model, \refdoi{10.1016/j.physd.2020.132762}{Physica D \textbf{415}, 132762 (2021)}.
\bibitem{Crnkic2024} A. Crnki\'c and V. Ja\'cimovi\'c, Phase holonomy underlies puzzling temporal patterns in Kuramoto models with two sub-populations, \refdoi{10.1063/5.0186807}{Chaos \textbf{34}, 073141 (2024)}.
\bibitem{Jacimovic2025} V. Ja\'cimovi\'c and A. Crnki\'c, M\"obius group actions in the solvable chimera model, \refdoi{10.1142/S0217979225400053}{Int. J. Mod. Phys. B \textbf{39}, 2540005 (2025)}.
\bibitem{Witthaut2014} D. Witthaut and M. Timme, Kuramoto dynamics in Hamiltonian systems, \refdoi{10.1103/PhysRevE.90.032917}{Phys. Rev. E \textbf{90}, 032917 (2014)}.
\bibitem{Pikovsky2026} A. Pikovsky, Conservative dynamics in phase oscillator networks, \refdoi{10.1088/2632-072X/ae669b}{J. Phys. Complex. \textbf{7}, 025008 (2026)}.
\bibitem{new_Daido} H. Daido, Intrinsic fluctuations and a phase transition in a class of large populations of interacting oscillators, \refdoi{10.1007/BF01025993}{J. Stat. Phys. \textbf{60}, 753 (1990)}.
\bibitem{new_HBC} E. J. Hildebrand, M. A. Buice, and C. C. Chow, Kinetic theory of coupled oscillators, \refdoi{10.1103/PhysRevLett.98.054101}{Phys. Rev. Lett. \textbf{98}, 054101 (2007)}.
\bibitem{Collet} F. Collet and P. Dai Pra, The role of disorder in the dynamics of critical fluctuations of mean field models, \refdoi{10.1214/EJP.v17-1896}{Electron. J. Probab. \textbf{17}, 26 (2012)}.
\bibitem{Mazzolo2023} A. Mazzolo and C. Monthus, Nonequilibrium diffusion processes via non-Hermitian electromagnetic quantum mechanics with application to the statistics of entropy production in the Brownian gyrator, \refdoi{10.1103/PhysRevE.107.014101}{Phys. Rev. E \textbf{107}, 014101 (2023)}.
\bibitem{Toenjes2020} R. T\"onjes and A. Pikovsky, Low-dimensional description for ensembles of identical phase oscillators subject to Cauchy noise, \refdoi{10.1103/PhysRevE.102.052315}{Phys. Rev. E \textbf{102}, 052315 (2020)}.
\bibitem{Cestnik2022} R. Cestnik and A. Pikovsky, Hierarchy of exact low-dimensional reductions for populations of coupled oscillators, \refdoi{10.1103/PhysRevLett.128.054101}{Phys. Rev. Lett. \textbf{128}, 054101 (2022)}.
\bibitem{CPChaos} R. Cestnik and A. Pikovsky, Exact finite-dimensional reduction for a population of noisy oscillators and its link to Ott--Antonsen and Watanabe--Strogatz theories, \refdoi{10.1063/5.0106171}{Chaos \textbf{32}, 113126 (2022)}.
\bibitem{Tyulkina2018} I. V. Tyulkina, D. S. Goldobin, L. S. Klimenko, and A. Pikovsky, Dynamics of noisy oscillator populations beyond the Ott--Antonsen ansatz, \refdoi{10.1103/PhysRevLett.120.264101}{Phys. Rev. Lett. \textbf{120}, 264101 (2018)}.
\bibitem{Chavanis} P.-H. Chavanis, The Brownian mean field model, \refdoi{10.1140/epjb/e2014-40586-6}{Eur. Phys. J. B \textbf{87}, 120 (2014)}.
\bibitem{Kubo} R. Kubo, The fluctuation-dissipation theorem, \refdoi{10.1088/0034-4885/29/1/306}{Rep. Prog. Phys. \textbf{29}, 255 (1966)}.
\bibitem{new_HH} P. C. Hohenberg and B. I. Halperin, Theory of dynamic critical phenomena, \refdoi{10.1103/RevModPhys.49.435}{Rev. Mod. Phys. \textbf{49}, 435 (1977)}.
\bibitem{Baiesi} M. Baiesi, C. Maes, and B. Wynants, Fluctuations and response of nonequilibrium states, \refdoi{10.1103/PhysRevLett.103.010602}{Phys. Rev. Lett. \textbf{103}, 010602 (2009)}.
\bibitem{new_HS} T. Harada and S.-i. Sasa, Equality connecting energy dissipation with a violation of the fluctuation-response relation, \refdoi{10.1103/PhysRevLett.95.130602}{Phys. Rev. Lett. \textbf{95}, 130602 (2005)}.
\bibitem{new_PJP} J. Prost, J.-F. Joanny, and J. M. R. Parrondo, Generalized fluctuation-dissipation theorem for steady-state systems, \refdoi{10.1103/PhysRevLett.103.090601}{Phys. Rev. Lett. \textbf{103}, 090601 (2009)}.
\bibitem{new_SS} U. Seifert and T. Speck, Fluctuation-dissipation theorem in nonequilibrium steady states, \refdoi{10.1209/0295-5075/89/10007}{Europhys. Lett. \textbf{89}, 10007 (2010)}.
\bibitem{CKP} L. F. Cugliandolo, J. Kurchan, and L. Peliti, Energy flow, partial equilibration, and effective temperatures in systems with slow dynamics, \refdoi{10.1103/PhysRevE.55.3898}{Phys. Rev. E \textbf{55}, 3898 (1997)}.
\bibitem{Review} L. F. Cugliandolo, The effective temperature, \refdoi{10.1088/1751-8113/44/48/483001}{J. Phys. A \textbf{44}, 483001 (2011)}.
\bibitem{Fielding} S. Fielding and P. Sollich, Observable dependence of fluctuation-dissipation relations and effective temperatures, \refdoi{10.1103/PhysRevLett.88.050603}{Phys. Rev. Lett. \textbf{88}, 050603 (2002)}.
\bibitem{Dinis} L. Dinis, P. Martin, J. Barral, J. Prost, and J.-F. Joanny, Fluctuation-response theorem for the active noisy oscillator of the hair-cell bundle, \refdoi{10.1103/PhysRevLett.109.160602}{Phys. Rev. Lett. \textbf{109}, 160602 (2012)}.
\bibitem{Fyodorov2025} Y. V. Fyodorov, E. Gudowska-Nowak, M. A. Nowak, and W. Tarnowski, Nonorthogonal eigenvectors, fluctuation-dissipation relations, and entropy production, \refdoi{10.1103/PhysRevLett.134.087102}{Phys. Rev. Lett. \textbf{134}, 087102 (2025)}.
\bibitem{SK} H. Sakaguchi and Y. Kuramoto, A soluble active rotator model showing phase transitions via mutual entrainment, \refdoi{10.1143/PTP.76.576}{Prog. Theor. Phys. \textbf{76}, 576 (1986)}.
\bibitem{CauchyNote} Introducing Cauchy noise ($\Gamma>0$) serves two purposes: it regularizes the locked-core singularity ($|\zs|\to1$) of chimera states so that the full-moment spectrum remains well defined, and it selects a unique interior stationary coherence, whereas at $\Gamma=0$ globally coupled (or uniform) partial coherence depends solely on initial conditions on the conservative axis $\alpha=\pi/2$ (and collapses to $|z|=1$ for $\alpha<\pi/2$). The pure Hermitian $\mathrm{SU}(1,1)$ theory is recovered smoothly in the $\Gamma\to0$ limit on drifting backgrounds. Quenched Lorentzian disorder is recovered as follows. For natural frequencies drawn from $g(\omega)=(\Gamma/\pi)/[(\omega-\Delta)^2+\Gamma^2]$, let each frequency class have moments $a_n(\omega)$ that continue analytically and boundedly into the upper half $\omega$-plane. Closing the contour there gives the population averages $Z_n=\int g(\omega)a_n(\omega)\,d\omega=a_n(\Delta+i\Gamma)$, and evaluating the noiseless hierarchy of each class at $\omega=\Delta+i\Gamma$ yields Eq.~\eqref{eq:hierarchy} with $\gamma_n=n\Gamma$ for all $Z_n$, not only on the OA manifold~\cite{OA2008,Toenjes2020}. Every result that involves only averaged moments therefore holds for Lorentzian disorder of half-width $\Gamma$: the OA equation, the collective generator $M_\kappa$ and the window of Eqs.~\eqref{eq:criterion} and~\eqref{eq:bounds}, the nonlinear states, the relaxation of $Z_2-Z_1^2$ through the transverse bands, and the probe geometry of Sec.~\ref{sec:cauchygeom}. What differs is the linear operator on the full ensemble, whose frequency classes form a continuous spectrum. There the transverse bands are decay rates of averaged moments, as in Landau damping, rather than eigenvalues, and finite-$N$ fluctuations such as $C_\Upsilon$ are specific to noise.
\bibitem{Perelomov1972} A. M. Perelomov, Coherent states for arbitrary Lie group, \refdoi{10.1007/BF01645091}{Commun. Math. Phys. \textbf{26}, 222 (1972)}.
\bibitem{Shaterzadeh2008} Z. Shaterzadeh-Yazdi, P. S. Turner, and B. C. Sanders, $\mathrm{SU}(1,1)$ symmetry of multimode squeezed states, \refdoi{10.1088/1751-8113/41/5/055309}{J. Phys. A \textbf{41}, 055309 (2008)}.
\bibitem{Dalibard1992} J. Dalibard, Y. Castin, and K. M{\o}lmer, Wave-function approach to dissipative processes in quantum optics, \refdoi{10.1103/PhysRevLett.68.580}{Phys. Rev. Lett. \textbf{68}, 580 (1992)}.
\bibitem{Schliemann2016} J. Schliemann, Coherent states of $\mathrm{su}(1,1)$: correlations, fluctuations, and the pseudoharmonic oscillator, \refdoi{10.1088/1751-8113/49/13/135303}{J. Phys. A \textbf{49}, 135303 (2016)}.
\bibitem{Ojeda2014} D. Ojeda-Guill\'en, R. D. Mota, and V. D. Granados, The $\mathrm{SU}(1,1)$ Perelomov number coherent states and the non-degenerate parametric amplifier, \refdoi{10.1063/1.4871445}{J. Math. Phys. \textbf{55}, 042109 (2014)}.
\bibitem{Katok1992} S. Katok, \textit{Fuchsian Groups} (University of Chicago Press, Chicago, 1992).
\bibitem{Trefethen1993} L. N. Trefethen, A. E. Trefethen, S. C. Reddy, and T. A. Driscoll, Hydrodynamic stability without eigenvalues, \refdoi{10.1126/science.261.5121.578}{Science \textbf{261}, 578 (1993)}.
\bibitem{MirolloStrogatz2007} R. Mirollo and S. H. Strogatz, The spectrum of the partially locked state for the Kuramoto model, \refdoi{10.1007/s00332-006-0806-x}{J. Nonlinear Sci. \textbf{17}, 309 (2007)}.
\bibitem{Sakaguchi1988} H. Sakaguchi, Cooperative phenomena in coupled oscillator systems under external fields, \refdoi{10.1143/PTP.79.39}{Prog. Theor. Phys. \textbf{79}, 39 (1988)}.
\bibitem{StrogatzMirollo1991} S. H. Strogatz and R. E. Mirollo, Stability of incoherence in a population of coupled oscillators, \refdoi{10.1007/BF01029202}{J. Stat. Phys. \textbf{63}, 613 (1991)}.
\bibitem{Flynn2020} V. P. Flynn, E. Cobanera, and L. Viola, Deconstructing effective non-Hermitian dynamics in quadratic bosonic Hamiltonians, \refdoi{10.1088/1367-2630/ab9e87}{New J. Phys. \textbf{22}, 083004 (2020)}.
\bibitem{Goldstone1962} J. Goldstone, A. Salam, and S. Weinberg, Broken symmetries, \refdoi{10.1103/PhysRev.127.965}{Phys. Rev. \textbf{127}, 965 (1962)}.
\bibitem{Zhang2020} R. Zhang, H. Qin, and J. Xiao, $\mathcal{PT}$-symmetry entails pseudo-Hermiticity regardless of diagonalizability, \refdoi{10.1063/1.5117211}{J. Math. Phys. \textbf{61}, 012101 (2020)}.
\bibitem{KollarMiller2014} R. Koll\'ar and P. D. Miller, Graphical Krein signature theory and Evans--Krein functions, \refdoi{10.1137/120891423}{SIAM Rev. \textbf{56}, 73 (2014)}.
\bibitem{Kramers1940} H. A. Kramers, Brownian motion in a field of force and the diffusion model of chemical reactions, \refdoi{10.1016/S0031-8914(40)90098-2}{Physica \textbf{7}, 284 (1940)}.
\bibitem{Hanggi1990} P. H\"anggi, P. Talkner, and M. Borkovec, Reaction-rate theory: fifty years after Kramers, \refdoi{10.1103/RevModPhys.62.251}{Rev. Mod. Phys. \textbf{62}, 251 (1990)}.
\bibitem{Chechkin2005} A. V. Chechkin, V. Yu. Gonchar, J. Klafter, and R. Metzler, Barrier crossing of a L\'evy flight, \refdoi{10.1209/epl/i2005-10265-1}{Europhys. Lett. \textbf{72}, 348 (2005)}.
\bibitem{Gautschi1967} W. Gautschi, Computational aspects of three-term recurrence relations, \refdoi{10.1137/1009002}{SIAM Rev. \textbf{9}, 24 (1967)}.
\bibitem{Risken} H. Risken, \emph{The Fokker-Planck Equation: Methods of Solution and Applications}, 2nd ed. (Springer, Berlin, 1996).
\bibitem{Stratonovich1967} R. L. Stratonovich, \textit{Topics in the Theory of Random Noise}, Vol.~II (Gordon and Breach, New York, 1967).
\bibitem{Omel2019Travel} O. E. Omel'chenko, Traveling chimera states, \refdoi{10.1088/1751-8121/ab0043}{J. Phys. A: Math. Theor. \textbf{52}, 104001 (2019)}.
\bibitem{Omel2020Travel} O. E. Omel'chenko, Travelling chimera states in systems of phase oscillators with asymmetric nonlocal coupling, \refdoi{10.1088/1361-6544/ab5cd8}{Nonlinearity \textbf{33}, 611 (2020)}.
\bibitem{Smirnov2024} L. A. Smirnov, M. I. Bolotov, and A. Pikovsky, Nonuniformly twisted states and traveling chimeras in a system of nonlocally coupled identical phase oscillators, \refdoi{10.1088/2632-072X/ad2ec2}{J. Phys. Complex. \textbf{5}, 015019 (2024)}.
\bibitem{Wiersig2014} J. Wiersig, Enhancing the sensitivity of frequency and energy splitting detection by using exceptional points: Application to microcavity sensors for single-particle detection, \refdoi{10.1103/PhysRevLett.112.203901}{Phys. Rev. Lett. \textbf{112}, 203901 (2014)}.
\bibitem{Wiley2006} D. A. Wiley, S. H. Strogatz, and M. Girvan, The size of the sync basin, \refdoi{10.1063/1.2165594}{Chaos \textbf{16}, 015103 (2006)}.
\bibitem{Chakraborty2025} S. M. Chakraborty, B. Sahoo, P. Sollich, and R. Mandal, Effects of non-reciprocity on coupled Kuramoto oscillators, \href{https://arxiv.org/abs/2511.15845}{arXiv:2511.15845} (2025).
\bibitem{Risler2004} T. Risler, J. Prost, and F. J\"ulicher, Universal critical behavior of noisy coupled oscillators, \refdoi{10.1103/PhysRevLett.93.175702}{Phys. Rev. Lett. \textbf{93}, 175702 (2004)}.
\bibitem{Suchanek2023} T. Suchanek, K. Kroy, and S. A. M. Loos, Irreversible mesoscale fluctuations herald the emergence of dynamical phases, \refdoi{10.1103/PhysRevLett.131.258302}{Phys. Rev. Lett. \textbf{131}, 258302 (2023)}.
\bibitem{ChalkerMehlig1998} J. T. Chalker and B. Mehlig, Eigenvector statistics in non-Hermitian random matrix ensembles, \refdoi{10.1103/PhysRevLett.81.3367}{Phys. Rev. Lett. \textbf{81}, 3367 (1998)}.
\bibitem{Mayer} P. Mayer, S. L\'eonard, L. Berthier, J. P. Garrahan, and P. Sollich, Activated aging dynamics and negative fluctuation-dissipation ratios, \refdoi{10.1103/PhysRevLett.96.030602}{Phys. Rev. Lett. \textbf{96}, 030602 (2006)}.
\bibitem{Kiss2002} I. Z. Kiss, Y. Zhai, and J. L. Hudson, Emerging coherence in a population of chemical oscillators, \refdoi{10.1126/science.1070757}{Science \textbf{296}, 1676 (2002)}.
\bibitem{Bae2026} M. Bae and H. Kori, Criticality of nonreciprocal phase oscillators with long-range interactions, \href{https://arxiv.org/abs/2606.16427}{arXiv:2606.16427} (2026).
\bibitem{Young2026} J. T. Young, A. V. Gorshkov, and M. Maghrebi, Nonequilibrium universality of the nonreciprocally coupled $O(n_1)\times O(n_2)$ model, \refdoi{10.1103/n4l9-p6xn}{Phys. Rev. E \textbf{113}, 034132 (2026)}.
\bibitem{Omel2010} O. E. Omel'chenko, M. Wolfrum, and Y. L. Maistrenko, Chimera states as chaotic spatiotemporal patterns, \refdoi{10.1103/PhysRevE.81.065201}{Phys. Rev. E \textbf{81}, 065201(R) (2010)}.
\bibitem{Martens2010} E. A. Martens, C. R. Laing, and S. H. Strogatz, Solvable model of spiral wave chimeras, \refdoi{10.1103/PhysRevLett.104.044101}{Phys. Rev. Lett. \textbf{104}, 044101 (2010)}.
\bibitem{Omel2012} O. E. Omel'chenko, M. Wolfrum, S. Yanchuk, Y. L. Maistrenko, and O. Sudakov, Stationary patterns of coherence and incoherence in two-dimensional arrays of non-locally-coupled phase oscillators, \refdoi{10.1103/PhysRevE.85.036210}{Phys. Rev. E \textbf{85}, 036210 (2012)}.
\bibitem{LiuUchidaDefects} L. Liu and N. Uchida, Topological defects in spiral wave chimera states, \refdoi{10.1103/yhbq-ztk8}{Phys. Rev. E \textbf{113}, 054207 (2026)}.
\bibitem{Martens2010Triangle} E. A. Martens, Bistable chimera attractors on a triangular network of oscillator populations, \refdoi{10.1103/PhysRevE.82.016216}{Phys. Rev. E \textbf{82}, 016216 (2010)}.
\bibitem{Skardal2020} P. S. Skardal and A. Arenas, Higher order interactions in complex networks of phase oscillators promote abrupt synchronization switching, \refdoi{10.1038/s42005-020-00485-0}{Commun. Phys. \textbf{3}, 218 (2020)}.
\bibitem{Skardal2019} P. S. Skardal and A. Arenas, Abrupt desynchronization and extensive multistability in globally coupled oscillator simplexes, \refdoi{10.1103/PhysRevLett.122.248301}{Phys. Rev. Lett. \textbf{122}, 248301 (2019)}.
\bibitem{Minganti2018} F. Minganti, A. Biella, N. Bartolo, and C. Ciuti, Spectral theory of Liouvillians for dissipative phase transitions, \refdoi{10.1103/PhysRevA.98.042118}{Phys. Rev. A \textbf{98}, 042118 (2018)}.
\bibitem{Carusotto2013} I. Carusotto and C. Ciuti, Quantum fluids of light, \refdoi{10.1103/RevModPhys.85.299}{Rev. Mod. Phys. \textbf{85}, 299 (2013)}.
\bibitem{LeeSadeghpour2013} T. E. Lee and H. R. Sadeghpour, Quantum synchronization of quantum van der Pol oscillators with trapped ions, \refdoi{10.1103/PhysRevLett.111.234101}{Phys. Rev. Lett. \textbf{111}, 234101 (2013)}.
\bibitem{Walter2014} S. Walter, A. Nunnenkamp, and C. Bruder, Quantum synchronization of a driven self-sustained oscillator, \refdoi{10.1103/PhysRevLett.112.094102}{Phys. Rev. Lett. \textbf{112}, 094102 (2014)}.
\bibitem{Kato1995} T. Kato, \textit{Perturbation Theory for Linear Operators}, Classics in Mathematics (Springer, Berlin, 1995).
\bibitem{Engelbrecht2020} J. R. Engelbrecht and R. Mirollo, Is the Ott--Antonsen manifold attracting? \refdoi{10.1103/PhysRevResearch.2.023057}{Phys. Rev. Research \textbf{2}, 023057 (2020)}.
\bibitem{Akaoka2022} Y. Akaoka, K. Okamura, and Y. Otobe, Bahadur efficiency of the maximum likelihood estimator and one-step estimator for quasi-arithmetic means of the Cauchy distribution, \refdoi{10.1007/s10463-021-00818-y}{Ann. Inst. Stat. Math. \textbf{74}, 895 (2022)}.
\bibitem{Alexandrov2023} A. Alexandrov and A. Gorsky, Information geometry and synchronization phase transition in the Kuramoto model, \refdoi{10.1103/PhysRevE.107.044211}{Phys. Rev. E \textbf{107}, 044211 (2023)}.
\bibitem{Nordenfelt2015} A. Nordenfelt, Entropy constraints on convergence in the infinite-$N$ Kuramoto model, \refdoi{10.1063/1.4923748}{Chaos \textbf{25}, 073109 (2015)}.
\bibitem{Wolfrum2011} M. Wolfrum and O. E. Omel'chenko, Chimera states are chaotic transients, \refdoi{10.1103/PhysRevE.84.015201}{Phys. Rev. E \textbf{84}, 015201(R) (2011)}.
\bibitem{Hedenmalm2000} H. Hedenmalm, B. Korenblum, and K. Zhu, \textit{Theory of Bergman Spaces}, Graduate Texts in Mathematics Vol.~199 (Springer, New York, 2000).
\bibitem{Martens2010Three} E. A. Martens, Chimeras in a network of three oscillator populations with varying network topology, \refdoi{10.1063/1.3499502}{Chaos \textbf{20}, 043122 (2010)}.
\bibitem{McKay1981} B. D. McKay, The expected eigenvalue distribution of a large regular graph, \refdoi{10.1016/0024-3795(81)90150-6}{Linear Algebra Appl. \textbf{40}, 203 (1981)}.
\bibitem{ChungLuVu2003} F. Chung, L. Lu, and V. Vu, Spectra of random graphs with given expected degrees, \refdoi{10.1073/pnas.0937490100}{Proc. Natl. Acad. Sci. USA \textbf{100}, 6313 (2003)}.
\bibitem{Shanahan2010} M. Shanahan, Metastable chimera states in community-structured oscillator networks, \refdoi{10.1063/1.3305451}{Chaos \textbf{20}, 013108 (2010)}.
\bibitem{TaoVu2010} T. Tao, V. Vu, and M. Krishnapur, Random matrices: Universality of ESDs and the circular law, \refdoi{10.1214/10-AOP534}{Ann. Probab. \textbf{38}, 2023 (2010)}.
\bibitem{PecoraCarroll1998} L. M. Pecora and T. L. Carroll, Master stability functions for synchronized coupled systems, \refdoi{10.1103/PhysRevLett.80.2109}{Phys. Rev. Lett. \textbf{80}, 2109 (1998)}.
\bibitem{NishikawaMotter2006} T. Nishikawa and A. E. Motter, Synchronization is optimal in nondiagonalizable networks, \refdoi{10.1103/PhysRevE.73.065106}{Phys. Rev. E \textbf{73}, 065106(R) (2006)}.
\bibitem{Asllani2018} M. Asllani, R. Lambiotte, and T. Carletti, Structure and dynamical behavior of non-normal networks, \refdoi{10.1126/sciadv.aau9403}{Sci. Adv. \textbf{4}, eaau9403 (2018)}.
\bibitem{HornJohnson2013} R. A. Horn and C. R. Johnson, \textit{Matrix Analysis}, 2nd ed. (Cambridge University Press, Cambridge, 2013).
\bibitem{Chung1997} F. R. K. Chung, \textit{Spectral Graph Theory}, CBMS Regional Conference Series in Mathematics Vol.~92 (American Mathematical Society, Providence, RI, 1997).
\bibitem{HongStrogatz2011} H. Hong and S. H. Strogatz, Kuramoto model of coupled oscillators with positive and negative coupling parameters: An example of conformist and contrarian oscillators, \refdoi{10.1103/PhysRevLett.106.054102}{Phys. Rev. Lett. \textbf{106}, 054102 (2011)}.
\bibitem{Restrepo2005} J. G. Restrepo, E. Ott, and B. R. Hunt, Onset of synchronization in large networks of coupled oscillators, \refdoi{10.1103/PhysRevE.71.036151}{Phys. Rev. E \textbf{71}, 036151 (2005)}.
\bibitem{Ichinomiya2004} T. Ichinomiya, Frequency synchronization in a random oscillator network, \refdoi{10.1103/PhysRevE.70.026116}{Phys. Rev. E \textbf{70}, 026116 (2004)}.
\bibitem{Barlev2011} G. Barlev, T. M. Antonsen, and E. Ott, The dynamics of network coupled phase oscillators: An ensemble approach, \refdoi{10.1063/1.3596711}{Chaos \textbf{21}, 025103 (2011)}.
\bibitem{Smerzi1997} A. Smerzi, S. Fantoni, S. Giovanazzi, and S. R. Shenoy, Quantum coherent atomic tunneling between two trapped Bose-Einstein condensates, \refdoi{10.1103/PhysRevLett.79.4950}{Phys. Rev. Lett. \textbf{79}, 4950 (1997)}.
\bibitem{Reimann2001} P. Reimann, C. Van den Broeck, H. Linke, P. H\"anggi, J. M. Rubi, and A. P\'erez-Madrid, Giant acceleration of free diffusion by use of tilted periodic potentials, \refdoi{10.1103/PhysRevLett.87.010602}{Phys. Rev. Lett. \textbf{87}, 010602 (2001)}.
\bibitem{Frank1946} E. Frank, On the zeros of polynomials with complex coefficients, \refdoi{10.1090/S0002-9904-1946-08526-2}{Bull. Am. Math. Soc. \textbf{52}, 144 (1946)}.
\end{thebibliography}
\end{document}